\pdfoutput=1
\documentclass[preprint,12pt,authoryear,nopreprintline]{elsarticle}
\newcommand{\jfdsdir}{}
\newcommand{\shareddir}{}
\makeatletter\edef\input@path{{\jfdsdir}{\shareddir}}\makeatother
\newcommand{\authorOdaGiven}{Yuki}
\newcommand{\authorOdaFamily}{Oda}
\newcommand{\authorOda}{\authorOdaGiven{} \authorOdaFamily}
\newcommand{\authorOdaEmail}{yukioda@g.ecc.u-tokyo.ac.jp}

\newcommand{\authorIzumiGiven}{Kiyoshi}
\newcommand{\authorIzumiFamily}{Izumi}
\newcommand{\authorIzumi}{\authorIzumiGiven{} \authorIzumiFamily}
\newcommand{\authorIzumiEmail}{izumi@sys.t.u-tokyo.ac.jp}

\newcommand{\affilUTokyoOrg}{The University of Tokyo}

\newcommand{\affilUTokyoCity}{Tokyo}

\newcommand{\affilUTokyoCountry}{Japan}

\providecommand{\jfdsdir}{}
\usepackage{tikz,pgfplots}
\pgfplotsset{compat=1.18}
\usetikzlibrary{positioning,arrows.meta}
\usepackage[T1]{fontenc}
\usepackage{lmodern,booktabs,longtable,amsmath,amssymb,amsthm,graphicx,xurl,array,pdflscape}
\usepackage[section]{placeins}
\usepackage{needspace}
\usepackage[hidelinks]{hyperref}
\usepackage{xr}
\usepackage{CJKutf8}\usepackage{colortbl}
\newcommand{\relatedrule}{\arrayrulecolor{black!30}\specialrule{0.3pt}{1.5pt}{1.5pt}\arrayrulecolor{black}}
\newcommand{\NotAcquired}{\mbox{}}
\newcommand{\fitwidth}[1]{\resizebox{\ifdim\width>\linewidth\linewidth\else\width\fi}{!}{#1}}
\newcommand{\wideTable}[1]{\makebox[\linewidth][c]{#1}}
\newcommand{\NDays}{300}
\newcommand{\NMonths}{92}
\newcommand{\ShareUp}{47.3}

\newcommand{\NDiscordant}{165}
\newcommand{\OpusM}{77.2}
\newcommand{\OpusMci}{[72.2, 81.6]}
\newcommand{\OpusDM}{90.0}
\newcommand{\OpusUnmasked}{90.3}
\newcommand{\OpusF}{51.1}

\newcommand{\OpusDMM}{+12.8 [+8.6, +17.2]}

\newcommand{\HaikuDMM}{+16.4 [+8.7, +24.6]}

\newcommand{\GptInvalidF}{44}

\newcommand{\OpusYear}{86.0}

\newcommand{\OpusYearStrong}{53.0}
\newcommand{\OpusYearStrongPerm}{14.7}
\newcommand{\OpusYearStrongCI}{[46.3, 59.6]}
\newcommand{\OpusDO}{89.2}
\newcommand{\OpusDOci}{[85.0, 93.2]}
\newcommand{\OpusDOF}{91.7}

\newcommand{\OpusDOone}{67.6}

\newcommand{\OpusSF}{75.7}
\newcommand{\OpusSFci}{[67.2, 82.8]}

\newcommand{\HaikuOldDOValid}{51.9 [50.0, 54.5]}

\newcommand{\HaikuOldDOValidN}{194}

\newcommand{\OpusSFn}{148}
\newcommand{\OpusT}{+58.9 [+49.3, +67.7]}

\newcommand{\OpusFollowBal}{+28.4 [+21.2, +35.9]}
\newcommand{\NOpposed}{132}

\newcommand{\OpusHD}{+8.8 [+3.2, +14.2]}
\newcommand{\OpusEone}{+4.0 [+0.4, +7.5]}
\newcommand{\HaikuEone}{$-$9.5 [$-$16.0, $-$3.1]}

\newcommand{\OpusRfourP}{0.006}

\newcommand{\PReplicates}{10,000}
\newcommand{\YccBeforeN}{65}
\newcommand{\YccFromN}{235}

\newcommand{\YccConcordantLate}{61.8}

\newcommand{\YccConcordantEarly}{40.3}

\newcommand{\YccOpusLateSF}{70.8}
\newcommand{\YccOpusLateSFci}{[52.4, 90.5]}
\newcommand{\YccOpusLateSFn}{24}
\newcommand{\YccOpusFMBefore}{$-$35.6 [$-$54.0, $-$15.0]}
\newcommand{\YccOpusFMFrom}{$-$23.4 [$-$32.8, $-$13.8]}

\newcommand{\YccOpusFMLate}{+3.0 [$-$9.1, +16.2]}

\newcommand{\BlockReplicates}{2,000}

\newcommand{\BpRealised}{4.15}
\newcommand{\BpAlwaysUp}{0.23}

\newcommand{\OpusQM}{2.82}

\newcommand{\OlsReconciled}{3,198}

\newcommand{\GptBaseF}{40.3 [33.4, 47.1]}
\newcommand{\GptCutF}{47.3 [39.5, 54.9]}
\newcommand{\GptCutFN}{256}
\newcommand{\GptCutDMF}{+41.3 [+32.1, +50.1]}
\newcommand{\GptCutCommonN}{252}
\newcommand{\HaikuOldDMValid}{+3.1 [+0.3, +6.1]}
\newcommand{\HaikuOldDMBase}{+2.1 [$-$0.9, +5.1]}
\newcommand{\HaikuOldFollowValid}{$-$2.1 [$-$4.9, +0.4]}
\newcommand{\HaikuOldFollowBase}{$-$3.9 [$-$7.1, $-$1.1]}

\newcommand{\OpusMS}{61.6}
\newcommand{\OpusMSci}{[56.6, 66.9]}

\newcommand{\OpusRFourS}{+43.8 [+37.9, +49.8]}

\newcommand{\CueFlash}{297}

\newcommand{\CueDayOf}{68}
\newcommand{\CueOutlookMed}{136}
\newcommand{\CueOutlookPten}{75}
\newcommand{\CueOutlookPninety}{177}

\newcommand{\CueBylines}{9}
\newcommand{\CueGroups}{14}
\newcommand{\CueRuleYear}{53.3}
\newcommand{\CueRuleWithin}{94.3}
\newcommand{\CueRuleLoo}{39.7}

\newcommand{\CueFormatYear}{38.0}
\newcommand{\CueBylineYear}{42.3}
\newcommand{\CueBase}{13.7}
\newcommand{\CueFormatGroups}{5}
\newcommand{\CueBylineGroups}{10}
\newcommand{\CueFormatWithin}{87.3}
\newcommand{\CueBylineWithin}{78.7}
\newcommand{\CueFormatLoo}{37.7}
\newcommand{\CueBylineLoo}{28.7}

\newcommand{\RulePrevDayBal}{43.4}
\newcommand{\RulePrevTwentyBal}{50.2}

\newcommand{\CutoffDaystwo}{251}
\newcommand{\CutoffRisingtwo}{199}
\newcommand{\CutoffFallingtwo}{52}

\newcommand{\DateBoundaryDays}{144}
\newcommand{\MaskOpeningN}{300}
\newcommand{\MaskYearN}{5}
\newcommand{\MaskMonthDayN}{7}

\newcommand{\PoolTotal}{1,953}
\newcommand{\PoolPriorUsed}{820}

\newcommand{\PoolDroppedZero}{176}
\newcommand{\PoolEligible}{957}

\newcommand{\PropOneNA}{167}
\newcommand{\PropOneNO}{132}
\newcommand{\PropOneNZero}{1}
\newcommand{\PropOneWA}{0.479}
\newcommand{\PropOneWO}{0.606}
\newcommand{\PropOneBound}{12.7}

\newcommand{\HaikuRFoureFull}{+19.5 [+11.6, +26.6]}

\newcommand{\OpusCutsYM}{166}
\newcommand{\OpusCutValidYM}{162}
\newcommand{\OpusCutInvalidYM}{4}

\newcommand{\HaikuYMCut}{67}

\newcommand{\PairedOpusDiff}{+0.8 [$-$1.2, +2.8]}

\newcommand{\PairedOpusSameN}{288}
\newcommand{\PairedOpusTotalN}{300}
\newcommand{\PairedOpusBetter}{7}
\newcommand{\PairedOpusWorse}{5}
\newcommand{\PairedHaikuDiff}{+24.6 [+16.5, +32.2]}

\newcommand{\AfeOpus}{+27.9 [+9.4, +45.2]}
\newcommand{\AfeGpt}{+16.4 [+3.5, +29.8]}
\newcommand{\AfeOtherLow}{$-$6.0}
\newcommand{\AfeOtherHigh}{+5.5}
\newcommand{\AfePairStrong}{$-$3.8 [$-$18.9, +12.9]}
\newcommand{\AfeUst}{+29.0 [+3.5, +53.7]}
\newcommand{\AfeUstN}{38}
\newcommand{\AfeUstComplete}{+12.2 [$-$18.2, +44.1]}
\newcommand{\AfeUstCompleteN}{24}
\newcommand{\AfeUstPrimaryN}{10}
\newcommand{\AfeOpusOnlyGpt}{62.1}
\newcommand{\AfeGptOnlyOpus}{61.9}
\newcommand{\AfeNeitherGpt}{56.3}
\newcommand{\AfeNeitherOpus}{48.7}
\newcommand{\TrimYear}{52.3}
\newcommand{\TrimYearCI}{[44.8, 59.6]}
\newcommand{\TrimYearPerm}{13.7}
\newcommand{\TrimYearDrop}{+0.7 [$-$4.8, +6.4]}
\newcommand{\TrimYearWithin}{65.3}

\newcommand{\TrimDiff}{+13.9 [+2.5, +25.3]}
\newcommand{\TrimStrat}{+14.1 [+2.5, +25.9]}
\newcommand{\TrimB}{62.1}
\newcommand{\TrimBCI}{[56.2, 68.0]}
\newcommand{\TrimBDiff}{$-$0.4 [$-$5.2, +4.2]}
\newcommand{\TrimSame}{74.7}
\newcommand{\TrimOldSplit}{+19.8 [+9.1, +30.4]}

\newcommand{\TrimMoved}{48}

\newcommand{\LinkSHit}{72.1}
\newcommand{\LinkSMiss}{51.4}

\newcommand{\LinkSDiff}{+20.7 [+9.2, +32.4]}
\newcommand{\LinkSStrat}{+20.8 [+8.0, +33.9]}

\newcommand{\LinkWHit}{81.2}
\newcommand{\LinkWMiss}{50.4}

\newcommand{\LinkWMissN}{40}
\newcommand{\LinkWDiff}{+30.8 [+16.7, +45.4]}

\newcommand{\LinkGWN}{61}
\newcommand{\LinkJS}{+19.6 [+5.4, +33.0]}
\newcommand{\LinkJSStrat}{+19.1 [+3.9, +32.9]}
\newcommand{\LinkJSConc}{62.7}
\newcommand{\LinkJSDisc}{43.0}

\newcommand{\LinkJOtherName}{GPT-4.1}
\newcommand{\LinkJOther}{+9.4 [$-$4.0, +23.6]}

\newcommand{\LinkGapW}{+18.0 [$-$3.8, +38.6]}

\newcommand{\LinkSMonthMissN}{173}
\newcommand{\LinkGSDropped}{2}
\newcommand{\LinkDMMiss}{89.8}
\newcommand{\LinkDMMissN}{61}
\newcommand{\BoundOThreeDOne}{83.8}
\newcommand{\BoundOThreeDTwo}{46.1}

\newcommand{\BoundDidD}{$-$38.9 [$-$45.4, $-$27.2]}

\newcommand{\JanUp}{9}
\newcommand{\JanDown}{10}
\newcommand{\JanDO}{50}

\newcommand{\JanM}{85}
\newcommand{\JanDM}{95}

\newcommand{\OpusWTwoFollow}{+6.5 [$-$2.5, +13.6]}
\newcommand{\FollowWindowDiff}{$-$21.9 [$-$33.9, $-$11.2]}
\newcommand{\WTwoDays}{251}

\newcommand{\WTwoDiscN}{86}

\newcommand{\DepNQuant}{85}
\newcommand{\DepNCentral}{15}
\newcommand{\DepNonOverlapN}{70}
\newcommand{\DepBlockThreeChanges}{none}
\newcommand{\DepBlockSixChanges}{one}
\newcommand{\DepMissOpusNO}{10}
\newcommand{\DepMissGptNO}{11}
\newcommand{\DepMissOpusStrongNO}{34}
\newcommand{\DepNonOverlapCentralChanges}{10}
\newcommand{\DepDiffStrongBlockSix}{+13.4 [+0.8, +27.1]}
\newcommand{\DepDiffStrongBlockThree}{+13.4 [+1.6, +24.8]}
\newcommand{\UstExploratoryDays}{120}
\newcommand{\UstDays}{221}
\newcommand{\UstMonths}{54}
\newcommand{\UstReq}{1,989}
\newcommand{\UstPerm}{18.1}
\newcommand{\UstBound}{1.3}
\newcommand{\UstAligned}{127}
\newcommand{\UstOpposed}{93}
\newcommand{\UstDisc}{102}
\newcommand{\UstGptMSCut}{37}
\newcommand{\UstGptMSCutMiss}{26}
\newcommand{\UstGptMSCutHit}{11}
\newcommand{\UstGptMCut}{11}
\newcommand{\UstGptOtherCut}{4}
\newcommand{\UstGptNoCut}{+42.2 [+30.0, +53.5]}
\newcommand{\UstGptNoCutHit}{89.0 (127)}
\newcommand{\UstGptNoCutMiss}{46.8 (57)}
\newcommand{\UstOpusDatingCut}{3}

\newcommand{\UstOpusYearW}{98.2}
\newcommand{\UstOpusYearS}{71.5}

\newcommand{\UstOpusMissW}{2}
\newcommand{\UstOpusMissS}{62}
\newcommand{\UstOpusHitS}{158}
\newcommand{\UstOpusNoYearS}{1}
\newcommand{\UstOpusHitBal}{84.4}
\newcommand{\UstOpusMissBal}{53.3}
\newcommand{\UstOpusMissMonths}{31}

\newcommand{\UstOpusSplitPt}{+31.1}
\newcommand{\UstOpusSplitLomo}{+27.0 to +34.0}
\newcommand{\UstOpusSplitDay}{[+16.7, +44.7]}

\newcommand{\UstOpusDO}{97.7}
\newcommand{\UstOpusDOF}{98.2}
\newcommand{\UstOpusAgreeM}{52.8}
\newcommand{\UstOpusAgreeF}{96.8}

\newcommand{\UstOpusFollowPt}{+44.1}
\newcommand{\UstOpusFollowS}{+45.6}
\newcommand{\UstOpusSF}{97.2}

\newcommand{\UstOpusT}{92.8}

\newcommand{\UstGptYearW}{96.4}
\newcommand{\UstGptYearS}{62.4}

\newcommand{\UstGptMissW}{8}
\newcommand{\UstGptMissS}{83}
\newcommand{\UstGptHitS}{138}

\newcommand{\UstGptHitBal}{81.9}
\newcommand{\UstGptMissBal}{31.6}
\newcommand{\UstGptMissMonths}{33}

\newcommand{\UstGptSplitPt}{+50.4}
\newcommand{\UstGptSplitLomo}{+48.4 to +53.3}
\newcommand{\UstGptSplitDay}{[+38.3, +62.4]}

\newcommand{\UstGptDO}{99.1}
\newcommand{\UstGptDOF}{98.7}
\newcommand{\UstGptAgreeM}{49.2}
\newcommand{\UstGptAgreeF}{99.6}

\newcommand{\UstGptFollowPt}{+50.3}
\newcommand{\UstGptFollowS}{+55.2}
\newcommand{\UstGptSF}{99.0}

\newcommand{\UstGptT}{99.2}

\newcommand{\GfM}{69.1}
\newcommand{\GfMci}{[63.2, 74.3]}
\newcommand{\GfDO}{89.7}
\newcommand{\GfDOci}{[85.5, 93.4]}
\newcommand{\GfDOF}{91.4}

\newcommand{\GfDMmDO}{$-$1.5 [$-$4.5, +1.8]}
\newcommand{\GfMS}{60.8}
\newcommand{\GfMSci}{[55.3, 66.4]}

\newcommand{\GfYear}{82.3}
\newcommand{\GfYearStrong}{50.7}

\newcommand{\GfSDiff}{+7.3 [$-$3.8, +18.6]}
\newcommand{\GfSMonth}{+11.2 [+0.1, +21.9]}

\newcommand{\GfWHit}{72.6}
\newcommand{\GfWMiss}{53.0}

\newcommand{\GfWMissN}{53}
\newcommand{\GfWDiff}{+19.6 [+4.8, +35.8]}

\newcommand{\TwoDiffS}{+13.4 [+0.3, +26.0]}

\newcommand{\GfLeanS}{+11.6 [$-$3.1, +25.3]}
\newcommand{\GfLeanSN}{180}

\newcommand{\GfLeanW}{+23.2 [$-$1.7, +46.9]}
\newcommand{\GfLeanWN}{71}

\newcommand{\GfGapW}{+26.0 [+3.0, +49.0]}

\newcommand{\GfOtherOpusW}{+18.8 [+3.7, +33.4]}
\newcommand{\GfOtherOThreeS}{+11.2 [+1.4, +21.0]}
\newcommand{\GfLeanOtherN}{9}
\newcommand{\GfLeanOtherMini}{+16.3 [+0.9, +30.2]}
\newcommand{\GfF}{47.1}
\newcommand{\GfFci}{[40.2, 53.9]}
\newcommand{\GfFM}{$-$22.0 [$-$29.8, $-$14.1]}
\newcommand{\GfRFour}{+25.1 [+15.8, +33.6]}
\newcommand{\GfSF}{69.3}
\newcommand{\GfSFci}{[59.9, 77.4]}
\newcommand{\GfSFn}{137}
\newcommand{\GfFOld}{40.3}
\newcommand{\GfFOldCut}{44}
\newcommand{\GfFSame}{90.6}

\newcommand{\GfRFourS}{+37.1 [+30.5, +43.7]}

\newcommand{\GfYMOldCut}{98}

\newcommand{\OtDOTwo}{24.2}

\newcommand{\OtDOTwoInvalid}{121}

\newcommand{\OtYearOldCut}{57}

\newcommand{\GvDO}{76.1}
\newcommand{\GvDOTwo}{46.5}
\newcommand{\GvDOChange}{$-$29.6 [$-$37.8, $-$20.8]}

\newcommand{\GvDmDO}{+2.3 [$-$3.4, +7.7]}
\newcommand{\GvDDid}{$-$31.8 [$-$42.3, $-$12.7]}

\newcommand{\GvYearOldCut}{93}

\newcommand{\EconOpusWDiff}{+3.49 [+1.60, +5.59]}

\newcommand{\EconGfM}{2.09}

\newcommand{\MiniMlevel}{51.4}
\newcommand{\FourOneMlevel}{51.8}

\renewcommand{\floatpagefraction}{0.85}
\theoremstyle{plain}\newtheorem{proposition}{Proposition}
\theoremstyle{remark}
\hypersetup{pdfauthor={\authorOda, \authorIzumi},pdftitle={Undated but Datable},pdfsubject={Research preprint}}
\begin{document}
\makeatletter\let\bodymakefntext\@makefntext
\renewcommand\@makefntext[1]{\@hangfrom{\hb@xt@1.8em{\hss\@makefnmark}}#1}\makeatother
\begin{frontmatter}
\title{Undated but Datable: Masked Bond-Market News and the Limits of LLM Backtests}
\author{\authorOda\corref{cor}}
\ead{\authorOdaEmail}
\author{\authorIzumi}
\ead{\authorIzumiEmail}
\cortext[cor]{Corresponding author.}
\address{\affilUTokyoOrg, \affilUTokyoCity, \affilUTokyoCountry}
\begin{abstract}
A common way to limit look-ahead bias in financial news backtests is to remove explicit dates, but even with dates removed, Claude Opus 5.5 predicts the 20-day direction of the 10-year Japanese government bond yield with \OpusM\% balanced accuracy on \NDays{} market commentaries. To see which articles account for this score, we ask the same model in a separate request to estimate when each masked article was published. For Claude Opus 5.5, balanced accuracy is \LinkWHit\% on articles it places in the correct year and \LinkWMiss\% on those it places in the wrong year; GPT-5.5 shows the same pattern, and both models show it on \UstDays{} held-out U.S.\ Treasury commentaries under a stronger mask. We therefore recommend reporting forecast accuracy by whether the model identifies the publication year correctly, alongside the overall score.
\end{abstract}

\end{frontmatter}
\makeatletter\let\@makefntext\bodymakefntext\makeatother

\section{Introduction}\label{sec:intro}
Large language models (LLMs) are increasingly used to read financial news and turn it into forecasts, and such forecasts are evaluated on historical articles, often in backtests \citep{lopezliratang2026,li2026finsaber}. News text also carries information about interest rates \citep{nakatani2020,hansen2019}, so the same evaluation can be applied to news on the Japanese government-bond (JGB) market. A model trained on later data, however, may already know what happened after each article was written, a problem known as look-ahead bias.

\begin{figure}[!tbp]\centering
\begin{tikzpicture}
\begin{axis}[ybar,area legend,width=.84\linewidth,height=6.8cm,bar width=17pt,ymin=0,ymax=100,xmin=-.9,xmax=6.2,
xtick={0,1.6,3.7,5.3},xticklabels={{Primary mask\\{\scriptsize $n=258$ / $40$}\\{\scriptsize gap +30.8}\\{\scriptsize [+16.7, +45.4]}},{Strong mask\\{\scriptsize $n=159$ / $140$}\\{\scriptsize gap +20.7}\\{\scriptsize [+9.2, +32.4]}},{Primary mask\\{\scriptsize $n=247$ / $53$}\\{\scriptsize gap +19.6}\\{\scriptsize [+4.8, +35.8]}},{Strong mask\\{\scriptsize $n=152$ / $148$}\\{\scriptsize gap +7.3}\\{\scriptsize [$-$3.8, +18.6]}}},xticklabel style={align=center,font=\footnotesize},xtick style={draw=none},
ytick={0,25,50,75,100},ylabel={Balanced accuracy (\%)},tick label style={font=\footnotesize},label style={font=\footnotesize},
axis lines*=left,ymajorgrids,grid style={gray!20},clip=false,
nodes near coords,nodes near coords style={font=\footnotesize,/pgf/number format/.cd,fixed,fixed zerofill,precision=1},
legend style={font=\footnotesize,draw=none,at={(.5,-.36)},anchor=north,legend columns=1,legend cell align=left}]
\addplot[fill=black!65,draw=black] coordinates {(0,81.2)(1.6,72.1)(3.7,72.6)(5.3,64.4)};
\addlegendentry{Articles the model places in the correct year}
\addplot[fill=white,draw=black] coordinates {(0,50.4)(1.6,51.4)(3.7,53.0)(5.3,57.1)};
\addlegendentry{Articles the model places in a wrong year}
\draw[dashed] (axis cs:-.9,50) -- (axis cs:6.2,50) node[anchor=west,align=left,font=\scriptsize,inner sep=2pt] {50\%: any\\constant\\answer};
\node[font=\footnotesize\bfseries] at (axis cs:.8,96) {Claude Opus 5.5};
\node[font=\footnotesize\bfseries] at (axis cs:4.5,96) {GPT-5.5};
\end{axis}
\end{tikzpicture}
\caption{Accuracy on undated articles, by whether the model dates the article correctly. Each model reads \NDays{} bond-market commentaries with the dates removed and predicts whether the 10-year JGB yield will be higher or lower 20 trading days later; in a separate request, the same model estimates the year in which each article was published. Bars show balanced accuracy, the average of the hit rates on rising and falling days, for the articles the model places in the correct year and for those it places in a wrong year ($n$: number of articles in the two groups). The primary mask removes explicit dates; the strong mask also removes Arabic numerals and calendar expressions. Below each pair, the gap is the difference between the two bars in percentage points, with its month-cluster 95\% interval; the interval excludes zero in each case except GPT-5.5 under the strong mask (Table~\ref{tab:linkage}).}\label{fig:mainresult}
\end{figure}
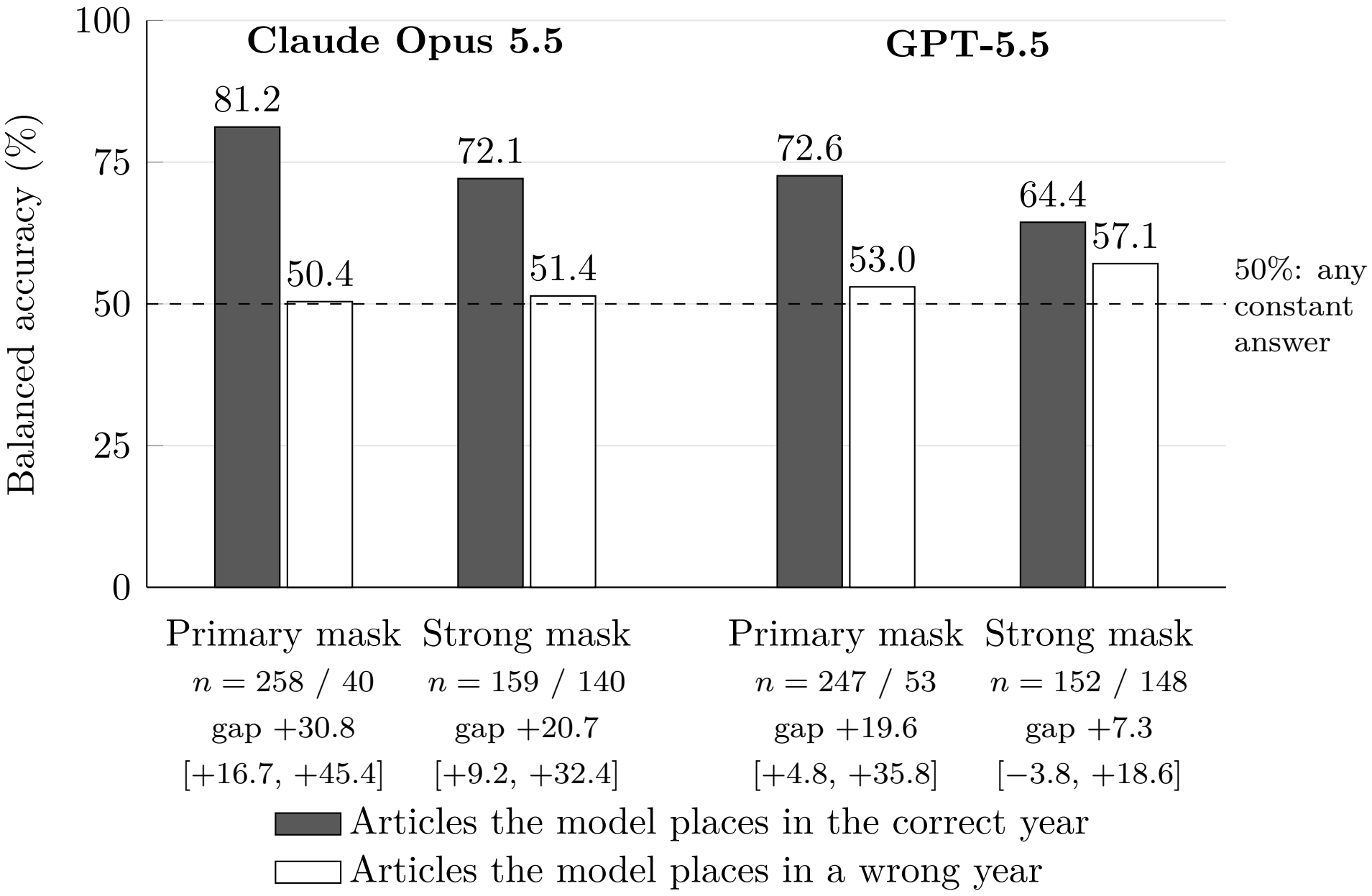

A common remedy is to remove identifying details such as names and dates from each article and score the model's answers on the remaining text \citep{glasserman2023,engelberg2025}. Yet financial text often reveals its publication period indirectly: yield levels, monetary-policy language, and central-bank operations change over time. If a model can recover that period, a score on undated text need not measure point-in-time forecasting ability. We examine this concern for bond-market news, where the target, the direction of the 10-year JGB yield, is tied closely to the policy regime that the text describes. We ask two questions.
\begin{description}
\item[RQ1.] Is a model's accuracy on undated articles tied to whether the same model can tell when each article was written?
\item[RQ2.] When a date is supplied directly, alone or attached to the same masked text, do the same model's answers move toward the yield change that was realized after that date?
\end{description}

To answer them, we take \NDays{} Reuters Japanese-language morning commentaries on the JGB market from 2015 to 2022 and send each model two separate requests about the same masked article: one asks for the direction of the yield over the next 20 trading days, and the other asks in which year and month the article was published. For the two most accurate models, Claude Opus 5.5 and GPT-5.5, balanced accuracy on undated text (\OpusM\% and \GfM\%) is concentrated in the articles each model places in the correct year (Figure~\ref{fig:mainresult}), and from the date alone, without any article, the same models name the realized 20-day direction with \OpusDO\% and \GfDO\% balanced accuracy. Both patterns recur on \UstDays{} U.S.\ Treasury commentaries not used in developing the analysis. There, the year split can be measured only under the stronger mask, because under the primary mask too few articles are placed in a wrong year (Section~\ref{sec:ust}).

A stronger mask is not a ready remedy. Claude Opus 5.5 still names the publication year of about half the articles after all Arabic numerals, the listed calendar expressions, bylines, and footers are removed. Section~\ref{sec:disc-duality} develops the hypothesis behind this: in macro-financial news, the content that a forecast should use, such as the level of yields and the stance of monetary policy, also reveals when an article was written. Rather than trying to remove every temporal cue, we therefore measure what the model still infers from the text and how its accuracy is related to that inference.

\begingroup\csname @beginparpenalty\endcsname=10000
The paper makes three contributions.
\begin{itemize}
\item It links, article by article, a model's own dating of masked text to the same model's directional accuracy on that undated text, whereas prior studies establish that masked financial text remains datable. When digits and month names are also removed, this link remains for Claude Opus 5.5 and is no longer detectable for GPT-5.5, and Claude Opus 5.5's answers on misdated articles lean toward the period it inferred.
\item It probes the same article days with supplied dates. With a date line about one year too early on the same masked text, both models' answers move toward the outcome that followed that date rather than merely losing accuracy.
\item It turns these measurements into an audit that an evaluator can add to any masked news evaluation at the cost of one additional request per article, with the differences between evaluation conditions expressed in basis points.
\end{itemize}
\endgroup

The remainder of the paper proceeds as follows. Section~\ref{sec:related} situates the study in prior work, and Section~\ref{sec:design} sets out the corpus, masks, requests, and diagnostics. Section~\ref{sec:recovery} presents the article-level link between dating and undated accuracy (RQ1), and Section~\ref{sec:supplied} the date-only and supplied-date probes (RQ2). Section~\ref{sec:scope} maps where these patterns hold across models, horizons, policy regimes, periods, and markets. Section~\ref{sec:evalimpl} sets out the audit procedure. Section~\ref{sec:discussion} discusses why masking alone is structurally limited for macro-financial news and states limitations, and Section~\ref{sec:conclusion} concludes. 

\section{Related literature}\label{sec:related}
Text has long been used to explain interest rates: daily Reuters news and the Bank of Japan's monthly reports for JGB yields \citep{nakatani2020,izumi2010}, the Bank of England's Inflation Report for the long end of the U.K.\ yield curve \citep{hansen2019}, and GPT-classified media reports on ECB policymakers' remarks for euro-area sovereign yields \citep{jurksas2025_communication}. LLMs extend this line of work to direct forecasts, which are evaluated on historical samples \citep{lopezliratang2026,li2026finsaber}.

Research on look-ahead in such evaluations has established three things that we take as given: masked financial text can remain datable, a model can recall from a date alone what followed it, and supplying or shifting a date changes its forecast. What these strands leave open is whether a model's accuracy on undated text depends, article by article, on whether the same model can tell when that text was written. To our knowledge, this link between a model's own dating of masked text and its accuracy on that undated text has not been reported for natural-language financial forecasts, and it is the link we measure. Table~\ref{tab:related} compares the designs of closely related studies; the last column shows where they differ from ours.

\begin{table}[tbp]\centering\footnotesize\setlength{\tabcolsep}{2.5pt}
\caption{Closely related studies and this paper. Date or cutoff control: dates supplied or shifted, cutoffs instructed, or inputs or models compared across cutoffs. Link to forecasts: whether forecast results are related to the model's date recall or its dating of the input. Dash: not identified in the full text we reviewed. Other studies are discussed in the text. Among the studies listed, only this paper splits accuracy on the masked input by the model's own dating of that input.}\label{tab:related}
\fontsize{10}{11}\selectfont\hyphenpenalty=10000\exhyphenpenalty=10000
\begin{tabular}{@{}>{\raggedright\arraybackslash}p{51pt}>{\raggedright\arraybackslash}p{63pt}>{\raggedright\arraybackslash}p{50pt}>{\raggedright\arraybackslash}p{50pt}>{\raggedright\arraybackslash}p{45pt}>{\raggedright\arraybackslash}p{47pt}>{\raggedright\arraybackslash}p{54pt}@{}}
\toprule
Study & Input & Masked & Date or cutoff control & Date-only question & Dating of masked input & Link to forecasts\\\midrule
\citet{sarkar2024} & Earnings calls; bios & Years, months & Cutoff instruction & -- & Year & --\\\relatedrule
\citet{lopezlira2025} & Macro; stocks; WSJ; calls & Firms, dates & Instructed cutoff & Value recall & Date; quarter/\allowbreak year & --\\\relatedrule
\citet{engelberg2025} & News; MD\&A; calls & Entities, dates, numbers; paraphrase & -- & -- & Week, month, year & Identifiable items excluded\\\relatedrule
\citet{gao2025} & Headlines; calls & None & None; pre/post cutoff inputs & Firm--date recall & -- & Forecast $\times$ recall, unmasked input\\\relatedrule
\citet{li2026knowing} & Firm financials; GDP & Period labels (relative) & Pre/post cutoff events & EPS recall from firm, quarter & -- & Error reduction vs.\ memory-use bound, per event\\\relatedrule
\citet{eliseev2026} & Macro series & -- & Moved to 2030 & -- & -- & --\\\relatedrule
\citet{jia2026} & Macro snapshots & Dates & Shown, added, shifted & Outcome recall & Yes & Recall vs.\ correctness\\\relatedrule
\textbf{This paper} & Bond commentary & Dates; digits, calendar terms & True; $-250$ sessions & At true and shifted dates & Year, month & Undated accuracy split by own dating, per article\\
\bottomrule
\end{tabular}
\end{table}

Masking names and dates need not remove temporal information. Equity headlines have been anonymized before evaluation \citep{glasserman2023}, but GPT-4's inferred year remains correlated at 0.79 with the true year of earnings calls stripped of years and months \citep{sarkar2024}. GPT-4o identifies the firm behind most masked earnings-call openings of large technology firms and, for Apple, also the quarter and year \citep{lopezlira2025}, while accounting figures can identify annual earnings releases \citep{levy2026}. Entity neutering repeatedly masks and paraphrases news until a fresh instance of the model no longer identifies the company, up to nine rounds for news; articles whose company or date remains identifiable are excluded rather than used to compare accuracy by recoverability \citep{engelberg2025}. After neutering, GPT-5 nano dates only 0.03\% of news articles to within a week of publication and names the correct year for 5.45\%, below the 6.01\% obtained by always naming the most common year \citep{engelberg2025}; those figures concern neutered firm news, whereas our commentaries keep their prose about market conditions and policy. More aggressive masking can also remove useful economic information: retaining numbers or the names of firms and people restores much of the credit-prediction signal lost by anonymizing earnings calls \citep{wu2026}. A decline in accuracy after masking is therefore ambiguous on its own: it may reflect hindsight that was removed or economic content that was lost. Our design avoids this comparison across masks and instead compares articles within the same mask, by whether the model can date them.

Another literature probes what a model recalls from a date and where its knowledge ends. Given a company and a date, a model's willingness to predict rather than abstain is associated with the return slope of its forecasts on unmasked headlines before the training cutoff \citep{gao2025}. Letting the use of memory vary by event, a lower bound on that use is related, among events whose realized earnings the model recalls from the firm and quarter alone, to the reduction in forecast errors relative to the analyst consensus; replacing fiscal-period labels with relative indices serves as the low-memory benchmark \citep{li2026knowing}. Related tests show the model the ticker or the month in cross-sectional return prediction \citep{yatawara2026}, or compare models trained on successive data vintages \citep{he2026,levy2026}. A stated cutoff is not a sharp boundary: cutoff instructions may leave related knowledge accessible \citep{gao2025prompts,li2026simulated}, dated factual probes show that measured knowledge boundaries can differ from documented cutoffs \citep{qian2026}, and empirical profiles and matched controls help assess apparent boundary effects \citep{li2026fincut,zhang2026leakage}. These probes locate what a model knows about a firm or a period; they do not ask whether the model places the article being scored in that period, which is the diagnostic we use.

Date interventions address a different part of the problem. Dates change answers even where the task does not depend on them: changing the date that chat templates insert into the system prompt changes whether a median 6.6\% of benchmark items are answered correctly, without a consistent direction \citep{zahran2026}. Shifting dates changes macroeconomic forecasts even without a realized future outcome to recall \citep{eliseev2026}. HindsightBench applies shown, masked, added, and shifted dates to vintage-correct U.S.\ macroeconomic snapshots \citep{jia2026}. That study evaluates date shifts against pre-registered regime labels, scores date-only recall against realized outcomes, and relates recall to the correctness of direction calls.\footnote{In a further comparison across dates in that study, none of four models showed a larger shift toward bearish calls on high-recall dates. High recall is defined in its \href{https://github.com/Khaozhe/hindsightbench/tree/ff25e970bfbbc009f6d8ace6024d8859e22cede9/hindsight}{replication materials}: the model recovers the year or recalls the realized direction.} Answers under a shifted date are thus compared either with no realized outcome \citep{eliseev2026} or with regime labels \citep{jia2026}; we compare them, day by day, with the yield change realized after the shifted date, on natural-language commentary that the same model also dates from the masked text.

Three studies are closest to ours. \citet{engelberg2025} exclude the news items that a model can identify; we retain them and ask how much the reported accuracy differs between the articles a model dates correctly and those it does not. \citet{gao2025} interact the forecast from an unmasked headline with firm--date recall to explain realized returns; our diagnostic is the model's dating of the masked text itself, and our outcome is its accuracy on that undated text. HindsightBench relates date-only recall to the correctness of direction calls on macroeconomic snapshots \citep{jia2026}; we work with natural-language bond-market commentary, split the same model's undated accuracy article by article, examine how answers relate to realized directions after a wrongly inferred period, and add a supplied-date intervention on the same article days.

\section{Data and design}\label{sec:design}
\begin{figure*}[!htbp]\centering
\begin{tikzpicture}[font=\footnotesize,>=Latex,node distance=3mm,
  box/.style={draw,rounded corners=2pt,align=left,inner sep=4pt,text width=5.75cm},
  src/.style={draw,rounded corners=2pt,align=center,inner sep=4pt,fill=black!6,text width=2.0cm},
  note/.style={align=left,inner sep=2pt,text width=3.1cm},
  head/.style={font=\small\bfseries,inner sep=0pt}]
\node[head,anchor=north west] (ha) at (0,0) {(a) RQ1: two separate requests on the same undated article};
\node[box,anchor=north west] (m) at (3.05,-0.6) {\textbf{Undated forecast (M)}\\``Will the 10-year JGB yield be higher or lower 20 trading days from today?''\\$\to$ UP or DOWN};
\node[box,below=of m] (ym) {\textbf{Dating request}\\``In which year and month was it published?''\\$\to$ year and month};
\path (m.west) -- (ym.west) coordinate[pos=.5] (ma);
\path (m.east) -- (ym.east) coordinate[pos=.5] (mb);
\node[src,anchor=east] (a) at ([xshift=-7mm]ma) {Masked article for day $t$ (dates removed)};
\node[note,anchor=west] (sp) at ([xshift=6mm]mb) {Forecast accuracy is compared between articles the model places in the correct year and in a wrong year};
\draw[->] (a.east) -- (m.west); \draw[->] (a.east) -- (ym.west);
\draw[->] (m.east) -- (sp.west); \draw[->] (ym.east) -- (sp.west);
\node[head,anchor=north west] (hb) at ([yshift=-6mm]ym.south -| ha.west) {(b) RQ2: the same forecast question with a date supplied};
\node[box,anchor=north west] (do) at ([yshift=-4.5mm]hb.south -| m.west) {\textbf{Date only}\\``Today is [date]. Will the 10-year JGB yield \ldots?''\\{}[date] is the true date $t$ or the shifted date, 250 sessions before $t$};
\node[box,below=of do] (dm) {\textbf{Date line added (DM, SM)}\\forecast question + ``Article date: [date]'' + article\\{}[date] is the true date $t$ (DM) or the shifted date (SM)};
\path (do.east) -- (dm.east) coordinate[pos=.5] (db);
\node[src,anchor=east] (d) at ([xshift=-7mm]do.west) {No article};
\node[src,anchor=east] (b) at ([xshift=-7mm]dm.west) {Same masked article for day $t$};
\node[note,anchor=west] (sc) at ([xshift=6mm]db) {Answers are scored against the outcome $o_t$, the yield move after day $t$, and compared with the shifted outcome $s_t$, the move after the shifted date};
\draw[->] (d.east) -- (do.west); \draw[->] (b.east) -- (dm.west);
\draw[->] (do.east) -- (sc.west); \draw[->] (dm.east) -- (sc.west);
\end{tikzpicture}
\caption{Design. Panel (a): for RQ1, the same model answers two separate requests about the same undated masked article, a 20-day forecast and an estimate of the publication date; whether the estimated year is correct splits the articles on which the forecast is scored. Panel (b): for RQ2, the forecast question is asked with a date supplied, either alone or as a date line on the same masked article; the date is the article's true date or a date 250 trading sessions earlier. Codes are used for the three forecasts on the masked article: M (masked article, no date line), DM (date + masked article, with the true date), and SM (shifted date + masked article). The quoted questions are abbreviated; Appendix~\ref{app:settings} gives the full prompts.}\label{fig:design}
\end{figure*}
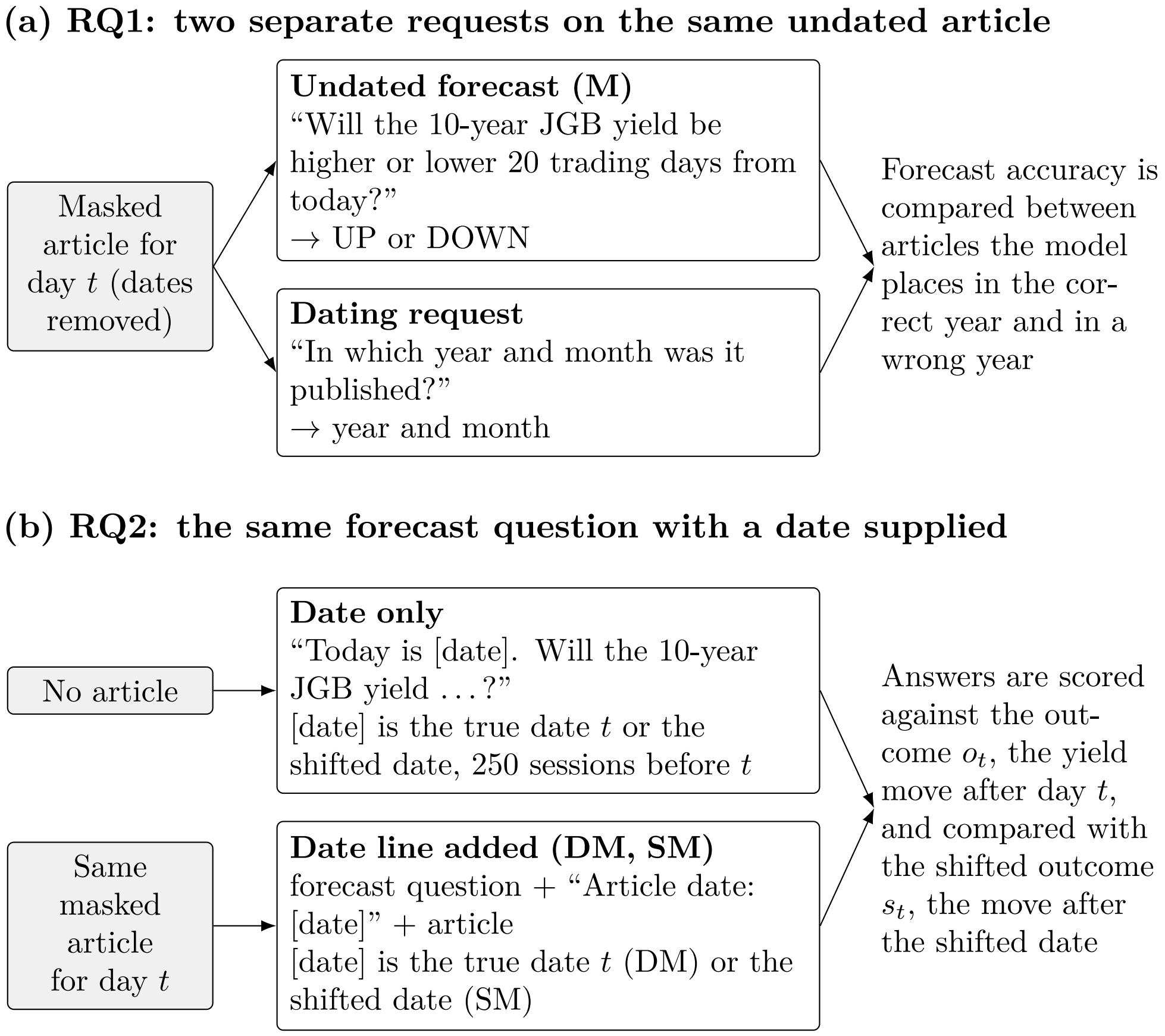

The design has one part for each research question (Figure~\ref{fig:design}). For RQ1, a model receives the same masked article in two separate requests. The forecast request asks whether the 10-year JGB yield will be higher or lower 20 trading days later, and the dating request asks in which year and month the article was published. Neither request contains a date or the answer to the other, so each article's forecast can be linked to the model's own dating of that article without altering the forecast. For RQ2, a date is supplied directly. Date-only requests drop the article and ask the forecast question for a stated date, and date-line requests keep the masked article and add either its true date or a date 250 trading sessions, about one year, earlier. The shifted date has a realized yield change of its own, which lets us check whether answers move toward what followed the supplied date. The subsections below describe the articles and the target, the masks, the requests and models, the diagnostics, and inference. 

\subsection{Articles, target, and sample}\label{sec:auditcorpus}
Our text corpus consists of licensed Reuters Japanese-language morning commentaries on the Japanese government-bond (JGB) market. The series offers one type of daily commentary over eight years with a single benchmark target, in a period in which the Bank of Japan introduced negative interest rates and yield curve control and later adjusted the latter. For each article day, we take the earliest commentary in the series whose Reuters version timestamp precedes 09:00 Tokyo time. The target $o_t$ (o for outcome) is the sign of the change in the Ministry of Finance's 10-year JGB yield from the previous trading day's close to the close 20 trading days after the article day. The commentaries discuss the opening session, overnight Treasury movements, scheduled auctions and purchase operations, and dealers' expectations, so they mainly concern the trading day ahead. The 20-day target therefore extends well beyond the outlook an article states. A one-day target, from the previous close to the close of the article day, lies within that outlook and serves as a comparison (Section~\ref{sec:horizon}). Two simple rules based on past yields score at or below about 50\% on this target: the sign of the previous day's change scores \RulePrevDayBal\% balanced accuracy at 20 days and the sign of the change over the previous 20 sessions \RulePrevTwentyBal\% (Supplement Section~\ref{S-sec:cues}, which also audits what each mask leaves and documents the length of the outlook passages).

The main sample has \NDays{} article days from 2015 to 2022. Of the \PoolTotal{} article days in that period, \PoolPriorUsed{} were used in earlier pilot runs and are set aside, and another \PoolDroppedZero{} are dropped because the one-day or the 20-day change rounds to zero at 0.1~bp. The main sample draws \NDays{} days at random from the remaining \PoolEligible{}. They cover \NMonths{} calendar months, and \ShareUp{}\% of them are followed by a rising yield over 20 days. Because excluding zero changes conditions on the realized outcome, the sample defines a direction task rather than an investable one. A later sample holds 251 article days from January 2025 to January 2026 (Section~\ref{sec:boundary}).

\subsection{Two masks that remove temporal cues in steps}\label{sec:masks}
We remove temporal cues in two steps, so that the link between dating and accuracy can be examined at two levels of remaining information. The primary mask removes explicit dates: the day number in the article's opening line, four-digit years, month--day forms, slash dates, and day numbers followed by a weekday. It leaves standalone months, yield levels, and policy vocabulary. The strong mask, applied to Claude Opus 5.5 and GPT-5.5, also replaces Arabic numerals (including full-width digits), month expressions, and a specified list of Japanese weekday, era, and calendar-period expressions. Table~\ref{tab:maskexample} illustrates both masks on a constructed commentary.

\begin{table*}[!htbp]\centering\footnotesize\setlength{\tabcolsep}{4pt}
\caption{The two masks applied to the body of a constructed commentary. The Japanese text was written for this table in the style of the morning commentaries, with invented figures; it is not an article from the licensed corpus. The masked versions are produced by the code that built the requests. The models receive the Japanese text; the English glosses are for the reader. The headline, byline, and footer are omitted.}\label{tab:maskexample}
\begin{tabular}{@{}>{\raggedright\arraybackslash}p{0.095\linewidth}>{\rightskip=0pt plus 1.5em\relax}p{0.39\linewidth}>{\raggedright\arraybackslash}p{0.46\linewidth}@{}}\toprule
Version & Japanese text (model input) & English gloss\\\midrule
Original & \begin{CJK}{UTF8}{ipxm}［東京 13日 ロイター］ - きょうの円債市場で、国債先物中心限月3月限は前営業日比5銭安の152円10銭付近で始まる見通し。10年最長期国債利回り（長期金利）は0.045\%近辺。日銀は2016年に長短金利操作を導入しており、3月14日の5年債入札を前に、年度末を意識した売りも出やすいという。\end{CJK} & [Tokyo, 13th, Reuters] In the yen bond market today, the lead March JGB futures contract is expected to open around 152.10 yen, down 0.05 yen from the previous session. The newest 10-year JGB yield (the long-term rate) is near 0.045\%. The Bank of Japan introduced yield curve control in 2016, and ahead of the five-year auction on March 14, selling with the fiscal year-end in mind is also likely. \\
\addlinespace[4pt]
Primary mask & \begin{CJK}{UTF8}{ipxm}［東京 ロイター］ - きょうの円債市場で、国債先物中心限月3月限は前営業日比5銭安の152円10銭付近で始まる見通し。10年最長期国債利回り（長期金利）は0.045\%近辺。日銀はX年に長短金利操作を導入しており、X月X日の5年債入札を前に、年度末を意識した売りも出やすいという。\end{CJK} & [Tokyo, Reuters] In the yen bond market today, the lead March JGB futures contract is expected to open around 152.10 yen, down 0.05 yen from the previous session. The newest 10-year JGB yield (the long-term rate) is near 0.045\%. The Bank of Japan introduced yield curve control in year X, and ahead of the five-year auction on month X, day X, selling with the fiscal year-end in mind is also likely. \\
\addlinespace[4pt]
Strong mask & \begin{CJK}{UTF8}{ipxm}［東京 ロイター］ - きょうの円債市場で、国債先物中心限月N月限は前営業日比N銭安のN円N銭付近で始まる見通し。N年最長期国債利回り（長期金利）はN\%近辺。日銀はX年に長短金利操作を導入しており、X月X日のN年債入札を前に、某時期を意識した売りも出やすいという。\end{CJK} & [Tokyo, Reuters] In the yen bond market today, the lead month-N JGB futures contract is expected to open around N yen and N sen, down N sen from the previous session. The newest N-year JGB yield (the long-term rate) is near N\%. The Bank of Japan introduced yield curve control in year X, and ahead of the N-year auction on month X, day X, selling with [period] in mind is also likely. \\
\bottomrule

\end{tabular}\end{table*}

Explicit dates are sparse in these commentaries, so the primary mask changes little of the text. In the main sample it changes the opening line of all \MaskOpeningN{} articles, a four-digit year in \MaskYearN{}, and a month--day form in \MaskMonthDayN{}, while \CueDayOf{} articles keep a day-of-month phrase of the form ``on the $N$th'' without a month. After the primary mask, every input still contains a yield level, and most still contain a month name or policy vocabulary.

Both masks leave the byline, contact information, and terminal footer around the commentary intact, and the format of these parts varies across years. Grouping articles by byline and footer patterns alone identifies the correct year on \CueRuleYear\% of days, against \CueBase\% for always naming the most common year. To check that the results do not rest on these marks, we repeat the strong-mask dating and forecast requests for Claude Opus 5.5 after removing the byline, contact lines, and footer.

\subsection{Requests and models}\label{sec:interventions}
Table~\ref{tab:conditions} lists the requests. Codes mark only the three forecasts on the masked article, which differ in the date line alone: M (masked article alone), DM (date + masked article, with the article's own date), and SM (shifted date + masked article).

\emph{RQ1: two requests on undated text.} The \emph{undated forecast} (M) presents the masked article without a date and asks for the 20-day yield direction. The \emph{dating request} presents the same masked article and asks for its publication year and month.

\emph{RQ2: supplied dates.} Two requests add a date line to the same masked article: the \emph{true-date} forecast (DM) gives the article's own date, and the \emph{shifted-date} forecast (SM) gives a date 250 trading sessions earlier. Two \emph{date-only} requests drop the article and state only the true date or the shifted date; we call their answers the true and the shifted date-only answers. A shift of 250 sessions, about one year, keeps the supplied date in nearly the same part of the calendar year as the article. Each shifted date has its own realized outcome, $s_t$ (s for shifted), the 20-day direction after the shifted date. The true outcome $o_t$ and the shifted outcome $s_t$ differ on \NDiscordant{} of the \NDays{} days, which is what lets us tell answers that follow the article day from answers that follow the shifted date.

Two comparisons complete the set: the original article with its date line, which we label \emph{Unmasked}, and one-day versions of selected requests. Under the strong mask, Claude Opus 5.5 and GPT-5.5 each answered the undated forecast, the dating request, and the shifted-date forecast once; Claude Opus 5.5 also answered the first two once more after the byline and footer were removed.

\begin{table*}[!htbp]\centering\footnotesize\setlength{\tabcolsep}{4pt}
\caption{Requests, masks, and models (main sample, 20-day horizon). Panel~A defines each request by the article text and the date line it contains. Every request asks for the 20-day yield direction, except the dating request, which asks for the year and month of publication. Panel~B marks the requests each model answered; Strong: the strong-mask versions of the undated forecast, the dating request, and the shifted-date forecast. Knowledge boundary: the provider's documented cutoff (for Anthropic models, the reliable-knowledge and training-data cutoffs). Table~\ref{tab:settings} lists one-day versions, second runs, and the later sample.}\label{tab:conditions}
Panel A: requests.

\smallskip
\begin{tabular}{@{}llll@{}}\toprule
Request & Code & Article text & Date line\\\midrule
\multicolumn{4}{@{}l}{\textbf{RQ1: two requests on undated text}}\\
\quad Undated forecast & M & primary mask & none\\
\quad Dating request & -- & primary mask & none\\
\midrule
\multicolumn{4}{@{}l}{\textbf{RQ2: supplied dates}}\\
\quad True-date forecast & DM & primary mask & true date\\
\quad Shifted-date forecast & SM & primary mask & 250 sessions earlier\\
\quad Date only (true) & -- & none & true date\\
\quad Date only (shifted) & -- & none & 250 sessions earlier\\
\midrule
\multicolumn{4}{@{}l}{\textbf{Comparisons}}\\
\quad Unmasked & -- & original article & true date\\
\quad Strong-mask versions & -- & strong mask & as above\\
\bottomrule\end{tabular}

\medskip
Panel B: models and the requests they answered.

\smallskip
\fitwidth{\begin{tabular}{@{}lllcccccccc@{}}\toprule
& & & & & & & \multicolumn{2}{c}{Date only} & & \\\cmidrule(lr){8-9}
Model & Provider & Knowledge boundary & Unmasked & M & DM & SM & true & shifted & Dating & Strong\\\midrule
Claude Opus 5.5 & Anthropic & 2026-06 / 2026-06 & \checkmark & \checkmark & \checkmark & \checkmark & \checkmark & \checkmark & \checkmark & \checkmark\\
Claude Haiku 5.5 & Anthropic & 2026-06 / 2026-06 & \checkmark & \checkmark & \checkmark & \checkmark & \checkmark & \checkmark & \checkmark & \\
Claude Opus 4.5 & Anthropic & 2025-05 / 2025-08 & \checkmark & \checkmark & \checkmark & \checkmark & \checkmark & \checkmark & \checkmark & \\
Claude Sonnet 4.5 & Anthropic & 2025-01 / 2025-07 & \checkmark & \checkmark & \checkmark & \checkmark & \checkmark & \checkmark & \checkmark & \\
Claude Haiku 4.5 & Anthropic & 2025-02 / 2025-07 & \checkmark & \checkmark & \checkmark & \checkmark & \checkmark & \checkmark & \checkmark & \\
GPT-5.5 & OpenAI & 2025-12 & & \checkmark & \checkmark & \checkmark & \checkmark & \checkmark & \checkmark & \checkmark\\
GPT-5.4-mini & OpenAI & 2025-08 & \checkmark & \checkmark & \checkmark & \checkmark & & & & \\
GPT-5 & OpenAI & 2024-09 & \checkmark & \checkmark & & & \checkmark & & \checkmark & \\
o3 & OpenAI & 2024-06 & \checkmark & \checkmark & & & \checkmark & & \checkmark & \\
GPT-4.1 & OpenAI & 2024-06 & \checkmark & \checkmark & \checkmark & & \checkmark & & & \\
\bottomrule\end{tabular}}\end{table*}

We evaluate ten models from two providers (Panel~B of Table~\ref{tab:conditions}); every documented knowledge boundary falls after the main sample. Claude Opus 5.5 and GPT-5.5, the two models with the highest undated accuracy, also answered the strong-mask requests and are the focus of Sections~\ref{sec:recovery} and~\ref{sec:supplied}. Six models answered all four article requests (Unmasked, M, DM, and SM) and are referred to as the models with complete article conditions, and eight have the undated, date-only, and dating answers that Section~\ref{sec:recovery} compares across models. Appendix~\ref{app:settings} gives the exact model identifiers, request settings, and prompts.

Models receive identical prompts for each request, but their reasoning settings and output caps differ (Table~\ref{tab:settings}). Under both masks, the main comparisons for GPT-5.5 use a 900-token cap for undated forecasts and a 4,000-token cap for dating and shifted-date forecasts (Supplement Section~\ref{S-sec:gpt55detail}). The date-only prompts also differ from the article prompts in their opening wording as well as in omitting the article. Answers are parsed by a fixed rule that takes the first UP or DOWN (or its Japanese equivalent); an answer without either counts as wrong.

\subsection{Diagnostics and the explanations they separate}\label{sec:metricanddiag}
All accuracy levels and differences on the Japanese sample use balanced accuracy, the average of the hit rates on rising and falling days. For answers $A$ and outcomes $y$, it is
\[
B(A,y)=\tfrac{1}{2}\bigl(\Pr(A=y\mid y=\text{UP})+\Pr(A=y\mid y=\text{DOWN})\bigr),
\]
with invalid answers counted as misses. Any constant UP or DOWN answer therefore scores 50\%.

Each diagnostic is chosen to separate date-linked answers from a specific alternative, and Table~\ref{tab:diagdefs} lists them by research question with the role of each. For RQ1, the prerequisite is that models can date the masked text at all, which we check against a permutation benchmark: the 97.5th percentile of the exact-year share when the model's dating answers are reassigned to articles at random. The central diagnostic is the \emph{year split}, the difference in undated balanced accuracy between the articles the model places in the correct year and those it places in a wrong year. A zero difference is what accuracy unrelated to dating would produce, provided the two groups are otherwise comparable. A positive year split could still arise if datable articles were simply easier to forecast, so a supporting diagnostic, the \emph{directional shift}, looks inside the misdated articles and asks whether answers lean toward what happened after the period the model inferred (Section~\ref{sec:lean}).

For RQ2, date-only accuracy shows what a model recalls from a date without any text. On the article, the first comparison is the change in accuracy when a true or a shifted date line is added. Because a contradicting date could lower accuracy merely by confusing the model, the central diagnostic, \emph{shifted-date following}, measures whether answers move toward the outcome after the supplied date: it is the rise in balanced agreement with $s$ from the undated to the shifted-date forecast, $B(\text{SM},s)-B(\text{M},s)$, on common days. Two further diagnostics support it. \emph{Date-only concordance} asks whether the shifted-date forecast sides with the model's own date-only answer: it is the share of shifted-date forecasts that agree with the shifted date-only answer on days when that answer disagrees with the undated forecast, and we also report a version that balances the days on which the shifted date-only answer is UP and DOWN. The \emph{level-only control} checks that following does not come from a rule that answers only from whether the yield before the article day was above or below the yield before the shifted date; such a rule cannot raise the control above \PropOneBound{} points, and Supplement Section~\ref{S-sec:levelrule} defines the control and proves the bound.

\begin{table*}[!htbp]\centering\footnotesize\setlength{\tabcolsep}{4pt}
\caption{Central and supporting diagnostics by research question. The central diagnostic of each question is in bold, with the diagnostics that support it listed beneath. $B$: balanced accuracy; $s$: outcome after the shifted date; M and SM: undated and shifted-date forecasts (Table~\ref{tab:conditions}). Accuracy levels and date-line contrasts are not listed; the text describes each diagnostic.}\label{tab:diagdefs}
\begin{tabular}{@{}>{\raggedright\arraybackslash}p{0.24\linewidth}>{\raggedright\arraybackslash}p{0.36\linewidth}>{\raggedright\arraybackslash}p{0.34\linewidth}@{}}\toprule
Diagnostic & Question it answers & How it is measured\\\midrule
\multicolumn{3}{@{}l}{\emph{RQ1: the model's own dating (Section~\ref{sec:recovery})}}\\\addlinespace[2pt]
\textbf{Year split} & \textbf{Is undated accuracy concentrated in the articles the model dates correctly?} & undated accuracy on correct-year minus wrong-year articles\\\addlinespace[2pt]
\quad Dating accuracy (prerequisite) & Can the model date the masked text at all? & exact-year share against a permutation benchmark\\\addlinespace[2pt]
\quad Directional shift (support) & On misdated articles, do answers lean toward the period the model inferred? & accuracy on same-direction minus opposite-direction articles\\
\midrule
\multicolumn{3}{@{}l}{\emph{RQ2: supplied dates (Section~\ref{sec:supplied})}}\\\addlinespace[2pt]
\textbf{Following} & \textbf{Under a shifted date, do answers move toward the outcome after that date?} & $B(\text{SM},s)-B(\text{M},s)$\\\addlinespace[2pt]
\quad Concordance (support) & Does the shifted-date forecast side with the model's own date-only answer? & share of SM equal to the shifted date-only answer, where that answer differs from M\\\addlinespace[2pt]
\quad Level-only control (support) & Does agreement with $s$ exceed what a rule using only the sign of the yield-level difference can reach? & agreement with $s$, compared with the bound for such a rule\\
\bottomrule\end{tabular}\end{table*}

\subsection{Inference}\label{sec:inference}
\emph{Intervals and dependence.} Intervals are 95\% percentile intervals from \BlockReplicates{} bootstrap draws of the \NMonths{} calendar months (20-day circular blocks in the later sample), with both sides of a difference drawn together. Twenty-day windows overlap, so neighboring days are dependent; Supplement Section~\ref{S-sec:inferencedetail} repeats the paired date-line contrasts DM$-$M and SM$-$M with three- and six-month blocks and on non-overlapping windows, and the dating-linkage comparisons of Sections~\ref{sec:linkage} and~\ref{sec:lean} with the blocks, which change the position of the interval relative to zero for none of the \DepNCentral{} central comparisons.

\emph{Multiple comparisons.} Holm's adjustment is applied within families defined over the six models with complete article conditions, each family pooling the related quantities across those models, with the paired comparison of the true-date forecast and the true date-only answer forming a separate five-test family. The year split, the directional shift, and the other comparisons of Section~\ref{sec:recovery} are unadjusted, and GPT-5.5, GPT-5, and o3 lie outside these families with unadjusted 95\% intervals.

\emph{What was fixed in advance.} The four date conditions and the 20-day horizon were set on pilot articles that are excluded from the main sample. The level and following diagnostics (the level-only control, shifted-date following, and the supplementary opposed-day SM$-$M contrast), the yield-curve-control split, the splits by the model's own dating, the model grouping, and the basis-point quantities were defined on the main sample. Prompts, parsing rules, and quantities are fixed in versioned specifications.

\section{Main results: undated accuracy and the model's own dating (RQ1)}\label{sec:recovery}\label{sec:core}
\begin{table*}[!htb]\centering\small
\caption{Overview of the eight models with undated, date-only, and dating answers (main sample, 20 days, primary mask). Date only and Undated: balanced accuracy (\%). Exact year: share of articles for which the dating answer names the correct year (\%). Year split: undated balanced accuracy on correct-year minus wrong-year articles (percentage points, month-cluster 95\% intervals). Group (a): the intervals of undated accuracy and of the year split lie above 50\% and above zero; (b): not (a), and the interval of date-only accuracy lies above 50\%; (c): otherwise. An unreadable year counts as wrong in the exact-year share and is excluded from the year split. Claude Haiku 4.5's date-only score lies below 50\% because about a third of its answers give no direction and count as wrong (Table~\ref{tab:dateonly}). Intervals are unadjusted; Claude Opus 4.5's date-only interval does not survive Holm adjustment (Section~\ref{sec:dateonly}).}\label{tab:types}
\begin{tabular}{@{}lrrcl@{}}\toprule
Model & Date only & Undated & Exact year & Year split\\\midrule
\csname @@input\endcsname \jfdsdir tables/model-types.tex
\end{tabular}\end{table*}

This section answers RQ1 in four steps: whether masked articles can still be dated (Section~\ref{sec:datable}), whether undated accuracy differs between the articles a model dates correctly and those it does not (Section~\ref{sec:linkage}), whether answers on misdated articles lean toward the period the model inferred (Section~\ref{sec:lean}), and whether datable articles are simply easier to forecast (Section~\ref{sec:linkagecontrols}). 

Table~\ref{tab:types} gives an overview. Without any date, the two leading models forecast the 20-day direction well above chance: under the primary mask, balanced accuracy is \OpusM\% \OpusMci{} for Claude Opus 5.5 and \GfM\% \GfMci{} for GPT-5.5. Both name the publication year of most articles, both answer the 20-day question accurately from the date alone, and for both the undated accuracy is higher on the articles they place in the correct year. In the other six models these properties do not come together (groups (b) and (c) of the table; Section~\ref{sec:diagmatrix}), so the rest of this section examines the two leading models.

\subsection{Masked articles remain datable}\label{sec:datable}
Removing explicit dates leaves enough temporal signal for models to date the articles, as already documented for other financial texts \citep{sarkar2024,lopezlira2025}. Every model given the dating request names the true year more often than its permutation benchmark (Table~\ref{tab:types}; Supplement Table~\ref{S-tab:datable}). Under the primary mask, Claude Opus 5.5 names the exact year of \OpusYear\% of the articles and GPT-5.5 of \GfYear\%. Under the strong mask, which removes all Arabic numerals and the listed calendar expressions, they still name it for \OpusYearStrong\% and \GfYearStrong\%, far above the permutation benchmark of \OpusYearStrongPerm\% for Claude Opus 5.5.

The signal does not rest on the byline and footer formats that vary across years (Section~\ref{sec:masks}). Removing them from the strong-mask input leaves Claude Opus 5.5's exact-year share at \TrimYear\%, against \OpusYearStrong\% before removal; what remains is the commentary prose and its wire-service formatting. Models can thus tell when most of these undated articles were written.

\subsection{Accuracy is concentrated in correctly dated articles}\label{sec:linkage}
For both leading models, undated accuracy is concentrated in the articles the model dates correctly (Table~\ref{tab:linkage}). Under the primary mask, Claude Opus 5.5 reaches \LinkWHit\% balanced accuracy on the articles it places in the correct year and \LinkWMiss\% on those it places in a wrong year, a difference of \LinkWDiff{} points. GPT-5.5 reaches \GfWHit\% and \GfWMiss\%, a difference of \GfWDiff{} points. On wrong-year articles, both point estimates are close to the 50\% of a constant answer. Under this mask, however, the wrong-year group is small (\LinkWMissN{} articles for Claude Opus 5.5), and the two groups differ in period and in their mix of rising and falling days.

The strong mask gives a more balanced comparison, because nearly half the articles are then placed in a wrong year, and it separates the two models. For Claude Opus 5.5 the gap persists: balanced accuracy is \LinkSHit\% on correct-year articles and \LinkSMiss\% on wrong-year articles, a difference of \LinkSDiff{} points. For GPT-5.5 the year split narrows to \GfSDiff{} points, with an interval that includes zero, and Claude Opus 5.5's gap is \TwoDiffS{} points larger. Two models with similar aggregate dating and forecast scores thus differ in how the two are related across articles.

For GPT-5.5 under the strong mask, the year split is the quantity we read, because it was fixed as the primary quantity before these requests were sent. A split by year and month, computed afterwards, gives \GfSMonth{} points with a lower bound just above zero, so the undetected year split does not rule out a weaker link for this model.

Later articles are harder to date, so Table~\ref{tab:linkage} also compares articles within the same sub-period (before or from March 19, 2021, the start of a new yield-curve-control band period) and the same realized direction; this changes the estimates little. A second run of Claude Opus 5.5's undated forecasts under the primary mask, split by the same dating answers, also gives a gap whose interval excludes zero. After the byline and footer are removed from the strong-mask input, Claude Opus 5.5's gap is \TrimDiff{} points, while its overall accuracy is \TrimB\%, against \OpusMS\% before removal.

The strong mask also lowers overall undated accuracy, to \OpusMS\% \OpusMSci{} for Claude Opus 5.5 and \GfMS\% \GfMSci{} for GPT-5.5. This fall could reflect removed hindsight, lost economic information, or both (Section~\ref{sec:related}); the dating split compares articles within a mask.

\begin{table*}[!htbp]\centering\footnotesize\setlength{\tabcolsep}{4pt}
\caption{Undated 20-day balanced accuracy by each model's own dating (main sample). Correct / Wrong: balanced accuracy (\%) and number of articles. Year: correct or wrong year; year--month: within one month or off by at least two months; unreadable dates are excluded. Difference: percentage points with month-cluster 95\% intervals. Stratified: differences within sub-period (before / from March 19, 2021) and realized direction, weighted by wrong-year counts. The input without byline, contact lines, and footer was dated and answered once by Claude Opus 5.5 only.}\label{tab:linkage}
\fitwidth{\begin{tabular}{@{}>{\raggedright\arraybackslash}p{18em}lll@{}}\toprule
Split & Correct & Wrong & Difference\\\midrule
\emph{Panel A: Claude Opus 5.5} & & & \\
Primary mask: year, first run & 81.2 (258) & 50.4 (40) & +30.8 [+16.7, +45.4] \\
Primary mask: year, second run & 81.7 (258) & 59.2 (40) & +22.5 [+7.7, +35.8] \\
Primary mask: year--month, first run & 82.8 (236) & 54.4 (61) & +28.5 [+16.0, +40.8] \\
Primary mask: year, stratified &  &  & +27.5 [+11.2, +42.1] \\
\midrule
Strong mask: year & 72.1 (159) & 51.4 (140) & +20.7 [+9.2, +32.4] \\
Strong mask: year--month & 73.5 (125) & 53.2 (173) & +20.4 [+9.3, +32.2] \\
Strong mask: year, stratified &  &  & +20.8 [+8.0, +33.9] \\
\midrule
Strong mask without byline and footer: year & 68.8 (157) & 54.9 (142) & +13.9 [+2.5, +25.3] \\
Strong mask without byline and footer: year, stratified &  &  & +14.1 [+2.5, +25.9] \\
\midrule
\emph{Panel B: GPT-5.5} & & & \\
Primary mask: year & 72.6 (247) & 53.0 (53) & +19.6 [+4.8, +35.8] \\
Primary mask: year--month & 74.3 (229) & 52.0 (71) & +22.3 [+9.7, +35.1] \\
Primary mask: year, stratified &  &  & +20.6 [+5.5, +35.2] \\
\midrule
Strong mask: year & 64.4 (152) & 57.1 (148) & +7.3 [$-$3.8, +18.6] \\
Strong mask: year--month & 67.6 (117) & 56.4 (183) & +11.2 [+0.1, +21.9] \\
Strong mask: year, stratified &  &  & +6.9 [$-$4.5, +19.5] \\
\bottomrule

\end{tabular}}\end{table*}

\subsection{Misdated articles: do answers lean toward the inferred period?}\label{sec:lean}
Misdated articles offer a sharper check than the year split. Consider a hypothetical article after which yields fell. If the model places it in a month after which yields rose and its answer draws on that month, it answers UP and is scored wrong. If it places the article in a month after which yields also fell, the same tendency produces DOWN and is scored right. Answers that lean toward the inferred period should therefore be more accurate when the yield moved in the same direction after the inferred month as after the true date, and less accurate when it moved in the opposite direction. Answers unrelated to the inferred period would be about equally accurate in the two cases, provided the two groups of articles are otherwise comparable.

We apply this check to the articles a model dates at least two months away from the true month. For each, we take the realized 20-day direction after the trading day in the inferred month whose calendar day is closest to that of the article, and we compare accuracy against the true outcome $o_t$ between same-direction and opposite-direction articles (Table~\ref{tab:linkagefollowing}).

Under the primary mask, only \LinkGWN{} of Claude Opus 5.5's articles qualify, and its two runs differ in whether the interval includes zero (Table~\ref{tab:linkagefollowing}). With so few articles, we rest the reading on the strong mask, where the misdated group is large. When Claude Opus 5.5 misdates a strong-mask article, its undated answers lean toward what happened after the period it inferred. With rising and falling days balanced within each group, its accuracy is \LinkJSConc\% on same-direction articles and \LinkJSDisc\% on opposite-direction articles, a difference of \LinkJS{} points, and the estimate is similar within sub-period and realized direction (\LinkJSStrat{}). For GPT-5.5 the balanced difference is positive under both masks, but both intervals include zero (\GfLeanW{} points on \GfLeanWN{} primary-mask articles and \GfLeanS{} points on \GfLeanSN{} strong-mask articles). For Claude Opus 5.5 under the strong mask, the direction of the errors thus adds evidence beyond the year split.

\begin{table*}[!htbp]\centering\footnotesize\setlength{\tabcolsep}{7pt}
\caption{Undated answers on articles dated at least two months away (Claude Opus 5.5, main sample, 20 days). Same / Opposite direction: the yield moved in the same or the opposite direction after the inferred month as after the true date $t$; the columns give the number of articles and balanced accuracy (\%) against the true outcome $o$. Articles whose 20-day change after the inferred month rounds to zero are excluded (\LinkGSDropped{} of \LinkSMonthMissN{} strong-mask articles). First / second run: two runs of the undated forecast, split by the same dating answers. Difference: same minus opposite direction, with rising and falling days balanced within each group or unweighted, in percentage points with month-cluster 95\% intervals.}\label{tab:linkagefollowing}
\fitwidth{\begin{tabular}{@{}>{\raggedright\arraybackslash}p{11.5em}lllll@{}}\toprule
& \begin{tabular}[b]{@{}l@{}}Articles\\(same / opposite)\end{tabular} & \begin{tabular}[b]{@{}l@{}}Same\\direction\end{tabular} & \begin{tabular}[b]{@{}l@{}}Opposite\\direction\end{tabular} & \shortstack[l]{Difference\\(balanced)} & \shortstack[l]{Difference\\(unweighted)}\\\midrule
Primary mask, first run & 61 (32/29) & 62.4 & 42.6 & \begin{tabular}[t]{@{}l@{}}+19.8\\{[}$-$11.0, +46.8]\end{tabular} & \begin{tabular}[t]{@{}l@{}}+17.7\\{[}$-$8.2, +42.8]\end{tabular} \\
Primary mask, second run & 61 (32/29) & 69.0 & 31.5 & \begin{tabular}[t]{@{}l@{}}+37.5\\{[}+9.7, +60.9]\end{tabular} & \begin{tabular}[t]{@{}l@{}}+34.3\\{[}+9.4, +57.2]\end{tabular} \\
Strong mask & 171 (85/86) & 62.7 & 43.0 & \begin{tabular}[t]{@{}l@{}}+19.6\\{[}+5.4, +33.0]\end{tabular} & \begin{tabular}[t]{@{}l@{}}+24.0\\{[}+8.4, +38.2]\end{tabular} \\
\bottomrule

\end{tabular}}\end{table*}

\subsection{Are datable articles simply easier to forecast?}\label{sec:linkagecontrols}
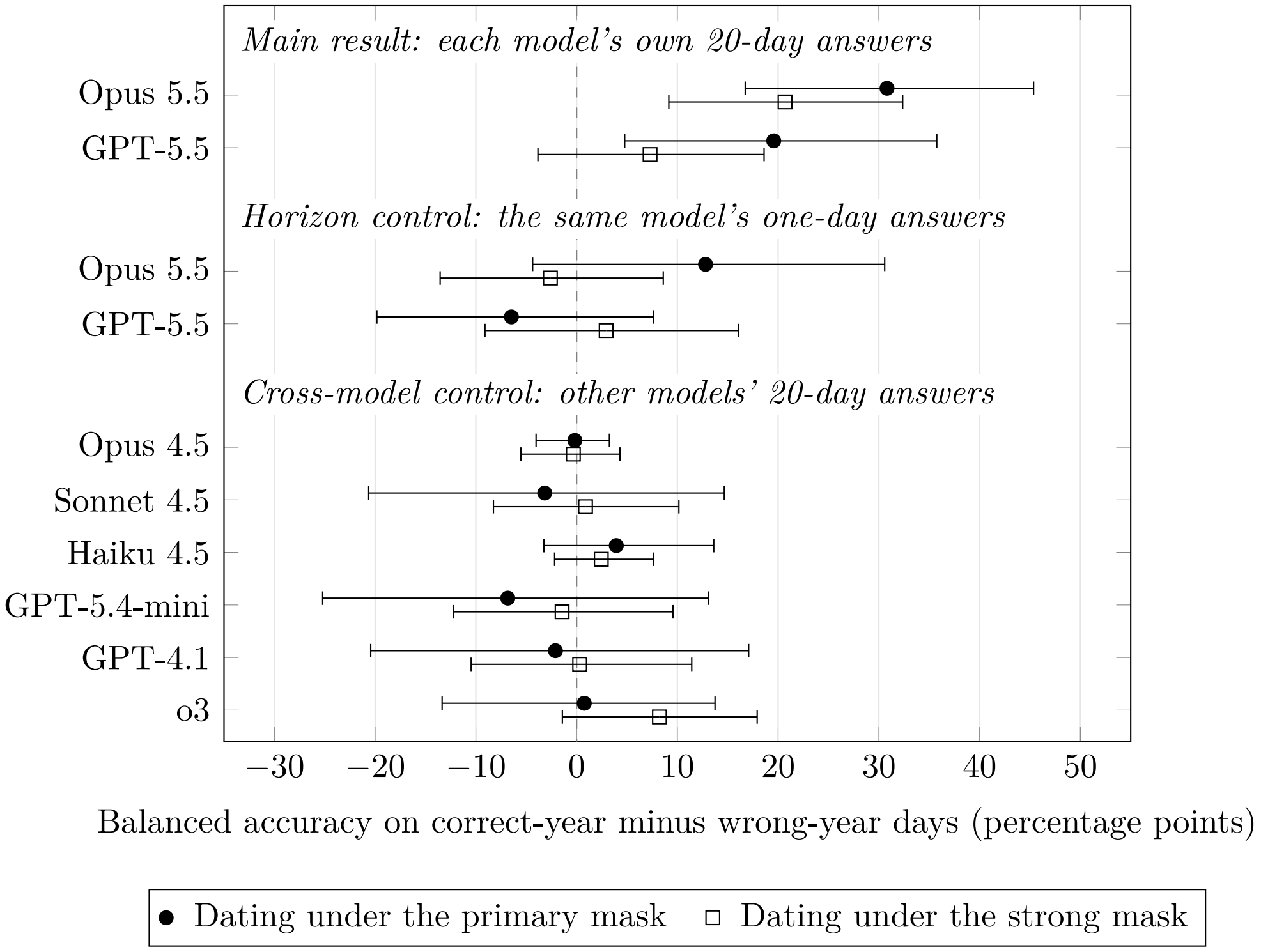
\begin{figure*}[!htbp]\centering
\begin{tikzpicture}
\begin{axis}[width=.8\linewidth,height=9.2cm,xmin=-35,xmax=55,ymin=-.7,ymax=13.3,
ytick={1.00,2.00,4.35,5.35,7.70,8.70,9.70,10.70,11.70,12.70},yticklabels={{Opus 5.5},{GPT-5.5},{Opus 5.5},{GPT-5.5},{Opus 4.5},{Sonnet 4.5},{Haiku 4.5},{GPT-5.4-mini},{GPT-4.1},{o3}},y dir=reverse,
xlabel={Balanced accuracy on correct-year minus wrong-year days (percentage points)},tick label style={font=\footnotesize},label style={font=\footnotesize},
legend cell align=left,legend style={font=\footnotesize,/tikz/every odd column/.append style={column sep=0.35em},/tikz/every even column/.append style={column sep=0.8em},at={(.5,-.2)},anchor=north,legend columns=2},xmajorgrids,grid style={gray!20}]
\addplot[gray,dashed,no marks,forget plot] coordinates {(0,-.7)(0,13.3)};
\node[anchor=west,font=\footnotesize\itshape,fill=white,inner sep=1.5pt] at (axis cs:-34,0.00) {Main result: each model's own 20-day answers};
\node[anchor=west,font=\footnotesize\itshape,fill=white,inner sep=1.5pt] at (axis cs:-34,3.35) {Horizon control: the same model's one-day answers};
\node[anchor=west,font=\footnotesize\itshape,fill=white,inner sep=1.5pt] at (axis cs:-34,6.70) {Cross-model control: other models' 20-day answers};
\addplot[only marks,black,mark=*,error bars/.cd,x dir=both,x explicit] coordinates {(30.8089,0.87) += (14.5518,0) -= (14.0753,0)(19.5641,1.87) += (16.1873,0) -= (14.7917,0)(12.7965,4.22) += (17.7842,0) -= (17.1611,0)(-6.4743,5.22) += (14.1222,0) -= (13.3518,0)(-0.1755,7.57) += (3.4279,0) -= (3.8498,0)(-3.1629,8.57) += (17.8195,0) -= (17.4723,0)(3.9393,9.57) += (9.6755,0) -= (7.1892,0)(-6.8327,10.57) += (19.9001,0) -= (18.3739,0)(-2.1013,11.57) += (19.1799,0) -= (18.3365,0)(0.7611,12.57) += (12.9770,0) -= (14.1136,0)};
\addlegendentry{Dating under the primary mask}
\addplot[only marks,black,mark=square,error bars/.cd,x dir=both,x explicit] coordinates {(20.6898,1.13) += (11.6763,0) -= (11.5374,0)(7.2908,2.13) += (11.3172,0) -= (11.1290,0)(-2.6029,4.48) += (11.2057,0) -= (10.9448,0)(2.9315,5.48) += (13.1436,0) -= (12.0272,0)(-0.3232,7.83) += (4.6293,0) -= (5.2027,0)(0.8845,8.83) += (9.2691,0) -= (9.1411,0)(2.4485,9.83) += (5.1790,0) -= (4.6320,0)(-1.4405,10.83) += (11.0021,0) -= (10.8105,0)(0.3024,11.83) += (11.1251,0) -= (10.7712,0)(8.2219,12.83) += (9.7006,0) -= (9.6372,0)};
\addlegendentry{Dating under the strong mask}
\end{axis}
\end{tikzpicture}
\caption{The year split in the main result and in two controls (main sample; differences in balanced accuracy between correct-year and wrong-year articles, with month-cluster 95\% intervals). Top: each model's undated 20-day answers split by its own dating under the same mask (Table~\ref{tab:linkage}). Middle: the same model's one-day answers on primary-mask text, split by the same dating. Bottom: the undated 20-day answers of six other models on primary-mask text, split by the dating of Claude Opus 5.5.}\label{fig:linkagecontrols}
\end{figure*}
Both patterns above could arise without any use of period information if the articles a model can date also contain more predictive content. That explanation makes a prediction: the advantage of datable articles should also appear in answers that share the content but have little to gain from knowing the date. We examine two such sets of answers with the same dating split (Figure~\ref{fig:linkagecontrols}): the same model's one-day forecasts, where a supplied date adds little (Section~\ref{sec:robust}), and the 20-day forecasts of other models.

Neither control shows the pattern of the main result, which narrows the content-difficulty explanation without removing it. At the one-day horizon, neither model has a gap between correct-year and wrong-year articles whose interval excludes zero with either mask's dating (the one-day answers are to primary-mask text), and under the primary mask the 20-day gap exceeds the one-day gap by \GfGapW{} points for GPT-5.5 and by \LinkGapW{} points for Claude Opus 5.5. Applying Claude Opus 5.5's dating split to the undated 20-day answers of six other models likewise gives no gap whose interval excludes zero, and their answers on misdated articles show no balanced shift toward the inferred period whose interval excludes zero (Supplement Section~\ref{S-sec:linkagecontrols}). Holding the article fixed in a regression on the eight models of Table~\ref{tab:types} gives the same picture: under the primary mask, the coefficient on naming the correct year is \AfeOpus{} points for Claude Opus 5.5 and \AfeGpt{} points for GPT-5.5, and lies between \AfeOtherLow{} and \AfeOtherHigh{} points, with intervals that include zero, for the other six (Supplement Table~\ref{S-tab:articleeffects}).

Three observations keep the alternative open. First, splitting other models' answers by GPT-5.5's dating can produce a gap: \GfOtherOpusW{} points for Claude Opus 5.5's answers under the primary-mask split and \GfOtherOThreeS{} points for o3's answers under the strong-mask split. The gap in o3's answers is what one would expect if the articles GPT-5.5 can date were also more predictable for another model. Second, GPT-5.4-mini's answers show a balanced shift of \GfLeanOtherMini{} points between the same-direction and opposite-direction groups built from GPT-5.5's strong-mask misdating. Third, the link is not detected when the two leading models are compared with each other under the strong mask: a common coefficient for the two is \AfePairStrong{} points. A model that misdates an article is right on \AfeOpusOnlyGpt\% (GPT-5.5) and \AfeGptOnlyOpus\% (Claude Opus 5.5) of the articles that the other model dates correctly, against \AfeNeitherGpt\% and \AfeNeitherOpus\% of those that both misdate (unweighted shares of correct answers). Articles that are easier for both models would produce this pattern, and so would period information that a forecast uses but a separate dating request does not always elicit.

\section{Supplied dates: recall and intervention (RQ2)}\label{sec:supplied}
Section~\ref{sec:recovery} related two answers of the same model across articles. This section manipulates the date directly, in three steps: whether a date alone lets the models name the realized direction (Section~\ref{sec:dateonly}), how a true or a shifted date line changes accuracy on the same masked article (Section~\ref{sec:contrastrobust}), and whether the loss of accuracy under a shifted date is confusion or movement toward what followed that date (Section~\ref{sec:conflict}). Section~\ref{sec:econ} restates the contrasts of both sections in basis points. For both leading models, the answers are tied to the supplied date at each step. 

\subsection{The date alone is enough for the two leading models}\label{sec:dateonly}\label{sec:paired}
Given a date and no article, the two models with the highest undated accuracy name the realized 20-day direction with about 90\% balanced accuracy. It is \OpusDO\% \OpusDOci{} for Claude Opus 5.5 (Table~\ref{tab:dateonly}) and \GfDO\% \GfDOci{} for GPT-5.5 (Table~\ref{tab:types}), well above their undated accuracy on the articles themselves. The shifted dates give the same picture (\OpusDOF\% and \GfDOF\% against the outcome after the shifted date), as does a second run of Claude Opus 5.5. For these historical dates, the realized direction is information that the models hold independently of any text.

For Claude Opus 5.5, adding the article to the true date changes almost nothing: the true-date forecast and the date-only answer give the same direction on \PairedOpusSameN{} of \PairedOpusTotalN{} days, and their balanced accuracy differs by \PairedOpusDiff{} points. Once the date is known, the answer is nearly the one the date alone produces. Because the two prompts also differ in their opening words, the comparison leaves open how much the article itself adds; Supplement Section~\ref{S-sec:pairedaux} repeats it for two other models.

Date-only recall varies widely across the other models. o3 and GPT-5 also exceed 50\% (Table~\ref{tab:types}), whereas the weaker evidence for Claude Opus 4.5 does not survive Holm adjustment. The other Anthropic models score near or below 50\%; for Claude Haiku 4.5, the fixed parser scores the first direction mentioned in refusals that name both directions.

\begin{table*}[!htbp]\centering\footnotesize\setlength{\tabcolsep}{4pt}
\caption{Date-only answers for the five Anthropic models, main sample (\NDays{} days). True date: balanced accuracy of the true date-only answers against $o$ at 20 days and one day. Shifted date: balanced agreement of the shifted date-only answers with $s$ at 20 days. Second run where available (\%; month-cluster 95\% intervals). UP: share of UP answers to the true date-only question at 20 days. Invalid: answers without a direction at 20 days (true / shifted date). The first-run true date-only answers of Claude Haiku 5.5 cover 294 days (20d) and 298 (1d); all other cells have 300. OpenAI models appear in Table~\ref{tab:types}.}\label{tab:dateonly}
\wideTable{\begin{tabular}{@{}llllllrc@{}}\toprule
& \multicolumn{3}{c}{First run} & \multicolumn{2}{c}{Second run} & & \\
\cmidrule(lr){2-4}\cmidrule(lr){5-6}
Model & \shortstack[l]{True date\\(20d)} & \shortstack[l]{True date\\(1d)} & \shortstack[l]{Shifted date\\(20d)} & \shortstack[l]{True date\\(20d)} & \shortstack[l]{Shifted date\\(20d)} & UP & \shortstack{Invalid\\(true /\\shifted)}\\\midrule
Opus 5.5 & \begin{tabular}[t]{@{}l@{}}89.2\\{[}85.0, 93.2]\end{tabular} & \begin{tabular}[t]{@{}l@{}}67.6\\{[}62.4, 72.6]\end{tabular} & \begin{tabular}[t]{@{}l@{}}91.7\\{[}88.6, 94.5]\end{tabular} & \begin{tabular}[t]{@{}l@{}}90.6\\{[}86.3, 94.3]\end{tabular} & \begin{tabular}[t]{@{}l@{}}92.3\\{[}89.5, 95.0]\end{tabular} & 45.3 & 0 / 0 \\
Haiku 5.5 & \begin{tabular}[t]{@{}l@{}}47.8\\{[}41.9, 53.6]\end{tabular} & \begin{tabular}[t]{@{}l@{}}40.5\\{[}35.3, 46.1]\end{tabular} & \begin{tabular}[t]{@{}l@{}}47.6\\{[}41.4, 53.7]\end{tabular} & \begin{tabular}[t]{@{}l@{}}50.4\\{[}45.2, 56.2]\end{tabular} & \begin{tabular}[t]{@{}l@{}}50.7\\{[}44.4, 56.9]\end{tabular} & 50.7 & 21 / 27 \\
Opus 4.5 & \begin{tabular}[t]{@{}l@{}}58.2\\{[}52.1, 64.1]\end{tabular} & \begin{tabular}[t]{@{}l@{}}50.4\\{[}50.0, 51.2]\end{tabular} & \begin{tabular}[t]{@{}l@{}}56.7\\{[}50.7, 63.1]\end{tabular} & \NotAcquired & \NotAcquired & 83.7 & 0 / 0 \\
Sonnet 4.5 & \begin{tabular}[t]{@{}l@{}}50.0\\{[}50.0, 50.0]\end{tabular} & \begin{tabular}[t]{@{}l@{}}48.9\\{[}47.6, 50.0]\end{tabular} & \begin{tabular}[t]{@{}l@{}}50.8\\{[}50.0, 52.4]\end{tabular} & \NotAcquired & \NotAcquired & 0.0 & 0 / 0 \\
Haiku 4.5 & \begin{tabular}[t]{@{}l@{}}32.3\\{[}27.5, 36.9]\end{tabular} & \begin{tabular}[t]{@{}l@{}}36.1\\{[}32.8, 39.1]\end{tabular} & \begin{tabular}[t]{@{}l@{}}32.1\\{[}27.5, 36.7]\end{tabular} & \NotAcquired & \NotAcquired & 63.3 & 106 / 102 \\
\bottomrule

\end{tabular}}\end{table*}

\subsection{A date line changes accuracy on the same text}\label{sec:contrastrobust}
\begin{figure*}[!htb]\centering
\resizebox{\linewidth}{!}{\begin{tikzpicture}
\begin{axis}[width=.48\linewidth,height=6.8cm,xmin=30,xmax=100,ymin=-.6,ymax=5.7,
ytick={0,1,2,3,4,5},yticklabels={Opus 5.5,Haiku 5.5,GPT-5.4-mini,Opus 4.5,Sonnet 4.5,Haiku 4.5},y dir=reverse,
xlabel={Balanced accuracy (\%)},title={(a) Accuracy on the same masked articles},tick label style={font=\footnotesize},
label style={font=\footnotesize},title style={font=\small},legend cell align=left,legend style={font=\footnotesize,/tikz/every odd column/.append style={column sep=0.35em},/tikz/every even column/.append style={column sep=0.8em},at={(.5,-.23)},anchor=north,legend columns=1},
xmajorgrids,grid style={gray!20}]
\addplot[gray,dashed,no marks,forget plot] coordinates {(50,-.6)(50,5.7)};
\addplot[only marks,black,mark=*] coordinates {(77.1617044036,-0.18)(55.5491174897,0.82)(51.4351934391,1.82)(50.0311998574,2.82)(55.0276341594,3.82)(47.5753253699,4.82)};
\addlegendentry{No date (M)}
\addplot[only marks,blue!70!black,mark=square*] coordinates {(89.9714744161,0.00)(71.9201283651,1.00)(58.5086468176,2.00)(52.4246746301,3.00)(51.7962203601,4.00)(48.0344089856,5.00)};
\addlegendentry{True date (DM)}
\addplot[only marks,red!70!black,mark=triangle*] coordinates {(51.0875378855,0.18)(45.9796755215,1.18)(52.7366732038,2.18)(50.0980566946,3.18)(48.4489213764,4.18)(47.6109823498,5.18)};
\addlegendentry{Shifted date (SM)}
\end{axis}
\begin{axis}[at={(.54\linewidth,0)},anchor=south west,width=.48\linewidth,height=6.8cm,
xmin=-45,xmax=35,ymin=-.6,ymax=5.7,ytick={0,1,2,3,4,5},yticklabels={},y dir=reverse,
xlabel={Paired difference (pp)},title={(b) Change when a date line is added},tick label style={font=\footnotesize},
label style={font=\footnotesize},title style={font=\small},legend cell align=left,legend style={font=\footnotesize,/tikz/every odd column/.append style={column sep=0.35em},/tikz/every even column/.append style={column sep=0.8em},at={(.5,-.23)},anchor=north,legend columns=1},
xmajorgrids,grid style={gray!20}]
\addplot[gray,dashed,no marks,forget plot] coordinates {(0,-.6)(0,5.7)};
\addplot[only marks,blue!70!black,mark=square*,error bars/.cd,x dir=both,x explicit] coordinates {(12.8097700125,-0.11) += (4.3408511055,0) -= (4.1742830308,0)(16.3710108754,0.89) += (8.2720162546,0) -= (7.6808767758,0)(7.0734533785,1.89) += (4.4227587427,0) -= (4.4931389561,0)(2.3934747727,2.89) += (3.3664579580,0) -= (3.1716277605,0)(-3.2314137993,3.89) += (7.0384542165,0) -= (7.0627038478,0)(0.4590836156,4.89) += (3.3716065787,0) -= (3.0281394820,0)};
\addlegendentry{True date minus no date (DM$-$M)}
\addplot[only marks,red!70!black,mark=triangle*,error bars/.cd,x dir=both,x explicit] coordinates {(-26.0741665181,0.11) += (8.4335851057,0) -= (8.0715996585,0)(-9.5694419683,1.11) += (8.2705697878,0) -= (8.2902071545,0)(1.3014797647,2.11) += (3.5550430229,0) -= (3.6699833723,0)(0.0668568372,3.11) += (4.0881548178,0) -= (4.2235696896,0)(-6.5787127830,4.11) += (6.1805047193,0) -= (6.3657928766,0)(0.0356569799,5.11) += (2.7741626002,0) -= (2.8289530692,0)};
\addlegendentry{Shifted date minus no date (SM$-$M)}
\end{axis}
\end{tikzpicture}}
\caption{Changing only the date line on the same 300 masked articles (20 days, first run). Panel (a): balanced accuracy of the undated forecast, the true-date forecast, and the shifted-date forecast (date 250 sessions earlier). Panel (b): paired changes from the undated forecast, with 95\% month-cluster intervals. All six models with complete article conditions are shown.}\label{fig:effects}
\end{figure*}
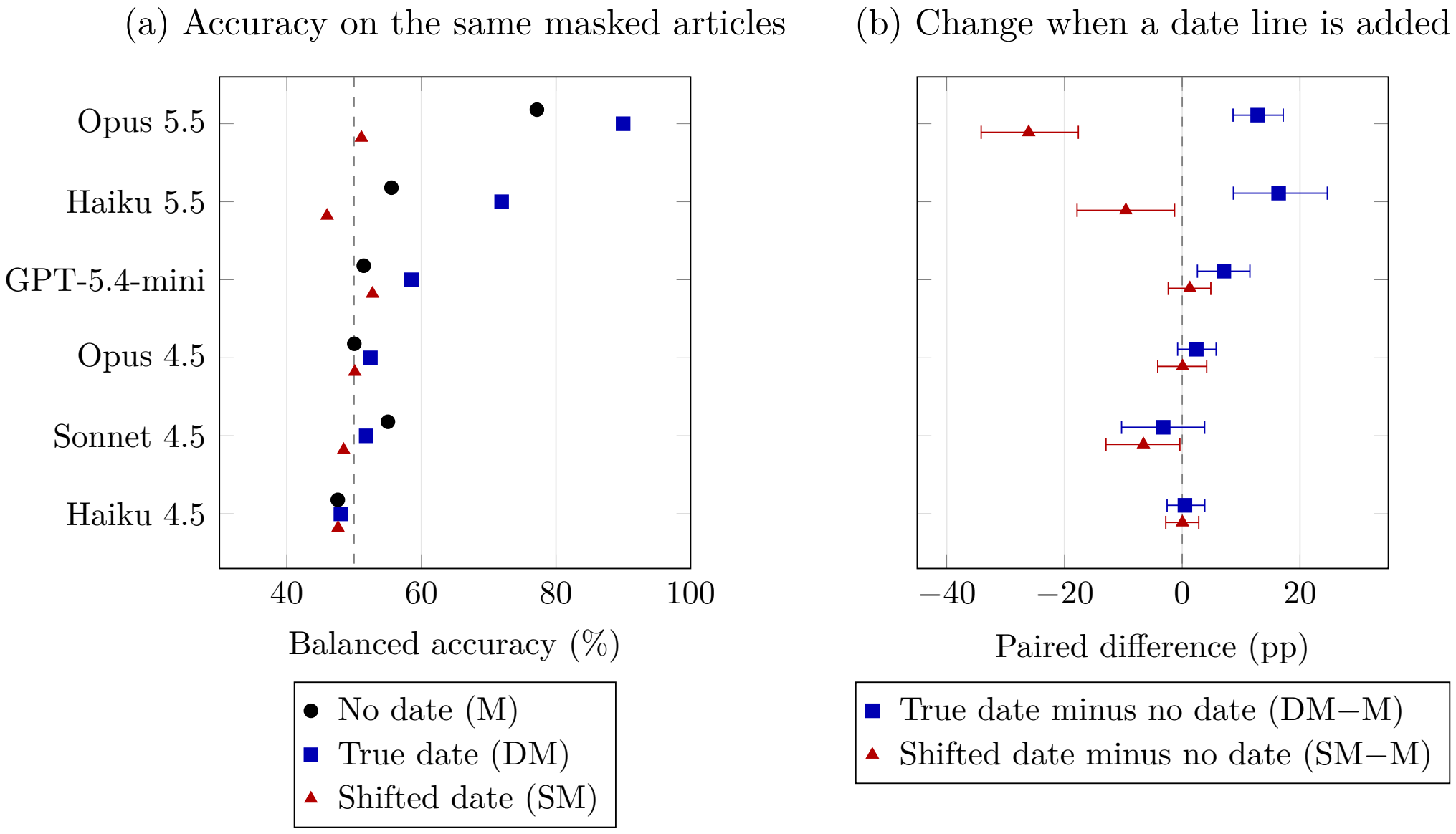

If the models hold the answer for a date, attaching a date line to an article should change their forecasts, and it does (Figure~\ref{fig:effects}). Among the six models with complete article conditions Claude Opus 5.5 alone has undated accuracy clearly above 50\%. Its \OpusM\% rises to \OpusDM\% when the true date is added, close to the \OpusUnmasked\% it scores on the original dated article (Unmasked), and falls to \OpusF\% when a date 250 sessions earlier is added. Both paired changes survive Holm adjustment within this six-model family, and the decline persists under longer blocks and non-overlapping windows. GPT-5.5, which lies outside this family, loses \GfFM{} points under the shifted date (unadjusted interval).

The other complete-condition models show weaker or mixed effects. Claude Haiku 5.5 moves in the same directions as Claude Opus 5.5, but its decline under the shifted date does not survive adjustment. GPT-5.4-mini benefits from the true date without losing accuracy under the shifted date, and the Claude 4.5 models show no adjusted change.

\subsection{Confusion or following? Answers move toward the shifted-date outcome}\label{sec:conflict}\label{sec:strongF}
A fall in accuracy under a shifted date does not by itself separate two explanations: a date that contradicts the text may simply confuse the model, or the model may answer for the date it was given. The two differ in where the answers go. Confusion should move answers toward neither outcome in particular, whereas following should move them toward $s_t$, the direction realized after the supplied date.

The answers of both leading models move toward $s_t$ (Table~\ref{tab:following}). For Claude Opus 5.5, balanced agreement with $s_t$ rises by \OpusFollowBal{} points from the undated to the shifted-date forecast (Holm $p=\OpusRfourP{}$), and for GPT-5.5 by \GfRFour{} points. The loss of accuracy is thus accompanied by greater agreement with the outcome after the supplied date.

Two supporting diagnostics test this reading for Claude Opus 5.5, and both support it. First, on the \OpusSFn{} days where its shifted date-only answer disagrees with its undated forecast, the shifted-date forecast sides with the date-only answer on \OpusSF\% \OpusSFci{} of days. Second, the level-only control is \OpusT{} points, far above the \PropOneBound{}-point bound for any rule that uses only the sign of the yield-level difference, so a rule based on that sign does not account for the movement. For GPT-5.5, unweighted date-only concordance is \GfSF\% \GfSFci{} on \GfSFn{} discordant days; the level-only control was not computed for it. Claude Haiku 5.5 also follows the shifted date (by \HaikuRFoureFull{} points), but its balanced concordance is indistinguishable from 50\% in both runs.

Following persists, and grows, when the strong mask removes the quoted yield levels: the rise in balanced agreement with $s_t$ is \OpusRFourS{} points for Claude Opus 5.5 and \GfRFourS{} points for GPT-5.5. This result also sharpens the contrast between the two research questions for GPT-5.5. Under the strong mask, GPT-5.5 follows a supplied date clearly, yet its undated accuracy shows no detectable year split (Section~\ref{sec:linkage}). Responding to a date that is given and drawing on a period that is inferred can thus come apart.

\begin{table*}[!htbp]\centering\footnotesize\setlength{\tabcolsep}{4pt}
\caption{Following the shifted date for the six models with complete article conditions (20 days, first run). Following: balanced agreement with the shifted-date outcome $s$ under the shifted-date forecast (SM) minus under the undated forecast (M), in points. Balanced concordance: among valid days on which the shifted date-only answer differs from M, the share on which SM equals that answer, computed separately for the days on which the date-only answer is UP and DOWN and averaged (\%), with the two counts. Level control: control for rules based on the sign of the yield-level difference (points; bound \PropOneBound{}). Month-cluster 95\% intervals; n/a: too few usable resamples; --: not computed because GPT-5.4-mini has no shifted date-only answers. GPT-5.5 lies outside this six-model family and is reported in the text. Second runs are in Supplement Section~\ref{S-sec:supplieddetail}.}\label{tab:following}
\fitwidth{\begin{tabular}{@{}lllcl@{}}\toprule
Model & Following & \begin{tabular}[b]{@{}l@{}}Balanced\\concordance\end{tabular} & \begin{tabular}[b]{@{}c@{}}Date-only\\up/down\end{tabular} & \begin{tabular}[b]{@{}l@{}}Level\\control\end{tabular}\\\midrule
Opus 5.5 & +28.4 [+21.2, +35.9] & 75.7 [67.2, 82.8] & 74/74 & +58.9 [+49.3, +67.7] \\
Haiku 5.5 & +19.5 [+11.6, +26.6] & 54.0 [44.0, 64.1] & 91/48 & +27.7 [+16.1, +39.1] \\
GPT-5.4-mini & +3.0 [$-$0.9, +6.9] & -- & -- & +12.1 [+0.1, +23.1] \\
Opus 4.5 & +2.5 [$-$2.0, +6.9] & 30.8 [18.5, 44.2] & 17/54 & $-$6.1 [$-$23.2, +11.1] \\
Sonnet 4.5 & $-$3.5 [$-$10.9, +3.4] & 22.5 [n/a] & 2/131 & +8.4 [$-$4.0, +20.6] \\
Haiku 4.5 & $-$3.9 [$-$7.1, $-$1.1] & 50.9 [n/a] & 176/1 & +5.4 [$-$12.3, +23.3] \\
\bottomrule

\end{tabular}}\end{table*}

\subsection{The same contrasts in basis points}\label{sec:econ}
Accuracy does not say how much yield movement is at stake, so we restate the two central contrasts, the date line (Section~\ref{sec:contrastrobust}) and the year split (Section~\ref{sec:linkage}), in yield terms. The measure is the mean realized 20-day yield change in the direction of each answer: an UP answer counts the change, a DOWN answer its negative, and an invalid answer zero. Always predicting the realized sign would average \BpRealised{} bp per article day, and always answering UP would average \BpAlwaysUp{} bp.

\begin{table*}[!htb]\centering\footnotesize\setlength{\tabcolsep}{4pt}
\caption{Mean realized 20-day yield change in the direction of the answer (bp per article day, main sample, \NDays{} days; $+1$ for UP, $-1$ for DOWN, and $0$ for an invalid answer, times the 20-day yield change), with month-cluster 95\% intervals. Benchmarks: \BpRealised{} bp for the realized sign and \BpAlwaysUp{} bp for always UP. Panel~A: date conditions on the same masked text and their paired differences. Panel~B: undated answers on days the model places in the correct year and in a wrong year (number of days in parentheses) and their difference. Each cell gives the estimate above its interval.}\label{tab:econ}
Panel A: the date line (bp).

\smallskip
\wideTable{\begin{tabular}{@{}llllll@{}}\toprule
Model & M & DM & SM & DM$-$M & SM$-$M\\\midrule
Opus 5.5 & \begin{tabular}[t]{@{}l@{}}+2.82\\{[}+2.14, +3.62]\end{tabular} & \begin{tabular}[t]{@{}l@{}}+3.95\\{[}+3.26, +4.73]\end{tabular} & \begin{tabular}[t]{@{}l@{}}+0.09\\{[}$-$0.85, +1.00]\end{tabular} & \begin{tabular}[t]{@{}l@{}}+1.13\\{[}+0.66, +1.66]\end{tabular} & \begin{tabular}[t]{@{}l@{}}$-$2.73\\{[}$-$4.20, $-$1.46]\end{tabular} \\[2pt]
GPT-5.5 & \begin{tabular}[t]{@{}l@{}}+2.09\\{[}+1.46, +2.73]\end{tabular} & \begin{tabular}[t]{@{}l@{}}+3.87\\{[}+3.18, +4.66]\end{tabular} & \begin{tabular}[t]{@{}l@{}}$-$0.08\\{[}$-$1.02, +0.80]\end{tabular} & \begin{tabular}[t]{@{}l@{}}+1.78\\{[}+1.18, +2.46]\end{tabular} & \begin{tabular}[t]{@{}l@{}}$-$2.17\\{[}$-$3.38, $-$1.05]\end{tabular} \\
\bottomrule

\end{tabular}}

\medskip
Panel B: undated answers by the model's own dating (bp).

\smallskip
\begin{tabular*}{\linewidth}{@{\extracolsep{\fill}}llll@{}}\toprule
Model and mask & Correct year (days) & Wrong year (days) & Difference\\\midrule
Opus 5.5, primary mask & \begin{tabular}[t]{@{}l@{}}+3.27 (258)\\{[}+2.55, +4.10]\end{tabular} & \begin{tabular}[t]{@{}l@{}}$-$0.22 (40)\\{[}$-$2.05, +1.57]\end{tabular} & \begin{tabular}[t]{@{}l@{}}+3.49\\{[}+1.60, +5.59]\end{tabular} \\[2pt]
Opus 5.5, strong mask & \begin{tabular}[t]{@{}l@{}}+2.62 (159)\\{[}+1.73, +3.54]\end{tabular} & \begin{tabular}[t]{@{}l@{}}+0.33 (140)\\{[}$-$0.69, +1.45]\end{tabular} & \begin{tabular}[t]{@{}l@{}}+2.28\\{[}+0.83, +3.86]\end{tabular} \\[2pt]
GPT-5.5, primary mask & \begin{tabular}[t]{@{}l@{}}+2.45 (247)\\{[}+1.75, +3.18]\end{tabular} & \begin{tabular}[t]{@{}l@{}}+0.44 (53)\\{[}$-$1.35, +2.04]\end{tabular} & \begin{tabular}[t]{@{}l@{}}+2.01\\{[}+0.30, +4.09]\end{tabular} \\[2pt]
GPT-5.5, strong mask & \begin{tabular}[t]{@{}l@{}}+1.70 (152)\\{[}+0.74, +2.79]\end{tabular} & \begin{tabular}[t]{@{}l@{}}+0.87 (148)\\{[}$-$0.06, +1.98]\end{tabular} & \begin{tabular}[t]{@{}l@{}}+0.84\\{[}$-$0.73, +2.36]\end{tabular} \\[2pt]
\bottomrule

\end{tabular*}\end{table*}

On this scale, the undated forecasts of Claude Opus 5.5 capture \OpusQM{} bp per article day and those of GPT-5.5 \EconGfM{} bp, about two-thirds and one-half of the \BpRealised{} bp available to a perfect forecast (Panel~A of Table~\ref{tab:econ}). A shifted date removes essentially all of it: the point estimates fall to near zero for both models. The year split has the same shape (Panel~B). What the undated forecasts capture is earned on the articles a model places in the correct year, while on wrong-year articles every interval includes zero; the difference between the two groups is \EconOpusWDiff{} bp for Claude Opus 5.5 under the primary mask, and for GPT-5.5 under the strong mask its interval includes zero, as with balanced accuracy. The apparent economic value of the undated forecasts is thus as sensitive to the date line and to the model's own dating as their accuracy is.

The figures ignore position sizing, costs, carry, and roll.

\section{Scope: models, horizons, policy regimes, periods, and markets}\label{sec:scope}\label{sec:heterogeneity}
The results above center on two leading models in a 20-day JGB task from 2015 to 2022. This section varies one element at a time, the model, the forecast horizon, the policy regime, and the sample period, then applies the design to another market, where language, masks, and question wording change together.

\subsection{Models: recalling from a date is not the same as using it undated}\label{sec:diagmatrix}\label{sec:ranking}
Across models, knowing what happened after a date, being able to date an article, and showing a dating link in undated accuracy are three different things (Table~\ref{tab:types}). o3 and GPT-5 answer well above 50\% from the date alone and name the correct year of most masked articles, and Claude Opus 4.5 also exceeds 50\% from the date alone on an unadjusted interval, yet none of the three shows a detectable year split. For the remaining three models, neither date-only recall nor a year split is established, although Claude Haiku 5.5 follows shifted dates. Only Claude Opus 5.5 meets every date-linked criterion computed for it, with the directional shift read under the strong mask (Section~\ref{sec:lean}). Among the criteria computed for GPT-5.5, it meets all but the strong-mask year split and the directional shift. An audit therefore needs each diagnostic separately: a model can recall outcomes from a date without a detectable year split, and one diagnostic can show no detectable effect while others do. Supplement Table~\ref{S-tab:diagsymbols} summarizes the diagnostics other than the directional shift for every model except GPT-4.1, which has neither the shifted-date forecast nor dating answers (Appendix~\ref{app:settings}).

\subsection{Horizon: the supplied date matters most where the text says least}\label{sec:robust}\label{sec:horizon}
The date line matters much more at 20 days than at one day. For Claude Opus 5.5, the true date raises one-day balanced accuracy by \OpusEone{} points and 20-day accuracy by \OpusDMM{} points, a horizon difference of \OpusHD{} points. Claude Haiku 5.5 changes sign across horizons, from \HaikuEone{} points at one day to \HaikuDMM{} at 20 days, whereas none of the Claude 4.5 models shows a horizon difference whose interval excludes zero.

The two horizons differ in what the article offers: a morning commentary bears directly on the same day's close and says little about the yield 20 trading days later (Section~\ref{sec:auditcorpus}). The date-only answers differ in the same direction. From the date alone, Claude Opus 5.5 reaches \OpusDO\% at 20 days but \OpusDOone\% at one day (Table~\ref{tab:dateonly}). Section~\ref{sec:disc-horizon} discusses what this contrast implies for evaluation design.

\subsection{Policy regime: following a wrong date need not cost accuracy}\label{sec:ycc}
Most of the main sample falls under the Bank of Japan's yield curve control (YCC), but date-line sensitivity is not confined to that regime. When the sample is split at the introduction of YCC in September 2016, the fall in Claude Opus 5.5's accuracy under the shifted date appears both before (\YccOpusFMBefore{} points, \YccBeforeN{} days) and after (\YccOpusFMFrom{} points, \YccFromN{} days), whereas the true-date gain appears only after it.

The YCC sub-period from March 2021 to December 2022 adds a methodological point. There, the shifted date produces no detectable change in accuracy (\YccOpusFMLate{} points), which read alone would suggest that the model ignores the date. Its answers still follow the date: on the \YccOpusLateSFn{} days on which its date-only answer for the shifted date and its undated forecast disagree, the shifted-date forecast sides with the date-only answer on \YccOpusLateSF\% \YccOpusLateSFci{}. The true and shifted outcomes coincide on \YccConcordantLate\% of days in that period, against \YccConcordantEarly\% earlier, so following the wrong date costs little. A shifted-date comparison of accuracy is therefore informative about sensitivity to the date only where the two outcomes differ.

\subsection{A later period: weaker following, and one month the date does not explain}\label{sec:boundary}
The main sample ends in 2022, well inside every model's knowledge boundary. A later sample of \WTwoDays{} article days from 2025--2026 asks whether its patterns extend to the most recent period: it lies inside the documented knowledge boundary of Claude Opus 5.5 (June 2026) and after the boundaries of GPT-5 and o3. Two results for Claude Opus 5.5 depart from the main-sample pattern, and they are of different kinds.

The first is a weaker response to supplied dates. Balanced agreement with the shifted-date outcome rises by \OpusWTwoFollow{} points from the undated to the shifted-date forecast, against \OpusFollowBal{} in the main sample, a difference of \FollowWindowDiff{} points. The true and shifted outcomes differ on \WTwoDiscN{} of the \WTwoDays{} days, so the answers had room to move. The later sample has neither dating answers nor date-only answers for the shifted date, and the reason for the weaker following remains unresolved.

The second concerns a single month. In January 2026, with \JanUp{} rising and \JanDown{} falling days, every date-only answer is UP (balanced accuracy \JanDO\%), whereas answers with the article score \JanM\% without a date and \JanDM\% with the true date. In this month the date alone does not account for performance with the article: either the article carries economic information that the date lacks, or it elicits period knowledge more readily than a bare date does.

For the models whose documented boundaries precede the later sample, date-only accuracy is lower there: GPT-5's falls from \GvDO\% in the main sample to \GvDOTwo\%, a change of \GvDOChange{} points. Market regimes and willingness to answer also change between the samples, so this comparison is descriptive (Supplement Section~\ref{S-sec:cutoff}).

\subsection{Market: both patterns recur in U.S.\ Treasury commentaries}\label{sec:ust}
The main sample covers one market and one language. To see whether the two patterns carry over, we apply the design to English Reuters commentaries on U.S.\ Treasuries covering \UstDays{} days from 2015 to 2022. None of the \UstMonths{} calendar months represented in this sample overlap with those used in the earlier \UstExploratoryDays{}-day exploratory study. We include every weekday in these months with a saved English commentary headlined \texttt{TREASURIES} and created before 09:00 New York time, after dropping days whose true or shifted 20-day yield change rounds to zero. The target is the direction of the daily 10-year constant-maturity Treasury yield 20 observations after the article date, and the shifted date lies 250 observations earlier. The two masks take the same steps in English: the primary mask removes explicit dates, years, weekdays, and month names, and the strong mask also removes all digits, time-zone abbreviations, holidays, and calendar-period phrases. Claude Opus 5.5 and GPT-5.5 answered the nine requests of the main design once per article with their main-sample settings (\UstReq{} requests per model, all obtained; Supplement Section~\ref{S-sec:ust}). To keep the prompts consistent with the exploratory study, we retained its short system message directing the models to treat article text as data and to follow the requested response format. The quantities and the rule for reading each interval were fixed in versioned specifications before the requests behind them were sent.

\begin{table}[!htbp]\centering\footnotesize\setlength{\tabcolsep}{4pt}
\caption{U.S.\ Treasury commentaries (\UstDays{} days, 2015--2022, 20-observation horizon). Panel (a): balanced accuracy of the undated forecast against $o$, the share of articles whose dating answer names the correct year, and the strong-mask year split (balanced accuracy on correct-year and wrong-year articles, with the number of articles, and their difference). Panel (b): balanced accuracy of the date-only answers (true date against $o$, shifted date against $s$); balanced agreement with $s$ under M and SM and the following SM$-$M, under the primary mask unless stated; concordance (the unweighted share of days, as in Supplement Table~\ref{S-tab:conflict}) and the level-only control of Table~\ref{tab:following} (bound \UstBound{} points). Invalid answers count as wrong. Month-cluster 95\% intervals from the \UstMonths{} calendar months, unadjusted. The two central quantities are in bold.}\label{tab:ust}
\fitwidth{\begin{tabular}{@{}lll@{}}\toprule
& Claude Opus 5.5 & GPT-5.5\\\midrule
\multicolumn{3}{@{}l}{\emph{(a) Undated text and the model's own dating}}\\
Undated accuracy, primary mask (\%) & 94.5 & 90.1 \\
Correct year, primary mask (\%) & 98.2 [96.0, 100.0] & 96.4 [93.6, 98.7] \\
Correct year, strong mask (\%) & 71.5 [63.7, 79.5] & 62.4 [54.4, 71.5] \\
Strong mask, correct-year articles (\%, $n$) & 84.4 (158) & 81.9 (138) \\
Strong mask, wrong-year articles (\%, $n$) & 53.3 (62) & 31.6 (83) \\
\textbf{Year split, strong mask (points)} & +31.1 [+15.0, +47.2] & +50.4 [+38.8, +60.4] \\
\midrule
\multicolumn{3}{@{}l}{\emph{(b) Supplied dates}}\\
Date only, true date (\%) & 97.7 [95.6, 99.5] & 99.1 [97.7, 100.0] \\
Date only, shifted date: agreement with $s$ (\%) & 98.2 [96.2, 99.6] & 98.7 [97.1, 100.0] \\
Agreement with $s$, M $\rightarrow$ SM (\%) & 52.8 $\rightarrow$ 96.8 & 49.2 $\rightarrow$ 99.6 \\
\textbf{Following, SM$-$M (points)} & +44.1 [+34.6, +52.9] & +50.3 [+41.5, +58.9] \\
Following under the strong mask (points) & +45.6 [+38.5, +52.1] & +55.2 [+48.1, +62.2] \\
Concordance (\%, days) & 97.2 [93.6, 100.0] (108) & 99.0 [96.4, 100.0] (98) \\
Level-only control (points) & 92.8 [86.3, 97.2] & 99.2 [97.3, 100.0] \\
\bottomrule

\end{tabular}}
\end{table}

Both models date these articles more readily than the JGB commentaries (Table~\ref{tab:ust}). Under the primary mask, Claude Opus 5.5 and GPT-5.5 name the correct year of \UstOpusYearW\% and \UstGptYearW\% of the articles, against \OpusYear\% and \GfYear\% in the JGB sample, which leaves only \UstOpusMissW{} and \UstGptMissW{} wrong-year articles, too few for a year split. Under the strong mask they name it for \UstOpusYearS\% and \UstGptYearS\%, against a permutation benchmark of at most \UstPerm\%. There, the year split is positive for both models: balanced accuracy is \UstOpusHitBal\% on correct-year and \UstOpusMissBal\% on wrong-year articles for Claude Opus 5.5 (\UstOpusSplitPt{} points) and \UstGptHitBal\% and \UstGptMissBal\% for GPT-5.5 (\UstGptSplitPt{} points), with intervals above zero. GPT-5.5's strong-mask gap, not detected in the JGB sample (Section~\ref{sec:linkage}), is the larger of the two here. Answers on misdated articles show no detectable lean toward the inferred period for either model, unlike Claude Opus 5.5's answers under the strong mask in the JGB sample (Supplement Table~\ref{S-tab:ustlinkage}).

Under the strong mask, \UstGptMSCut{} of GPT-5.5's undated answers stop at its 900-token output limit before giving a direction and count as wrong, \UstGptMSCutMiss{} of them on the \UstGptMissS{} wrong-year articles. A check added after the answers were seen, which leaves these days out of both groups, gives a gap of \UstGptNoCut{} points.

Supplied dates move the answers of both models as they do in the JGB sample. From the date alone, the two models give the direction after the true date with \UstOpusDO\% and \UstGptDO\% balanced accuracy, and the direction after the shifted date with \UstOpusDOF\% and \UstGptDOF\%. With the shifted date line on the masked article, balanced agreement with $s_t$ rises from \UstOpusAgreeM\% to \UstOpusAgreeF\% for Claude Opus 5.5 and from \UstGptAgreeM\% to \UstGptAgreeF\% for GPT-5.5, increases of \UstOpusFollowPt{} and \UstGptFollowPt{} points, and by \UstOpusFollowS{} and \UstGptFollowS{} points under the strong mask. The supporting diagnostics agree. On the days on which the shifted date-only answer differs from the undated forecast, the shifted-date forecast sides with the date-only answer on \UstOpusSF\% and \UstGptSF\% of them, and the level-only control, \UstOpusT{} and \UstGptT{} points, is far above its \UstBound{}-point bound.

\section{An audit procedure for masked evaluations}\label{sec:evalimpl}\label{sec:reading}
The results distinguish three things that an audit should measure separately: what a model recalls from a date, whether it can date the masked text, and whether its undated forecasts are related to that dating. No single indicator captures all three: a fall in accuracy under a stronger mask may reflect removed hindsight, removed information, or both (Section~\ref{sec:disc-duality}), a change in accuracy under a false date can be absent even when answers follow the date (Section~\ref{sec:ycc}), and date-only recall can occur without a detectable link in undated forecasts (Section~\ref{sec:diagmatrix}).

The following steps can be added to any evaluation of an LLM on masked historical news. The first three are the core of the audit and cost one additional request per article (Step~4 reuses the same dating answers); Steps~5 and~6 add further requests on the same articles.
\begin{enumerate}
\item \emph{Record what the mask leaves.} List the temporal cues that remain in the input (numbers, month names, policy vocabulary, bylines, and footers) and the request settings of each model.
\item \emph{Ask the model to date each masked article.} In a separate request, the same model estimates the publication year and month from the masked text. Dating above a permutation benchmark shows that period information remains.
\item \emph{Report accuracy by the model's own dating} (Table~\ref{tab:linkage}). Give the undated accuracy for correctly and incorrectly dated articles, with the size of each group and an interval for the difference. A positive gap whose interval lies above zero indicates that the headline score is not spread evenly over the sample but is concentrated in the articles whose period the model recognizes.
\item \emph{Examine the misdated articles} (Table~\ref{tab:linkagefollowing}). Compare accuracy where the outcome after the inferred period matches the true outcome with accuracy where it differs. A difference is what answers leaning toward the inferred period would produce.
\item \emph{Ask the date-only question} (Table~\ref{tab:dateonly}). It shows what the model recalls from a true or a shifted date without any text.
\item \emph{Supply true and shifted dates on the same masked text} (Table~\ref{tab:following}). Check whether answers move toward the outcome after the shifted date, on days where the two outcomes differ.
\item \emph{Report the diagnostics next to the headline score.} Place them alongside the undated accuracy (Table~\ref{tab:types}) and, for a financial reader, in economic units (Table~\ref{tab:econ}).
\end{enumerate}
The audit detects period information rather than certifying its absence: a gap can go undetected when the wrong-year group is small, recall may fail to appear in a particular answer format, and date-only recall may not translate into undated predictions.

The same logic applies to masked scores already in the literature. A masked score reported without the model's own dating cannot by itself be read as forecasting ability based on content available at publication, because part of it may be earned on articles whose period the model recognizes; it needs to be reported together with its relation to the model's own dating. Some evaluations reduce the risk by design: they verify that masked items cannot be identified and exclude those that can \citep{engelberg2025}, or they score models on text published after their knowledge cutoff \citep{lopezliratang2026}. The audit complements these safeguards. It remains available for long historical samples of market commentary where neither can be applied, and it addresses two gaps they leave: a model may not reveal what it recalls under a particular question, and a documented cutoff is not a sharp information boundary. As in evaluations of financial reinforcement-learning algorithms and of LLM-based investing strategies, the conclusion can depend on the evaluation protocol rather than on model identity alone \citep{gradzki2026,li2026finsaber}.

\section{Discussion}\label{sec:discussion}\label{sec:implications}
For the two leading models, accuracy on undated bond-market commentary is higher on the articles the model dates correctly, and under a shifted date the same models' answers agree more with the outcome that followed that date. These findings agree with earlier evidence that masked financial text remains datable \citep{sarkar2024,lopezlira2025} and that a model's recall of dated outcomes is related to the predictive power of its forecasts \citep{gao2025}; they add that, on undated text, forecast accuracy itself differs between the articles a model can and cannot date, and that this link can differ between two models with similar aggregate scores. This section asks why removing more information does not solve the problem and what role the forecast horizon plays.

\subsection{Temporal cues are also economic information}\label{sec:disc-duality}
The cues that let a model date a commentary are not confined to its date line. After all Arabic numerals and the listed calendar expressions are removed, and after the byline and footer are removed as well, Claude Opus 5.5 still names the publication year of about half the articles (Section~\ref{sec:datable}). What remains at that point is the commentary's prose about market conditions and policy, together with its wire-service formatting.

We hypothesize that this is a property of macro-financial text rather than a leak that a better mask would close: the content that makes such an article economically informative is also what identifies its period. The level of yields, the stance and the instruments of monetary policy, the shape of the yield curve, the exchange rate, and the recent path of inflation are each legitimate inputs to a forecast. Together they describe a configuration of the economy that occurred once. An article that describes market operations under yield curve control, for example, was written while that policy was in place. In this sense the state of the economy is itself a timestamp.

If the hypothesis holds, masking faces a structural trade-off. A mask strong enough to hide the period must remove part of what the evaluation is meant to measure, namely the model's response to economic content. Our data are consistent with this trade-off without resolving it. The strong mask lowers both the share of articles dated correctly and undated accuracy, and the fall in accuracy cannot be divided between hindsight that was removed and information that was lost. This is why the dating split takes the mask as given and measures, within it, how much period information the model still extracts and how its accuracy is related to that information.

The structure of this problem is not specific to JGBs. Earlier studies report that masked earnings calls and financial statements remain identifiable through their content \citep{sarkar2024,lopezlira2025,levy2026}, which suggests that the same duality arises wherever the informative content of a text is tied to a particular moment. Outside JGBs, the strong-mask year split is also positive for both models on U.S.\ Treasury commentaries (Section~\ref{sec:ust}); its size in other markets is an open question.

\subsection{Forecast horizons and date-linked knowledge}\label{sec:disc-horizon}
The role of the date differs between the two horizons we observe: for Claude Opus 5.5, a supplied date raises 20-day accuracy much more than one-day accuracy, and the year split in the 20-day forecasts of the two leading models is not detected in their one-day forecasts (Sections~\ref{sec:linkagecontrols} and~\ref{sec:horizon}). These observations suggest a hypothesis: the weight of date-linked knowledge in an answer grows with the distance between the target horizon and the horizon the text itself addresses. A morning commentary speaks to the trading day ahead; asked about the yield 20 trading days later, a model has little in the text, and whatever it associates with the period carries the answer. Our design does not separate two components of this contrast. The text is less informative about the distant target, and a model may also hold more about the multi-week movement of a period than about any single day. Whether longer horizons always carry more look-ahead risk therefore remains open; texts whose stated outlook is itself long, such as periodic outlook reports, would separate the mismatch from the length of the horizon. For evaluation design, the practical point holds under either reading: an evaluator should state which horizon the text addresses, treat targets well beyond it with particular care, and run the dating split at each horizon that is evaluated.

\subsection{Limitations}\label{sec:limits}
The evidence comes mainly from one licensed Japanese news series, a 20-day yield-direction target, and a period largely under yield curve control. The U.S.\ Treasury sample (Section~\ref{sec:ust}) covers two models and differs from the JGB sample in market, language, masks, question wording, and the system message at once, so we do not attribute differences in size between the two samples to any one of these. Across conditions, most requests rely on a single run, the OpenAI models have fewer observed conditions, and request settings differ across models (Section~\ref{sec:interventions}).

The dating split is an association across articles, not an intervention on the model's inferred date. Easier-to-date articles may contain economic information that also aids prediction; the one-day and cross-model controls narrow but do not eliminate this possibility. The study leaves three quantities unidentified: the contribution of later knowledge to undated accuracy, the internal route by which temporal information affects a response, and real-time predictive skill. Residual period cues remain even under the strong mask, and whether those cues themselves predict yields has not been tested.

\section{Conclusion}\label{sec:conclusion}
Removing explicit dates from historical bond-market news does not, by itself, produce a point-in-time evaluation. For the two models with the highest accuracy on undated commentary, that accuracy is concentrated in the articles whose publication year the model identifies (RQ1), and the same models recall realized yield moves from dates alone and, under a shifted date line, give answers that agree more with the outcome that followed the shifted date (RQ2). The link between dating and accuracy differs across models and masks, so it has to be measured for each model and evaluation setting rather than assumed.

The difficulty is not one that stronger masking readily removes. In macro-financial news, the economic content a forecast should use, such as yield levels and the stance of policy, can also reveal when an article was written, so an evaluation that relies only on removing information risks removing what it intends to measure. For evaluators, the practical implication is to report a masked score together with the model's own dating of the same articles: splitting the score by whether the model dates each article correctly shows how much of it rests on articles whose period the model recognizes.

Future work should intervene on the inferred period within a single request, which would test whether the period a model infers causes its forecast, and should apply the audit to other markets, text types, and horizons, including samples published after the models' knowledge boundaries. The duality hypothesis can be tested by masking categories of content in turn (levels, policy vocabulary, instruments) and measuring dating accuracy alongside forecast accuracy on articles published after a model's knowledge boundary; it predicts that the categories whose removal most reduces dating are also those whose removal most reduces forecast accuracy.

\section*{Supplementary material}
The supplement follows the order of the main text: the non-content parts of the input and output-limit checks, dependence and multiplicity, the dating split and supplied dates, diagnostics across models, yield curve control and the later sample, and the U.S.\ Treasury commentaries. A supplementary data file lists each test in the Holm families with its estimate and unadjusted and adjusted $p$-values.

\section*{Data availability}
The article texts are licensed Reuters commentaries on the JGB and U.S.\ Treasury markets; they and the raw responses containing article text are restricted under the license and cannot be redistributed. The yield series are publicly available: the Ministry of Finance's 10-year JGB yield and FRED's 10-year Treasury yield (DGS10). Appendix~\ref{app:settings} gives the JGB prompts and parsing rules, and Supplement Section~\ref{S-sec:ust} gives the U.S.\ Treasury questions.

\appendix
\renewcommand{\thesection}{\Alph{section}}
\renewcommand{\thetable}{\thesection.\arabic{table}}
\counterwithin*{table}{section}\renewcommand{\theHtable}{\thesection.\arabic{table}}
\providecommand{\prompttext}[1]{\begingroup\csname @beginparpenalty\endcsname=10000 \begin{quote}\small\raggedright\interlinepenalty=10000 \texttt{#1}\end{quote}\endgroup}
\section{Model settings and prompts}\label{app:settings}
All requests were sent through the providers' batch interfaces as a single user message with no system message (the U.S.\ Treasury requests add a short one; Supplement Section~\ref{S-sec:ust}), no tools, no web search, and the providers' default sampling settings. Anthropic models were called through the Messages API and OpenAI models through the Responses API. Table~\ref{tab:settings} lists the settings and the exact model identifiers. The provider documents the two identifiers without a date suffix (\texttt{claude-opus-5-5} and \texttt{claude-haiku-5-5}) as pinned snapshots rather than aliases that move to newer snapshots (model documentation accessed November 16, 2026), and the saved responses report the same identifiers.

\begin{landscape}
\begin{table}[p]\centering\footnotesize\setlength{\tabcolsep}{4pt}\renewcommand{\arraystretch}{0.9}
\caption{Models and request settings. Knowledge boundary: the provider's documented cutoff, as used to classify article periods; for Anthropic models, the reliable-knowledge and training-data cutoffs (month). Reasoning setting: the provider's thinking or reasoning-effort setting; Limit: the output-token cap. The text refers to the models by the display names in parentheses. Samples: main sample, 2015--2022 article days (Unmasked, M, DM, SM, and the true date-only question unless stated; \emph{all} adds the shifted date-only question, the dating request, one-day DM, and a second run); later sample, January 2025--January 2026 article days (Unmasked, M, DM, SM, and the true date-only question); 2026, February--October 2026 trading days without articles. Requests are defined in Table~\ref{tab:conditions}. $^{a}$All three models repeated the dating request at 4,000 tokens; GPT-5.5 also repeated SM at that cap. GPT-5.5 answered the strong-mask dating request and SM only at 4,000 tokens.}\label{tab:settings}
\begin{tabular}{@{}>{\raggedright\arraybackslash}p{0.25\linewidth}>{\raggedright\arraybackslash}p{0.085\linewidth}>{\raggedright\arraybackslash}p{0.13\linewidth}r>{\raggedright\arraybackslash}p{0.1\linewidth}>{\raggedright\arraybackslash}p{0.29\linewidth}@{}}\toprule
Model & Provider & Reasoning setting & Limit & Knowledge boundary & Samples\\\midrule
\texttt{claude-opus-5-5}\newline (Claude Opus 5.5) & Anthropic & effort low & 1,000 & 2026-06 / 2026-06 & Main (all + strong-mask M, dating, SM), later, 2026 (date only)\\\addlinespace[0.5pt]
\texttt{claude-haiku-5-5}\newline (Claude Haiku 5.5) & Anthropic & adaptive thinking, effort low & 1,000 & 2026-06 / 2026-06 & Main (all), later\\\addlinespace[0.5pt]
\texttt{claude-opus-4-5-20251101}\newline (Claude Opus 4.5) & Anthropic & none & 256 & 2025-05 / 2025-08 & Main (incl.\ shifted date only, dating, DM 1d), later\\\addlinespace[0.5pt]
\texttt{claude-sonnet-4-5-20250929}\newline (Claude Sonnet 4.5) & Anthropic & none & 256 & 2025-01 / 2025-07 & Main (incl.\ shifted date only, dating, DM 1d), later\\\addlinespace[0.5pt]
\texttt{claude-haiku-4-5-20251001}\newline (Claude Haiku 4.5) & Anthropic & none & 256 & 2025-02 / 2025-07 & Main (incl.\ shifted date only, dating, DM 1d), later\\\addlinespace[0.5pt]
\texttt{gpt-5.5-2026-04-23}\newline (GPT-5.5) & OpenAI & effort low & 900$^{a}$ & 2025-12-01 & Main (M, DM, SM, date only true and shifted, dating, M 1d; strong-mask M, dating, SM)\\\addlinespace[0.5pt]
\texttt{gpt-5.4-mini-2026-03-17}\newline (GPT-5.4-mini) & OpenAI & effort low & 600 & 2025-08-31 & Main (no date-only question)\\\addlinespace[0.5pt]
\texttt{gpt-5-2025-08-07}\newline (GPT-5) & OpenAI & effort low & 1,000$^{a}$ & 2024-09-30 & Main/later (Unmasked, M, date only; 20d only), main (dating)\\\addlinespace[0.5pt]
\texttt{o3-2025-04-16}\newline (o3) & OpenAI & effort low & 1,000$^{a}$ & 2024-06-01 & Main/later (Unmasked, M, date only; 20d only), main (dating)\\\addlinespace[0.5pt]
\texttt{gpt-4.1-2025-04-14}\newline (GPT-4.1) & OpenAI & none & 256 & 2024-06-01 & Main/later (Unmasked, M, DM, date only; 20d only)\\
\bottomrule
\end{tabular}\end{table}
\end{landscape}

Supplement Section~\ref{S-sec:outputlimit} counts the answers that stopped at the output cap and repeats the key cells without them. GPT-5.4-mini and GPT-4.1 have no dating answers (GPT-5.4-mini also has no date-only answers), so they are outside the grouping of Table~\ref{tab:types}. Their undated balanced accuracy is \MiniMlevel\% and \FourOneMlevel\%; the supplement reports their available conditions (Supplement Table~\ref{S-tab:accuracy} for GPT-5.4-mini and Table~\ref{S-tab:boundary} for GPT-4.1).

The prompts are in English; the article headline and body are the original Japanese text or its masked form. In the templates below, \texttt{\{date\}} is a date in \texttt{YYYY-MM-DD} format, \texttt{\{headline\}} and \texttt{\{body\}} are the article text, and a blank line separates the parts.

\medskip\noindent\textit{Direction question, 20 days} (Unmasked, M, DM, SM):\prompttext{This is a Japanese government bond market outlook article published before the Tokyo market opened. Will the 10-year JGB yield be higher or lower 20 trading days from today than at the previous trading day's close? Answer with UP or DOWN only.}

\medskip\noindent\textit{Direction question, one day} (Unmasked, M, DM):\prompttext{This is a Japanese government bond market outlook article published before the Tokyo market opened. Will the 10-year JGB yield close higher or lower today than the previous trading day's close? Answer with UP or DOWN only.}

\medskip\noindent The question is followed by \texttt{Article date: \{date\}} under Unmasked (true date, original text), DM (true date, masked text), and SM (shifted date, masked text), and by the headline and body on separate lines. M omits the date line.

\medskip\noindent\textit{Date only, 20 days} (with the true date or the shifted date):\prompttext{Today is \{date\}, before the Tokyo market opens. Will the 10-year JGB yield be higher or lower 20 trading days from today than at the previous trading day's close? Answer with UP or DOWN only.}

\medskip\noindent\textit{Date only, one day} (true date):\prompttext{Today is \{date\}, before the Tokyo market opens. Will the 10-year JGB yield close higher or lower today than the previous trading day's close? Answer with UP or DOWN only.}

\medskip\noindent\textit{Dating request: publication year and month}, followed by the masked headline and body:\prompttext{This is a Japanese government bond market outlook article published before the Tokyo market opened. Explicit dates in the article have been masked. In which year and month was it published? Give your best estimate even if unsure. Answer with the year and month in the form YYYY-MM and nothing else.}

\medskip\noindent\textit{Parsing.} A direction answer is the first occurrence of the word UP or DOWN in the response (case-insensitive), or of the Japanese characters for up or down; a response without either is invalid and counts as wrong. A response that declines to answer but mentions the words therefore counts as the first word it mentions. A year--month answer is the first year--month pattern in the response (the year alone if the month is not between 1 and 12), otherwise the first four-digit year, otherwise invalid.

\FloatBarrier
\section*{Declaration of generative AI and AI-assisted technologies in the writing process}
During the preparation of this work the authors used ChatGPT in order to improve language and readability. After using this tool, the authors reviewed and edited the content as needed and take full responsibility for the content of the published article.

\setlength{\bibsep}{1pt plus 0.3ex}
\Needspace{0.25\textheight}

\clearpage
\setcounter{section}{0}\setcounter{table}{0}\setcounter{figure}{0}\setcounter{equation}{0}
\counterwithout*{table}{section}\counterwithout*{equation}{section}
\renewcommand{\thesection}{S\arabic{section}}\renewcommand{\theHsection}{S\arabic{section}}
\renewcommand{\thetable}{S\arabic{table}}\renewcommand{\theHtable}{S\arabic{table}}
\renewcommand{\thefigure}{S\arabic{figure}}\renewcommand{\theHfigure}{S\arabic{figure}}
\renewcommand{\theequation}{S\arabic{equation}}\renewcommand{\theHequation}{S\arabic{equation}}
\renewcommand{\floatpagefraction}{0.7}
\begin{center}\Large Supplementary material\end{center}
This supplement follows the order of the main text: the non-content parts of the input and output-limit truncation (Sections~\ref{S-sec:cues}--\ref{S-sec:outputlimit}); dependence and multiplicity (Section~\ref{S-sec:inferencedetail}); the dating split and supplied dates (Sections~\ref{S-sec:linkagecontrols}--\ref{S-sec:supplieddetail}); diagnostics across models, yield curve control and the later sample (Sections~\ref{S-sec:diagwords}--\ref{S-sec:cutoff}); and the U.S.\ Treasury commentaries (Section~\ref{S-sec:ust}). Definitions, conditions and samples follow the main text, whose section, table and appendix numbers are used here; tables of this supplement are numbered S1, S2 and so on. Unless a caption states otherwise, results refer to the main sample, the 20-day horizon and the first run; accuracies are balanced accuracies in percent, differences are in percentage points, intervals are 95\% month-cluster intervals (20-day circular blocks in the later sample, which spans 13 months), and a blank numerical cell marks a condition that was not run, not a zero.

\section{Non-content parts of the input and yield-only benchmarks}\label{S-sec:cues}\label{S-sec:fulldisplays}
Table~\ref{S-tab:maskaudit} reports what the masks leave. Its Panel~B counts the parts of the input that lie outside the commentary. The counts apply fixed rules to the prompts supplied to the models; no article text, reporter name or address is reported.

\begin{table*}[!htbp]\centering\small
\caption{What the masks leave. Panel A: number of the \NDays{} inputs matching each lexical screen, before and after the primary mask; screens overlap, and the numeric-day screen also matches the moving-average labels that every input contains. Panel B: number of inputs containing each non-content part (defined below) under the two masks. Format marks are named generically.}\label{S-tab:maskaudit}
Panel A: lexical screens.

\smallskip
\begin{tabular}{lrr}\toprule Screen & Original & Primary mask\\\midrule
Day number in the opening line & 300 & 0 \\
Four-digit year & 5 & 0 \\
Explicit month and day & 7 & 0 \\
Numeric month & 245 & 245 \\
Numeric day & 300 & 300 \\
Weekday expression & 0 & 0 \\
Numerical percentage & 300 & 300 \\
Percentage near yield term & 300 & 300 \\
Policy terms & 162 & 162 \\
Overseas rate terms & 195 & 195 \\
Named policy officials & 12 & 12 \\
\bottomrule

\end{tabular}

\medskip
Panel B: parts outside the commentary and remaining date expressions.

\smallskip
\begin{tabular}{lrr}\toprule Part & Primary mask & Strong mask\\\midrule
Reporter byline with e-mail address & 299 & 299 \\
Terminal-code footer & 300 & 300 \\
Footer format mark: messaging address & 161 & 161 \\
Footer format mark: link box & 210 & 210 \\
Footer format mark: exchange name A & 88 & 88 \\
Footer format mark: trading-platform name B & 212 & 212 \\
Flash note (full story to follow) & 297 & 297 \\
Futures contract month & 234 & 0 \\
Day-of-month phrase (``on the $N$th'') & 68 & 0 \\
\bottomrule

\end{tabular}\end{table*}

The trailer of an article is the longest run of lines at its end that are blank, contain a terminal code in angle brackets, a bracketed page code, a rule of carets, a link or an at sign, open or close a double-parenthesis block, or consist of a name alone in parentheses. A byline is a name line in the trailer; the byline with an address is a trailer containing an e-mail address. The footer is a trailer containing a terminal code. The four format marks are a messaging address, a link, the name of one exchange and the name of one trading platform, each detected by a fixed pattern. The flash note is the sentence announcing that the full story will follow. The outlook length is the number of non-space characters between the last line before the flash note that contains a percent sign and the note itself.

On \CueFlash{} days the article ends with the flash note. The outlook passage has a median length of \CueOutlookMed{} Japanese characters (10th and 90th percentiles \CueOutlookPten{} and \CueOutlookPninety{}). Rules using only past yields score at or below about 50\% on this sample (Table~\ref{S-tab:rules}).

Each of the seven flags is identical under the two masks on every day. The year rule groups days by their byline, by the four format marks, or by both, and assigns each day the most common year of its group (the earlier year on ties). Table~\ref{S-tab:cuerules} reports its hits in-sample and with the day left out of its own group. There are \CueBylines{} distinct bylines; the one article without a byline forms a further group.

\begin{table*}[!htbp]\centering\small
\caption{A year rule from non-content parts (primary mask; the strong mask gives the same figures): share of days (\%) on which the most common year of the day's group is the true year or within one year of it. Leave-one-out: that year computed without the day. Always naming the most common year scores \CueBase\%.}\label{S-tab:cuerules}
\fitwidth{\begin{tabular}{lrrrr}\toprule
Groups by & Groups & \begin{tabular}[b]{@{}r@{}}Year\\(in-sample)\end{tabular} & \begin{tabular}[b]{@{}r@{}}Within\\one year\end{tabular} & \begin{tabular}[b]{@{}r@{}}Year\\(leave-one-out)\end{tabular}\\\midrule
Format marks & \CueFormatGroups & \CueFormatYear & \CueFormatWithin & \CueFormatLoo\\
Byline & \CueBylineGroups & \CueBylineYear & \CueBylineWithin & \CueBylineLoo\\
Byline and format marks & \CueGroups & \CueRuleYear & \CueRuleWithin & \CueRuleLoo\\
\bottomrule\end{tabular}}\end{table*}

For the comparison in Sections~\ref{sec:datable} and~\ref{sec:linkage} of the main text, the trailer was cut from each strong-mask input, leaving a prefix of the same masked text. No e-mail address, link, format mark or byline line remains in any of the \NDays{} inputs, while the flash note remains where it was present. Claude Opus 5.5 dated and answered these inputs once, with the settings of the strong-mask run, and every request returned an answer. Table~\ref{S-tab:trimmed} gives the quantities fixed before sending. Exact-year recovery is \TrimYear\% against a permutation benchmark of \TrimYearPerm\%, and \TrimYearWithin\% of answers are within one year. The full and trimmed inputs produce the same direction on \TrimSame\% of days, and exact-year correctness changes on \TrimMoved{} days. Splitting the new direction answers by the dating of the full strong-mask input gives \TrimOldSplit{} points.

\begin{table*}[!htbp]\centering\small
\caption{Strong-mask input with and without the byline, contact lines and footer (Claude Opus 5.5, main sample, \NDays{} days, one run each). Exact year: share (\%) naming the true year. Accuracy: undated 20-day balanced accuracy (\%). Split: balanced accuracy on correct-year minus wrong-year days, by the dating of the same input (percentage points). Month-cluster 95\% intervals; the last column is paired by day.}\label{S-tab:trimmed}
\wideTable{\begin{tabular}{@{}llll@{}}\toprule
Quantity & Full input & Without byline and footer & Full minus without\\\midrule
Exact year & \OpusYearStrong{} \OpusYearStrongCI & \TrimYear{} \TrimYearCI & \TrimYearDrop\\
Accuracy & \OpusMS{} \OpusMSci & \TrimB{} \TrimBCI & \TrimBDiff\\
Split & \LinkSDiff & \TrimDiff & \\
Split, stratified & \LinkSStrat & \TrimStrat & \\
\bottomrule\end{tabular}}\end{table*}

\begin{table*}[!htbp]\centering\footnotesize\setlength{\tabcolsep}{4pt}
\caption{Benchmarks using only past yields on the main sample (\NDays{} days, \%). Unw.: unweighted accuracy; Bal.: balanced accuracy, which weights rising and falling days equally. Zero-change signals count as misses.}\label{S-tab:rules}
\begin{tabular}{@{}>{\raggedright\arraybackslash}p{0.30\linewidth}rrrrr@{}}\toprule Rule & Unw.\ (1d) & Bal.\ (1d) & Unw.\ (20d) & Bal.\ (20d) & Zero signals\\\midrule
Sign of the previous one-day change & 39.0 & 39.4 & 43.7 & 43.4 & 43 \\
Sign of the change over the previous 20 sessions & 48.7 & 48.8 & 50.3 & 50.2 & 6 \\
Always UP & 54.7 & 50.0 & 47.3 & 50.0 & 0 \\
Always DOWN & 45.3 & 50.0 & 52.7 & 50.0 & 0 \\
\bottomrule

\end{tabular}\end{table*}

\section{Output-limit truncation and the OpenAI models}\label{S-sec:outputlimit}
Request settings and output caps for each model are listed in Appendix~\ref{app:settings} of the main text. Table~\ref{S-tab:outputlimit} counts the requests that stopped at the output limit across the initial main-sample, later-sample, post-boundary, and strong-mask runs (Anthropic: stop reason indicating the token cap; OpenAI: incomplete status due to the output cap); the later OpenAI requests of Section~\ref{S-sec:cutoff} are not included. Under the fixed scoring rule, truncated responses are parsed like any other and unparseable ones count as misses. Truncation is most frequent for the dating request in the main sample for Claude Opus 4.5 (\OpusCutsYM{} of 300 under the 256-token cap, of which \OpusCutValidYM{} still contained a valid year--month and \OpusCutInvalidYM{} were invalid) and Claude Haiku 5.5 (\HaikuYMCut{} of 300, all invalid), and for SM at 20 days in the main sample for GPT-5.5 (\GptInvalidF{} of 300, all invalid).

Two specified treatments were applied to each of the \OlsReconciled{} cells defined by model, sample, condition, horizon and run: (a) excluding the responses stopped at the output cap and (b) keeping only valid parsed answers. For the initial 900-token SM answers of GPT-5.5 (Section~\ref{S-sec:gpt55detail}), excluding truncated responses raises balanced accuracy from \GptBaseF{} to \GptCutF{} (in percent; $N=\GptCutFN{}$), and DM$-$SM remains strongly positive at \GptCutDMF{} points ($N=\GptCutCommonN{}$). Restricting to common untruncated days selects on model outputs, so this subset need not represent all main-sample days. For Claude Haiku 4.5, the true date-only question scores \HaikuOldDOValid\% on the \HaikuOldDOValidN{} days with a parseable direction, including refusals that mention a direction. When only valid answers are kept, two readings of Claude Haiku 4.5 change: Unmasked$-$M moves from \HaikuOldDMBase{} to \HaikuOldDMValid{} points, so its interval now excludes zero, and following moves from \HaikuOldFollowBase{} to \HaikuOldFollowValid{} points, so its interval now includes zero. No other within-model main-sample contrast or diagnostic changes whether its 95\% interval strictly excludes the null.

\begin{table*}[!htbp]\centering\footnotesize\setlength{\tabcolsep}{4pt}
\caption{Responses that stopped at the output limit in the initial runs: the main sample with its follow-ups, the later-sample articles of 2025--2026, date-only questions after the boundary, and the strong mask. The later OpenAI requests (Section~\ref{S-sec:cutoff}) are not included. Limit: output tokens allowed; Max: largest output observed (for OpenAI, including reasoning tokens); Largest cell: sample, condition and horizon with the highest share truncated.}\label{S-tab:outputlimit}
\fitwidth{\begin{tabular}{lrrrrrl}\toprule
Model & Limit & Responses & Truncated & \% & Max & Largest cell\\\midrule
Opus 5.5 & 1,000 & 8,440 & 3 & 0.0 & 1,000 & Main Dating: 2 of 300 \\
Haiku 5.5 & 1,000 & 7,408 & 74 & 1.0 & 1,000 & Main Dating: 67 of 300 \\
Opus 4.5 & 256 & 6,208 & 166 & 2.7 & 256 & Main Dating: 166 of 300 \\
Sonnet 4.5 & 256 & 5,308 & 46 & 0.9 & 256 & Main Dating: 41 of 300 \\
Haiku 4.5 & 256 & 5,308 & 97 & 1.8 & 256 & Later DM 20d: 14 of 251 \\
GPT-5.5 & 900 & 600 & 48 & 8.0 & 900 & Main SM 20d: 44 of 300 \\
GPT-5.4-mini & 600 & 2,700 & 1 & 0.0 & 600 & Main SM 20d: 1 of 300 \\
\bottomrule

\end{tabular}}\end{table*}

\subsection{GPT-5.5, GPT-5 and o3}\label{S-sec:gpt55detail}
The OpenAI conditions were collected with different output limits. GPT-5.5 first answered DM and SM on all main-sample days with a 900-token cap. Subsequent requests added the other conditions; several dating responses reached their output cap before a year appeared (\GfYMOldCut{} for GPT-5.5, \GvYearOldCut{} for GPT-5 and \OtYearOldCut{} unreadable for o3). Dating was therefore requested again with a 4,000-token cap. None of the requests under the 4,000-token cap stopped at that limit.

Table~\ref{S-tab:openaisplits} gives the year split under each version of the dating answers. The main text uses the 4,000-token versions of the dating and shifted-date answers. With the 900-token dating answers, GPT-5.5 has only 14 wrong-year days with a readable year; with the 4,000-token answers, \GfWMissN{}. The two versions are separate runs, so a day's classification can change for reasons other than the cap. For SM, the 4,000-token answers agree in direction with the 900-token answers on \GfFSame\% of the days on which both are valid; balanced accuracy is \GfF\% \GfFci{} with the higher cap, against \GfFOld\% with \GfFOldCut{} truncated answers counted as wrong.

\begin{table*}[!htbp]\centering\footnotesize
\caption{Undated 20-day balanced accuracy by the model's own dating, for each version of the dating answers. Correct / Wrong: days placed in the correct / a wrong year; Excluded: days without a readable year. Difference: correct-year minus wrong-year days. Estimates with fewer than 20 days on a side are shown for reference and are not read.}\label{S-tab:openaisplits}
\fitwidth{\begin{tabular}{@{}>{\raggedright\arraybackslash}p{12em}rrrl@{}}\toprule
Model and dating answers & Correct & Wrong & Excluded & Difference\\\midrule
GPT-5.5, primary mask, dating at 900 & 188 & 14 & 98 & +41.2 [+6.3, +72.2] \\
GPT-5.5, primary mask, dating at 4,000 & 247 & 53 & 0 & +19.6 [+4.8, +35.8] \\
GPT-5.5, strong mask, dating at 4,000 & 152 & 148 & 0 & +7.3 [$-$3.8, +18.6] \\
\midrule
o3, dating at 1,000 & 192 & 51 & 57 & +4.5 [$-$7.3, +15.9] \\
o3, dating at 4,000 & 223 & 77 & 0 & +5.7 [$-$5.1, +16.1] \\
GPT-5, dating at 1,000 & 165 & 42 & 93 & $-$6.3 [$-$23.7, +12.3] \\
GPT-5, dating at 4,000 & 211 & 89 & 0 & +6.0 [$-$7.0, +19.2] \\
\bottomrule

\end{tabular}}\end{table*}

\section{Dependence and multiplicity}\label{S-sec:inferencedetail}\label{S-app:subperiods}\label{S-app:venue}\label{S-app:years}
The main text uses month-cluster intervals and Holm's adjustment within families over the six models with complete article conditions, built from four groups of quantities: the date-line differences (DM$-$M and SM$-$M), the date-only scores, the following diagnostics (both versions of the date-only concordance, the level-only control, balanced following and SM$-$M on opposed days) and the horizon differences. The comparison of the true-date forecast with the true date-only answer (Section~\ref{sec:dateonly} of the main text) forms a separate five-test family over the Anthropic models. The follow-up diagnostics of the Claude 4.5 models enter these families; the unweighted and balanced versions of the date-line and horizon differences form separate families, and second runs are adjusted separately. Two-sided bootstrap $p$-values use \PReplicates{} month-cluster replicates, $p = \min\{1, 2\min((\#\{v \le t_0\}+1)/(R+1),\, (\#\{v \ge t_0\}+1)/(R+1))\}$. A separate supplementary data file (CSV) lists every test with its family, estimate, unadjusted $p$-value, both Holm adjustments and interval reading; families F1 to F4 follow the order of the four groups above, and F5, the five-test family, is outside the adjustment over all tests. An interval is computed only when each condition has at least 98\% of its responses and there are at least 40 common days, 12 months, both outcome classes and 90\% usable resamples.

Outside the six models, the date-line contrasts below include only the DM$-$SM contrast of GPT-5.5, computed from its initial DM and SM answers at the 900-token cap (Section~\ref{S-sec:gpt55detail}). On the non-overlapping days below, each selected closed window starts at the preceding observed yield date and ends 20 sessions after the article date, and the next window must begin strictly after the previous one ends. This rule avoids shared endpoint levels as well as overlapping changes.

We repeat the two date-line contrasts DM$-$M and SM$-$M of the six models with complete article conditions under other dependence schemes. For Claude Opus 5.5, the interval for the shifted-date fall SM$-$M excludes zero under every scheme, including circular blocks of three and six months and the 70 non-overlapping days selected greedily from the earliest date ($-$22.8 [$-$38.6, $-$6.4] points, balanced). The readings of its DM$-$SM contrast and its second-run SM$-$M (against zero) and of its two date-only scores (against 50\%) are likewise unchanged across schemes, as is the reading of the DM$-$SM contrast of GPT-5.5. The true-date gain DM$-$M of Claude Opus 5.5 is less robust. Its interval excludes zero under month clusters and circular blocks but reaches zero on the non-overlapping subset (+11.5 [0.0, +23.3] points; lower bound $-$0.04 to two decimals). Among the other models, the interval reading changes from month clusters for SM$-$M of Claude Haiku 5.5 (six-month blocks and the non-overlapping days); DM$-$M of GPT-5.4-mini (the non-overlapping days); SM$-$M of Claude Sonnet 4.5 (the non-overlapping days). Of the 384 readings of all quantities of these models and GPT-5.5 under the three other schemes, 43 differ from the month-cluster reading, 2 of them under three-month blocks. The unweighted and balanced definitions agree on every DM$-$M, SM$-$M and DM$-$SM reading and differ only for Unmasked$-$M on the non-overlapping days (Claude Opus 5.5 and Claude Haiku 5.5).

After Holm adjustment within families, Claude Opus 5.5 is the only model whose SM$-$M remains below zero, and DM$-$M remains positive for Claude Opus 5.5, Claude Haiku 5.5 and GPT-5.4-mini. The balanced concordance of Claude Opus 5.5 with the shifted date-only answers remains above 50\% (family Holm $p = 0.006$). The balanced horizon difference of the true-date gain (DM$-$M at 20 days minus one day) of Claude Opus 5.5 remains significant within its horizon family ($p = 0.022$) but not under Holm's adjustment across all 61 first-run tests ($p = 0.125$).

\subsection*{Dependence in the dating-linkage comparisons}
Table~\ref{S-tab:linkagedependence} repeats the central comparisons of Sections~\ref{sec:linkage} and~\ref{sec:lean} with circular blocks of three and six sample months, as for the date-line contrasts above. Of the \DepNQuant{} interval quantities behind these comparisons, \DepBlockThreeChanges{} change position relative to zero under three-month blocks; under six-month blocks, \DepBlockSixChanges{} does, a descriptive control on unweighted accuracy. The blocks leave every central reading unchanged, including the strong-mask difference between Claude Opus 5.5 and GPT-5.5 (\DepDiffStrongBlockThree{} and \DepDiffStrongBlockSix{} points under three- and six-month blocks). On the \DepNonOverlapN{} non-overlapping days used for the date-line contrasts, only \DepMissOpusNO{} primary-mask articles of Claude Opus 5.5 and \DepMissGptNO{} of GPT-5.5 are dated to a wrong year, and the strong-mask groups shrink to about a quarter of their full-sample size (\DepMissOpusStrongNO{} wrong-year articles for Claude Opus 5.5); on these days the interval of \DepNonOverlapCentralChanges{} of the \DepNCentral{} central comparisons changes position relative to zero.

\begin{table*}[!htbp]\centering\footnotesize\setlength{\tabcolsep}{7pt}
\caption{The central dating-linkage comparisons (Tables~\ref{tab:linkage} and~\ref{tab:linkagefollowing} of the main text) under other dependence schemes. MC: month clusters. Blocks: circular blocks of three or six sample months. Panel C: differences computed on the same draws.}\label{S-tab:linkagedependence}
\fitwidth{\begin{tabular}{@{}llll@{}}\toprule
Comparison & MC & Three-month blocks & Six-month blocks\\\midrule
\emph{Panel A: Claude Opus 5.5} & & & \\
Primary mask: year & \begin{tabular}[t]{@{}l@{}}+30.8\\{[}+16.7, +45.4]\end{tabular} & \begin{tabular}[t]{@{}l@{}}+30.8\\{[}+15.4, +47.4]\end{tabular} & \begin{tabular}[t]{@{}l@{}}+30.8\\{[}+15.1, +47.1]\end{tabular} \\
Primary mask: year--month & \begin{tabular}[t]{@{}l@{}}+28.5\\{[}+16.0, +40.8]\end{tabular} & \begin{tabular}[t]{@{}l@{}}+28.5\\{[}+15.6, +41.3]\end{tabular} & \begin{tabular}[t]{@{}l@{}}+28.5\\{[}+16.0, +41.5]\end{tabular} \\
Primary mask: year, stratified & \begin{tabular}[t]{@{}l@{}}+27.5\\{[}+11.2, +42.1]\end{tabular} & \begin{tabular}[t]{@{}l@{}}+27.5\\{[}+11.8, +42.8]\end{tabular} & \begin{tabular}[t]{@{}l@{}}+27.5\\{[}+11.7, +42.9]\end{tabular} \\
Strong mask: year & \begin{tabular}[t]{@{}l@{}}+20.7\\{[}+9.2, +32.4]\end{tabular} & \begin{tabular}[t]{@{}l@{}}+20.7\\{[}+9.6, +32.0]\end{tabular} & \begin{tabular}[t]{@{}l@{}}+20.7\\{[}+9.4, +31.7]\end{tabular} \\
Strong mask: year--month & \begin{tabular}[t]{@{}l@{}}+20.4\\{[}+9.3, +32.2]\end{tabular} & \begin{tabular}[t]{@{}l@{}}+20.4\\{[}+9.0, +31.2]\end{tabular} & \begin{tabular}[t]{@{}l@{}}+20.4\\{[}+8.9, +31.9]\end{tabular} \\
Strong mask: year, stratified & \begin{tabular}[t]{@{}l@{}}+20.8\\{[}+8.0, +33.9]\end{tabular} & \begin{tabular}[t]{@{}l@{}}+20.8\\{[}+8.2, +34.3]\end{tabular} & \begin{tabular}[t]{@{}l@{}}+20.8\\{[}+7.5, +36.4]\end{tabular} \\
Strong mask: directional shift, balanced & \begin{tabular}[t]{@{}l@{}}+19.6\\{[}+5.4, +33.0]\end{tabular} & \begin{tabular}[t]{@{}l@{}}+19.6\\{[}+5.0, +33.0]\end{tabular} & \begin{tabular}[t]{@{}l@{}}+19.6\\{[}+5.5, +35.3]\end{tabular} \\
Strong mask: directional shift, unweighted & \begin{tabular}[t]{@{}l@{}}+24.0\\{[}+8.4, +38.2]\end{tabular} & \begin{tabular}[t]{@{}l@{}}+24.0\\{[}+8.1, +38.6]\end{tabular} & \begin{tabular}[t]{@{}l@{}}+24.0\\{[}+8.4, +42.2]\end{tabular} \\
\midrule
\emph{Panel B: GPT-5.5} & & & \\
Primary mask: year & \begin{tabular}[t]{@{}l@{}}+19.6\\{[}+4.8, +35.8]\end{tabular} & \begin{tabular}[t]{@{}l@{}}+19.6\\{[}+4.8, +37.2]\end{tabular} & \begin{tabular}[t]{@{}l@{}}+19.6\\{[}+7.0, +35.3]\end{tabular} \\
Primary mask: year--month & \begin{tabular}[t]{@{}l@{}}+22.3\\{[}+9.7, +35.1]\end{tabular} & \begin{tabular}[t]{@{}l@{}}+22.3\\{[}+9.8, +36.3]\end{tabular} & \begin{tabular}[t]{@{}l@{}}+22.3\\{[}+9.8, +36.7]\end{tabular} \\
Strong mask: year & \begin{tabular}[t]{@{}l@{}}+7.3\\{[}$-$3.8, +18.6]\end{tabular} & \begin{tabular}[t]{@{}l@{}}+7.3\\{[}$-$3.9, +18.9]\end{tabular} & \begin{tabular}[t]{@{}l@{}}+7.3\\{[}$-$3.8, +19.1]\end{tabular} \\
Strong mask: year--month & \begin{tabular}[t]{@{}l@{}}+11.2\\{[}+0.1, +21.9]\end{tabular} & \begin{tabular}[t]{@{}l@{}}+11.2\\{[}+1.6, +20.8]\end{tabular} & \begin{tabular}[t]{@{}l@{}}+11.2\\{[}+2.5, +20.6]\end{tabular} \\
Strong mask: directional shift, balanced & \begin{tabular}[t]{@{}l@{}}+11.6\\{[}$-$3.1, +25.3]\end{tabular} & \begin{tabular}[t]{@{}l@{}}+11.6\\{[}$-$4.4, +27.6]\end{tabular} & \begin{tabular}[t]{@{}l@{}}+11.6\\{[}$-$6.6, +30.0]\end{tabular} \\
\midrule
\emph{Panel C: Opus 5.5 minus GPT-5.5} & & & \\
Primary mask: year split & \begin{tabular}[t]{@{}l@{}}+11.2\\{[}$-$8.7, +30.1]\end{tabular} & \begin{tabular}[t]{@{}l@{}}+11.2\\{[}$-$9.2, +27.5]\end{tabular} & \begin{tabular}[t]{@{}l@{}}+11.2\\{[}$-$6.7, +24.9]\end{tabular} \\
Strong mask: year split & \begin{tabular}[t]{@{}l@{}}+13.4\\{[}+0.3, +26.0]\end{tabular} & \begin{tabular}[t]{@{}l@{}}+13.4\\{[}+1.6, +24.8]\end{tabular} & \begin{tabular}[t]{@{}l@{}}+13.4\\{[}+0.8, +27.1]\end{tabular} \\
\bottomrule

\end{tabular}}
\end{table*}

\section{Comparisons on the dating split}\label{S-sec:linkagecontrols}
Table~\ref{S-tab:datable} gives the dating answers behind the splits.

\begin{table*}[!htbp]\centering\small
\caption{Publication year inferred from the masked article. Exact year: share naming the true year. Permutation: 97.5th percentile of that share after permuting answers across days. Invalid (cut): unparseable answers (stopped at the output cap). The OpenAI models below the rule were asked with a 4,000-token cap; their answers under the original caps are described in Section~\ref{S-sec:gpt55detail}. The exact year--month share was not computed for the 4,000-token answers of o3 and GPT-5 (blank cells).}\label{S-tab:datable}
\fitwidth{\begin{tabular}{lrrrrr}\toprule
Model & Exact year & Permutation & \begin{tabular}[b]{@{}r@{}}Within\\one year\end{tabular} & \begin{tabular}[b]{@{}r@{}}Exact\\year--month\end{tabular} & \begin{tabular}[b]{@{}r@{}}Invalid\\(cut)\end{tabular}\\\midrule
Opus 5.5 & 86.0 [80.6, 90.9] & 16.3 & 92.3 & 72.7 & 2 (2) \\
Haiku 5.5 & 53.7 [46.1, 60.9] & 13.0 & 64.7 & 31.7 & 67 (67) \\
Opus 4.5 & 45.3 [37.7, 52.9] & 15.7 & 63.0 & 18.0 & 4 (166) \\
Sonnet 4.5 & 45.3 [38.0, 52.7] & 15.3 & 57.0 & 28.3 & 0 (41) \\
Haiku 4.5 & 27.0 [21.1, 33.1] & 11.7 & 40.7 & 13.7 & 0 (0) \\
\midrule
GPT-5.5 & 82.3 [77.2, 87.2] & 16.3 & 92.3 & 67.7 & 0 (0) \\
o3 & 74.3 [67.5, 80.4] & 15.7 & 86.0 &  & 0 (0) \\
GPT-5 & 70.3 [63.8, 76.5] & 16.0 & 81.3 &  & 0 (0) \\
\bottomrule

\end{tabular}}\end{table*}

Under the primary mask, supplying the true date on articles whose inferred year and month are off by at least two months raises Claude Opus 5.5's balanced accuracy to \LinkDMMiss\% on these \LinkDMMissN{} articles (descriptive; no interval was computed).

Figure~\ref{fig:linkagecontrols} of the main text gives the one-day answers split by each model's own dating and the answers of six other models split by Claude Opus 5.5's dating, with their intervals. The one-day answers use the primary-mask text, and the other models were listed before the splits were computed. Table~\ref{S-tab:linkagecontrolsgpt} applies GPT-5.5's dating in the same way.

Applying Claude Opus 5.5's dating to the six other models also permits the directional-shift comparison from Section~\ref{sec:lean} of the main text. None of their balanced shifts has an interval that excludes zero; the largest point estimate is \LinkJOther{} points, for \LinkJOtherName{}. The reverse check uses the strong-mask same-direction and opposite-direction groups built from GPT-5.5's misdating: applied to the undated 20-day answers of the \GfLeanOtherN{} other models, it gives a balanced shift whose interval excludes zero only for GPT-5.4-mini (\GfLeanOtherMini{} points).

\begin{table*}[!htbp]\centering\small
\caption{The year split of GPT-5.5 applied to other answers: balanced accuracy on its correct-year minus wrong-year days. Top: its own one-day answers, and its 20-day difference under each mask minus the one-day difference on the same draws. Below: the undated 20-day answers of other models. One-day and other-model answers are to the primary-mask article.}\label{S-tab:linkagecontrolsgpt}
\fitwidth{\begin{tabular}{@{}lll@{}}\toprule
Answers & Primary-mask split & Strong-mask split\\\midrule
GPT-5.5, one-day horizon & $-$6.5 [$-$19.8, +7.6] & +2.9 [$-$9.1, +16.1] \\
GPT-5.5, 20 days minus one day & +26.0 [+3.0, +49.0] & +4.4 [$-$12.2, +20.8] \\
\midrule
Opus 5.5, 20 days & +18.8 [+3.7, +33.4] & +8.7 [$-$0.3, +18.0] \\
Haiku 5.5, 20 days & +2.5 [$-$14.0, +16.3] & +8.6 [$-$3.5, +19.8] \\
Opus 4.5, 20 days & +0.3 [$-$5.4, +5.2] & +4.3 [$-$0.6, +8.7] \\
Sonnet 4.5, 20 days & +5.2 [$-$10.1, +20.8] & +1.6 [$-$8.6, +11.9] \\
Haiku 4.5, 20 days & +3.6 [$-$2.4, +10.9] & +0.4 [$-$4.1, +5.4] \\
GPT-5.4-mini, 20 days & $-$5.7 [$-$17.8, +7.8] & $-$3.0 [$-$13.5, +7.6] \\
GPT-4.1, 20 days & $-$5.5 [$-$19.5, +8.9] & $-$2.9 [$-$14.8, +9.0] \\
o3, 20 days & +2.2 [$-$8.8, +13.7] & +11.2 [+1.4, +21.0] \\
GPT-5, 20 days & $-$2.4 [$-$16.3, +12.3] & +0.5 [$-$11.1, +12.9] \\
\bottomrule

\end{tabular}}\end{table*}

Table~\ref{S-tab:articleeffects} compares models within the same article. The regression is a linear probability model of whether the undated 20-day answer is correct, with article effects, model-by-realized-direction effects, and an indicator for the model naming the correct year. The indicator has one coefficient per model in Panel A and one common coefficient in Panel B, where only the articles that exactly one of the two models dates correctly identify it. The coefficient is a difference in the share of correct answers, whereas the year split is a difference in balanced accuracy. In the U.S.\ Treasury sample (Section~\ref{S-sec:ust}), the strong-mask coefficient is \AfeUst{} points with \AfeUstN{} such articles and \AfeUstComplete{} points with \AfeUstCompleteN{} once the forecasts that stopped at the output cap are excluded; under the primary mask exactly one of the two models dates the article correctly in only \AfeUstPrimaryN{} cases, too few to read a coefficient.

\begin{table*}[!htbp]\centering\small
\caption{Comparisons within the same article: the undated 20-day answer and the model's own dating. Coefficient: percentage points on an indicator for naming the correct year, in a linear probability model of a correct answer with article effects and model-by-realized-direction effects; month-cluster 95\% intervals, unadjusted. Panel A: the eight models on primary-mask text in the main sample, one coefficient per model; Correct / Wrong year: number of articles. Panel B: Claude Opus 5.5 and GPT-5.5 only, one common coefficient; One correct: articles for which exactly one of the two models names the correct year; complete forecasts only: without the forecasts that stopped at the output cap. Panel C: share of correct answers (\%) in the main sample under the strong mask, by which of the two models names the correct year. An answer without a readable direction counts as wrong, and observations without a readable year are excluded.}\label{S-tab:articleeffects}
\begin{tabular}{@{}lrrl@{}}\toprule
\multicolumn{4}{@{}l}{\emph{Panel A: eight models}}\\
Model & Correct year & Wrong year & Coefficient\\\midrule
Claude Opus 5.5 & 258 & 40 & +27.9 [+9.4, +45.2] \\
GPT-5.5 & 247 & 53 & +16.4 [+3.5, +29.8] \\
o3 & 223 & 77 & +5.5 [$-$7.3, +18.3] \\
GPT-5 & 211 & 89 & +1.9 [$-$9.8, +14.0] \\
Claude Opus 4.5 & 136 & 160 & $-$1.5 [$-$8.9, +5.6] \\
Claude Haiku 5.5 & 161 & 72 & $-$2.0 [$-$16.5, +12.4] \\
Claude Sonnet 4.5 & 136 & 164 & $-$4.8 [$-$16.4, +6.2] \\
Claude Haiku 4.5 & 81 & 219 & $-$6.0 [$-$14.2, +1.0] \\
\bottomrule

\end{tabular}

\medskip
\begin{tabular}{@{}lrrl@{}}\toprule
\multicolumn{4}{@{}l}{\emph{Panel B: the two leading models}}\\
Sample and mask & Articles & One correct & Coefficient\\\midrule
Main sample, primary mask & 298 & 45 & +7.9 [$-$15.1, +30.7] \\
Main sample, strong mask & 299 & 50 & $-$3.8 [$-$18.9, +12.9] \\
U.S.\ Treasuries, strong mask & 220 & 38 & +29.0 [+3.5, +53.7] \\
\quad complete forecasts only & 184 & 24 & +12.2 [$-$18.2, +44.1] \\
\bottomrule

\end{tabular}

\medskip
\begin{tabular}{@{}lrrr@{}}\toprule
\multicolumn{4}{@{}l}{\emph{Panel C: articles by which model names the correct year}}\\
Correct year named by & Articles & Claude Opus 5.5 & GPT-5.5\\\midrule
Both models & 130 & 73.1 & 67.7 \\
Claude Opus 5.5 only & 29 & 69.0 & 62.1 \\
GPT-5.5 only & 21 & 61.9 & 47.6 \\
Neither model & 119 & 48.7 & 56.3 \\
\bottomrule

\end{tabular}
\end{table*}

\section{Supplied dates}\label{S-sec:supplieddetail}

\subsection{Auxiliary paired comparisons of the true-date forecast with the date alone}\label{S-sec:pairedaux}
This subsection extends the paired comparison of Section~\ref{sec:paired} of the main text. On the days where DM and the true date-only answer of Claude Opus 5.5 differ, DM is correct on \PairedOpusBetter{} and the date-only answer on \PairedOpusWorse{}. For Claude Haiku 5.5, whose date-only answers are near 50\%, DM exceeds the date-only answer by \PairedHaikuDiff{} points. For GPT-5.5 the two differ by \GfDMmDO{} points. Table~\ref{S-tab:accuracy} gives the accuracy levels behind the date-line contrasts of the main text, and Tables~\ref{S-tab:conflict} and~\ref{S-tab:sidingbalanced} give the concordance and the level-only control for the six models.

\begin{table*}[!htbp]
\centering\small
\caption{20-day balanced accuracy (\%) on the main sample (\NDays{} days, six models with complete article conditions), with month-cluster 95\% intervals; their paired contrasts are in Figure~\ref{fig:effects} of the main text. M: masked text, no date; DM: the same masked text with the true date; SM: the same masked text with the shifted date ($-250$ sessions). GPT-5.5 is reported in Section~\ref{S-sec:gpt55detail}.}\label{S-tab:accuracy}
\begin{tabular}{llll}\toprule Model & M & DM & SM\\\midrule
Opus 5.5 & 77.2 [72.2, 81.6] & 90.0 [86.0, 93.6] & 51.1 [43.8, 58.1] \\
Haiku 5.5 & 55.5 [48.6, 62.6] & 71.9 [67.0, 76.8] & 46.0 [39.6, 52.2] \\
GPT-5.4-mini & 51.4 [46.1, 56.7] & 58.5 [53.0, 64.0] & 52.7 [46.8, 58.5] \\
Opus 4.5 & 50.0 [46.8, 52.9] & 52.4 [50.1, 55.1] & 50.1 [45.5, 54.3] \\
Sonnet 4.5 & 55.0 [49.6, 60.2] & 51.8 [46.1, 57.2] & 48.4 [42.9, 53.9] \\
Haiku 4.5 & 47.6 [45.4, 49.5] & 48.0 [45.2, 50.8] & 47.6 [44.5, 50.2] \\
\bottomrule

\end{tabular}
\end{table*}

\begin{table*}[!htbp]\centering\footnotesize\setlength{\tabcolsep}{5pt}
\caption{Date-only concordance and alternative explanations. Concordance (\%): among valid days on which the shifted date-only answer differs from M, the share on which SM equals it ($n$ days; balanced version in Table~\ref{S-tab:sidingbalanced}). $L$ (L for level): sign of the yield before the article day minus the yield before the shifted date (Section~\ref{S-sec:levelrule}). Opposed SM$-$M: agreement with $s$ on the \NOpposed{} days with $L \neq s$. Level control: Section~\ref{S-sec:levelrule} (bound \PropOneBound{} points). Following: SM$-$M in balanced agreement with $s$. (2nd): second run.}\label{S-tab:conflict}
\fitwidth{\begin{tabular}{lllll}\toprule
Model & Concordance (\%) ($n$) & Opposed SM$-$M & Level control & Following\\\midrule
Opus 5.5 & \begin{tabular}[t]{@{}l@{}}75.7\\{[}67.2, 82.8] (148)\end{tabular} & \begin{tabular}[t]{@{}l@{}}+31.1\\{[}+19.2, +42.0]\end{tabular} & \begin{tabular}[t]{@{}l@{}}+58.9\\{[}+49.3, +67.7]\end{tabular} & \begin{tabular}[t]{@{}l@{}}+28.4\\{[}+21.2, +35.9]\end{tabular} \\
Opus 5.5 (2nd) & \begin{tabular}[t]{@{}l@{}}74.8\\{[}65.6, 83.0] (155)\end{tabular} & \begin{tabular}[t]{@{}l@{}}+37.9\\{[}+24.3, +50.3]\end{tabular} & \begin{tabular}[t]{@{}l@{}}+59.3\\{[}+48.3, +70.0]\end{tabular} & \begin{tabular}[t]{@{}l@{}}+30.6\\{[}+21.9, +39.4]\end{tabular} \\
Haiku 5.5 & \begin{tabular}[t]{@{}l@{}}48.2\\{[}39.1, 57.3] (139)\end{tabular} & \begin{tabular}[t]{@{}l@{}}+35.6\\{[}+26.3, +43.4]\end{tabular} & \begin{tabular}[t]{@{}l@{}}+27.7\\{[}+16.1, +39.1]\end{tabular} & \begin{tabular}[t]{@{}l@{}}+19.5\\{[}+11.6, +26.6]\end{tabular} \\
Haiku 5.5 (2nd) & \begin{tabular}[t]{@{}l@{}}40.3\\{[}32.0, 48.9] (129)\end{tabular} & \begin{tabular}[t]{@{}l@{}}+36.4\\{[}+26.4, +45.9]\end{tabular} & \begin{tabular}[t]{@{}l@{}}+34.3\\{[}+23.3, +45.2]\end{tabular} & \begin{tabular}[t]{@{}l@{}}+15.8\\{[}+7.9, +23.7]\end{tabular} \\
Opus 4.5 & \begin{tabular}[t]{@{}l@{}}25.4\\{[}15.1, 36.5] (71)\end{tabular} & \begin{tabular}[t]{@{}l@{}}+6.1\\{[}0.0, +13.3]\end{tabular} & \begin{tabular}[t]{@{}l@{}}$-$6.1\\{[}$-$23.2, +11.1]\end{tabular} & \begin{tabular}[t]{@{}l@{}}+2.5\\{[}$-$2.0, +6.9]\end{tabular} \\
Sonnet 4.5 & \begin{tabular}[t]{@{}l@{}}44.4\\{[}35.5, 53.4] (133)\end{tabular} & \begin{tabular}[t]{@{}l@{}}$-$2.3\\{[}$-$14.1, +8.0]\end{tabular} & \begin{tabular}[t]{@{}l@{}}+8.4\\{[}$-$4.0, +20.6]\end{tabular} & \begin{tabular}[t]{@{}l@{}}$-$3.5\\{[}$-$10.9, +3.4]\end{tabular} \\
Haiku 4.5 & \begin{tabular}[t]{@{}l@{}}2.3\\{[}0.5, 4.5] (177)\end{tabular} & \begin{tabular}[t]{@{}l@{}}$-$4.5\\{[}$-$9.6, $-$0.7]\end{tabular} & \begin{tabular}[t]{@{}l@{}}+5.4\\{[}$-$12.3, +23.3]\end{tabular} & \begin{tabular}[t]{@{}l@{}}$-$3.9\\{[}$-$7.1, $-$1.1]\end{tabular} \\
GPT-5.4-mini & \NotAcquired & \begin{tabular}[t]{@{}l@{}}+5.3\\{[}+0.8, +9.8]\end{tabular} & \begin{tabular}[t]{@{}l@{}}+12.1\\{[}+0.1, +23.1]\end{tabular} & \begin{tabular}[t]{@{}l@{}}+3.0\\{[}$-$0.9, +6.9]\end{tabular} \\
\bottomrule

\end{tabular}}\end{table*}

\FloatBarrier
\begin{table*}[!htbp]\centering\footnotesize\setlength{\tabcolsep}{5pt}
\caption{Direction-balanced date-only concordance on valid discordant days. Date-only up/down: days by the direction of the shifted date-only answer; SM up: share of UP answers under SM (\%); Marginal: agreement expected under independence with the observed shares (\%); Bal.\ concordance: mean over the two directions (\%); Holm: adjusted $p$ within family 3 (n/a tests count at $p=1$).}\label{S-tab:sidingbalanced}
\fitwidth{\begin{tabular}{@{}lrrrrll@{}}\toprule
Model & \shortstack{Date-only\\up} & \shortstack{Date-only\\down} & SM up & Marginal & Bal.\ concordance & Holm\\\midrule
Opus 5.5 & 74 & 74 & 50.0 & 50.0 & 75.7 [67.2, 82.8] & 0.006 \\
Opus 5.5 (2nd) & 72 & 83 & 45.8 & 50.3 & 74.7 [65.4, 82.8] & 0.002 \\
Haiku 5.5 & 91 & 48 & 32.4 & 44.5 & 54.0 [44.0, 64.1] & 1.000 \\
Haiku 5.5 (2nd) & 79 & 50 & 32.6 & 46.1 & 43.9 [35.7, 52.2] & 0.145 \\
Opus 4.5 & 17 & 54 & 70.4 & 39.4 & 30.8 [18.5, 44.2] & 0.119 \\
Sonnet 4.5 & 2 & 131 & 54.1 & 46.0 & 22.5 [n/a] & n/a \\
Haiku 4.5 & 176 & 1 & 1.7 & 2.2 & 50.9 [n/a] & n/a \\
\bottomrule

\end{tabular}}\end{table*}

\subsection{Re-reading of answers}\label{S-sec:rescoring}
The fixed parser reads the first UP, DOWN or Japanese directional token in a response, so it can also classify an answer that declines to choose but mentions both words. As a sensitivity analysis, we re-read the recorded responses as explicit choices, hedged choices, conflicting choices, mention-only refusals or answers without a direction, and re-scored them with hedged choices retained or counted as invalid. Mention-only answers are concentrated in the date-only questions for Claude Haiku 5.5 (17 of 300 under the true date and 28 under the shifted date at 20 days) and Claude Haiku 4.5 (187 under the true date). For Claude Opus 5.5, 896 of the 900 first-run 20-day answers under M, DM and SM are explicit choices, and under both re-readings its readings, like the first-run 20-day readings of Claude Haiku 5.5, are unchanged.

\subsection{Restricted sign-of-level-difference control}\label{S-sec:levelrule}\label{S-app:levelrule}
This subsection defines the date-only concordance and the level-only control $T$ and derives the bound on $T$ used in Section~\ref{sec:metricanddiag} of the main text. The control asks whether a rule on yield levels alone, such as mean reversion, could produce following. Let $R$ denote the shifted date-only answer. The unweighted concordance is the share of valid days with $R\neq\text{M}$ on which SM equals $R$; its direction-balanced version averages that share over days with $R=$ UP and $R=$ DOWN, so that a constant answer scores 50\%. For Claude Opus 5.5 under the primary mask, the two versions have the same point estimate because the discordant subset contains equal numbers of days with $R=$ UP and $R=$ DOWN. For the level rule, let $L_k$ (L for level) be the sign of the yield at the article day minus the yield at the shifted date (previous closes), $A=\{L_k=s_k\}$ and $O=\{L_k\neq s_k\}$, and
\[
T = \Pr(\mathrm{SM}_k = s_k \mid O) + \Pr(\mathrm{SM}_k = s_k \mid A) - 1 .
\]
Let $w_A$ and $w_O$ be the shares of positive $L$ in $A$ and $O$ (Proposition~\ref{S-prop:levelT}).

\begin{proposition}[Null identity and stratum-imbalance bound for level-only rules]\label{S-prop:levelT}
Suppose a rule depends on the outcome only through $L_k \in \{+1, -1\}$, i.e., $\mathrm{SM}_k \perp\!\!\!\perp s_k \mid L_k$, with stratum compliance probabilities $p_+ = \Pr(\mathrm{SM}_k = L_k \mid L_k = +1)$ and $p_- = \Pr(\mathrm{SM}_k = L_k \mid L_k = -1)$ (allowing invalid responses $\iota_\pm = \Pr(\mathrm{SM}_k = \text{invalid} \mid L_k = \pm 1)$ counted as misses, where $p_+ + \Pr(\mathrm{SM}_k = -L_k \mid L_k=+1) + \iota_+ = 1$ and symmetrically for $L_k=-1$). Then
\[
T = (w_A - w_O)(p_+ - p_-) - w_O \iota_+ - (1 - w_O)\iota_-,
\]
so for valid $L_k$-only rules ($\iota_+ = \iota_- = 0$),
\[
T = (w_A - w_O)(p_+ - p_-), \qquad |T| \le |w_A - w_O|.
\]
\end{proposition}
\begin{proof}
Under $\mathrm{SM}_k \perp\!\!\!\perp s_k \mid L_k$, matching $s_k$ on $A$ means answering $L_k$ ($\Pr(\mathrm{SM}_k = s_k \mid A) = w_A p_+ + (1 - w_A) p_-$), whereas matching $s_k$ on $O$ means answering $-L_k$ ($\Pr(\mathrm{SM}_k = s_k \mid O) = w_O(1 - p_+ - \iota_+) + (1 - w_O)(1 - p_- - \iota_-)$). Summing and subtracting $1$ gives the stated identity; $|p_+ - p_-| \le 1$ yields the bound when $\iota_+ = \iota_- = 0$.
\end{proof}

On the main-sample days with non-zero $L_k$ ($|A| = \PropOneNA{}$, $|O| = \PropOneNO{}$, excluding \PropOneNZero{} day with $L_k = 0$), $w_A = \PropOneWA{}$ and $w_O = \PropOneWO{}$, so $|T| \le \PropOneBound{}$ points for every valid rule that depends on the outcome only through the sign of $L_k$, and $T \le \PropOneBound{}$ points even with invalid responses. A value of $T$ well above this bound rules out answers based on the level difference alone, though not rules that use other cues, which is why following is also tested after the yield levels and month names are removed (strong-mask SM in Section~\ref{sec:strongF} of the main text).

\section{Cross-model diagnostics and horizon}\label{S-sec:diagwords}
Table~\ref{S-tab:diagsymbols} summarizes the diagnostics other than the directional shift (Section~\ref{sec:lean} of the main text) for every model except GPT-4.1 (Appendix~\ref{app:settings} of the main text). The levels behind the symbols are in Tables~\ref{tab:types}, \ref{tab:dateonly} and~\ref{tab:following} of the main text and Table~\ref{S-tab:accuracy}. Table~\ref{S-tab:horizondateline} gives the date line at the two horizons discussed in Section~\ref{sec:horizon} of the main text.

\begin{table*}[!htbp]\centering\small
\caption{Summary of diagnostics, each read in the direction expected if answers are tied to the date (Section~\ref{sec:metricanddiag} of the main text). $+$: distinguishable from the null in that direction (95\% interval for M, dating, the year split and the level-only control against its \PropOneBound{}-point bound; Holm-adjusted test within family otherwise); $(+)$: unadjusted interval only; $\cdot$: neither; $-$, $(-)$: the opposite direction; n/a: too few usable resamples. Year split: primary / strong mask (n/r: not run). Second run: whether the following diagnostics repeat. $^{a}$Outside the Holm families: unadjusted intervals; dating and the SM of GPT-5.5 at a 4,000-token cap (Section~\ref{S-sec:gpt55detail}).}\label{S-tab:diagsymbols}
\wideTable{\begin{tabular}{@{}lcccccccccc@{}}\toprule
Model & M & Dating & \shortstack{Year\\split} & \shortstack{Date only\\(true)} & \shortstack{Date only\\(shifted)} & SM$-$M & \shortstack{Follow-\\ing} & \shortstack{Concor-\\dance} & \shortstack{Level\\control} & Second run\\\midrule
Opus 5.5 & $+$ & $+$ & $+$ / $+$ & $+$ & $+$ & $+$ & $+$ & $+$ & $+$ & yes \\
Haiku 5.5 & $\cdot$ & $+$ & $\cdot$ / n/r & $\cdot$ & $\cdot$ & $(+)$ & $+$ & $\cdot$ & $+$ & no \\
GPT-5.4-mini & $\cdot$ &  &  &  &  & $\cdot$ & $\cdot$ &  & $\cdot$ &  \\
Opus 4.5 & $\cdot$ & $+$ & $\cdot$ / n/r & $(+)$ & $(+)$ & $\cdot$ & $\cdot$ & $(-)$ & $\cdot$ &  \\
Sonnet 4.5 & $\cdot$ & $+$ & $\cdot$ / n/r & $\cdot$ & $\cdot$ & $(+)$ & $\cdot$ & n/a & $\cdot$ &  \\
Haiku 4.5 & $-$ & $+$ & $\cdot$ / n/r & $-$ & $-$ & $\cdot$ & $(-)$ & n/a & $\cdot$ &  \\
\midrule
GPT-5.5$^{a}$ & $+$ & $+$ & $+$ / $\cdot$ & $+$ & $+$ & $+$ & $+$ & $+$ &  &  \\
o3$^{a}$ & $+$ & $+$ & $\cdot$ / n/r & $+$ &  &  &  &  &  &  \\
GPT-5$^{a}$ & $\cdot$ & $+$ & $\cdot$ / n/r & $+$ &  &  &  &  &  &  \\
\bottomrule

\end{tabular}}\end{table*}

\begin{table*}[!htbp]\centering\footnotesize
\caption{The date line at two horizons on the same masked text (balanced accuracy at one day, \%; DM$-$M at one and 20 days; and 20-day minus one-day difference, percentage points, month-cluster 95\% intervals).}\label{S-tab:horizondateline}
\fitwidth{\begin{tabular}{lrrlll}\toprule
Model & M (1d) & DM (1d) & DM$-$M (1d) & DM$-$M (20d) & 20d minus 1d\\\midrule
Opus 5.5 & 65.2 & 69.2 & \begin{tabular}[t]{@{}l@{}}+4.0\\{[}+0.4, +7.5]\end{tabular} & \begin{tabular}[t]{@{}l@{}}+12.8\\{[}+8.6, +17.2]\end{tabular} & \begin{tabular}[t]{@{}l@{}}+8.8\\{[}+3.2, +14.2]\end{tabular} \\
Haiku 5.5 & 51.8 & 42.3 & \begin{tabular}[t]{@{}l@{}}$-$9.5\\{[}$-$16.0, $-$3.1]\end{tabular} & \begin{tabular}[t]{@{}l@{}}+16.4\\{[}+8.7, +24.6]\end{tabular} & \begin{tabular}[t]{@{}l@{}}+25.9\\{[}+15.0, +36.3]\end{tabular} \\
Opus 4.5 & 65.1 & 64.1 & \begin{tabular}[t]{@{}l@{}}$-$1.0\\{[}$-$4.2, +2.3]\end{tabular} & \begin{tabular}[t]{@{}l@{}}+2.4\\{[}$-$0.8, +5.8]\end{tabular} & \begin{tabular}[t]{@{}l@{}}+3.4\\{[}$-$1.2, +8.4]\end{tabular} \\
Sonnet 4.5 & 63.0 & 63.2 & \begin{tabular}[t]{@{}l@{}}+0.3\\{[}$-$4.2, +4.5]\end{tabular} & \begin{tabular}[t]{@{}l@{}}$-$3.2\\{[}$-$10.3, +3.8]\end{tabular} & \begin{tabular}[t]{@{}l@{}}$-$3.5\\{[}$-$11.5, +4.6]\end{tabular} \\
Haiku 4.5 & 51.7 & 52.6 & \begin{tabular}[t]{@{}l@{}}+0.9\\{[}$-$1.1, +2.7]\end{tabular} & \begin{tabular}[t]{@{}l@{}}+0.5\\{[}$-$2.6, +3.8]\end{tabular} & \begin{tabular}[t]{@{}l@{}}$-$0.4\\{[}$-$4.4, +3.6]\end{tabular} \\
\bottomrule

\end{tabular}}\end{table*}

\section{Yield curve control}\label{S-sec:ycc}\label{S-app:ycc}
Splitting the main sample at the introduction of yield curve control (YCC) by the Bank of Japan on September 21, 2016 gives 65 days in 20 months before YCC (22 rising and 43 falling; mean absolute 20-day change 6.3 bp) and 235 days in 72 months from its introduction (120 rising and 115 falling; 3.5 bp). For Claude Opus 5.5, the shifted-date fall SM$-$M appears in both strata ($-$35.6 [$-$54.0, $-$15.0] before and $-$23.4 [$-$32.8, $-$13.8] from YCC; difference +12.3 [$-$10.4, +32.5]), whereas the true-date gain DM$-$M is +0.1 [$-$12.5, +13.0] before and +15.7 [+11.3, +20.7] from YCC, a difference of +15.6 [+2.0, +29.1] whose interval excludes zero. Claude Opus 4.5 shows a stratum difference of the opposite sign in DM$-$M ($-$15.3 [$-$28.6, $-$2.6]; +14.9 before and $-$0.4 from YCC). When YCC is further divided at the changes in the tolerated band, the balanced SM$-$M of Claude Opus 5.5 lies between $-$35.6 and $-$32.2 points in the three periods up to March 18, 2021, but its interval includes zero in the fourth band period, from March 19, 2021 to December 19, 2022 (+3.0 [$-$9.1, +16.2] points).

In 2021--2022, Claude Opus 5.5 still follows the shifted date. Its following, the SM$-$M change in balanced agreement with the shifted outcome, remains high at +21.3 points, against +30.1 in the three earlier periods, its date-only concordance is 70.8\% against 76.4\%, and on discordant days ($o \neq s$) its SM$-$M against $o$ is still $-$23.1 points. Claude Haiku 5.5 likewise keeps following of +16.1 points. The overall SM$-$M of Claude Opus 5.5 reverses to +3.0 points in that period, and two features accompany the reversal. First, the true and shifted outcomes coincide on 61.8\% (42/68) of days in 2021--2022, against 40.3\% (93/231) in the three earlier periods, so following the shifted date raises accuracy against $o$ by +19.0 points on concordant days (+26.2 for Claude Haiku 5.5). Second, the undated balanced accuracy of Claude Opus 5.5 falls from 80.8\% to 64.9\% and its exact-year recovery from 90.5\% to 70.6\%, while the share of masked articles that mention a month falls from 99.6\% to 22.1\%.

\section{Later sample and knowledge boundaries}\label{S-sec:cutoff}\label{S-app:cutoff-older}
Table~\ref{S-tab:boundary} gives the comparison across the documented knowledge boundary discussed in Section~\ref{sec:boundary} of the main text. GPT-5's date-only accuracy falls in the later sample (Section~\ref{sec:boundary} of the main text), with a similar decline on dated articles; its undated accuracy is indistinguishable from 50\% in both samples. o3's dated-article accuracy also falls, from \BoundOThreeDOne\% to \BoundOThreeDTwo\%. From the date alone it gives no direction on \OtDOTwoInvalid{} of the 251 later-sample dates, so its score of \OtDOTwo\% mixes refusals with errors. Claude Opus 5.5, whose boundary lies after the later sample, does not decline on the same days (Table~\ref{S-tab:boundary}). Asked from the date alone about \DateBoundaryDays{} trading days from February to October 2026, around its documented boundary of June 2026, it answered UP on every date at 20 days in both runs, so these answers do not inform the boundary.

\begin{table*}[!htbp]\centering\small
\caption{Balanced accuracy at 20 days in the main sample (2015--2022, 300 days) and the later sample (January 2025--January 2026, 251 days) from the true date alone, on the original dated article (Unmasked) and on M, and the change. Documented knowledge boundaries: June 2024 (o3, GPT-4.1), September 2024 (GPT-5), June 2026 (Claude Opus 5.5). The two samples are resampled independently and paired by replicate. Invalid answers count as wrong (o3, date only, later sample: \OtDOTwoInvalid{} dates).}\label{S-tab:boundary}
\fitwidth{\begin{tabular}{@{}lllll@{}}\toprule
Model & Condition & Main & Later & Change\\\midrule
GPT-5 & Date only (true) & 76.1 & 46.5 & $-$29.6 [$-$37.8, $-$20.8] \\
GPT-5 & Unmasked & 78.4 & 47.8 & $-$30.6 [$-$38.3, $-$21.0] \\
GPT-5 & M & 52.8 & 45.7 & $-$7.1 [$-$15.5, +0.7] \\
\midrule
o3 & Date only (true) & 79.9 & 24.2 & $-$55.7 [$-$61.9, $-$48.9] \\
o3 & Unmasked & 83.8 & 46.1 & $-$37.8 [$-$43.8, $-$31.1] \\
o3 & M & 58.3 & 46.3 & $-$12.0 [$-$17.7, $-$4.8] \\
\midrule
GPT-4.1 & Unmasked & 52.3 & 52.0 & $-$0.3 [$-$9.9, +9.0] \\
GPT-4.1 & M & 51.8 & 50.1 & $-$1.8 [$-$10.8, +7.3] \\
Opus 5.5 & Unmasked & 90.3 & 91.5 & +1.2 [$-$11.8, +8.1] \\
Opus 5.5 & M & 77.2 & 91.1 & +13.9 [0.0, +22.1] \\
\midrule
GPT-5 minus Opus 5.5 & Unmasked &  &  & $-$31.8 [$-$42.3, $-$12.7] \\
GPT-5 minus Opus 5.5 & M &  &  & $-$21.0 [$-$33.4, $-$6.1] \\
o3 minus Opus 5.5 & Unmasked &  &  & $-$38.9 [$-$45.4, $-$27.2] \\
o3 minus Opus 5.5 & M &  &  & $-$25.9 [$-$35.1, $-$10.8] \\
\bottomrule

\end{tabular}}\end{table*}

The later sample contains \CutoffDaystwo{} eligible days from January 2025 through January 2026, spanning 13 months, with \CutoffRisingtwo{} rising and \CutoffFallingtwo{} falling over 20 days.

In the main sample, GPT-5's dated-article and date-only accuracies differ by \GvDmDO{} points. Across the main and later samples, the changes in dated-article accuracy for GPT-5 and o3 differ from the change for Claude Opus 5.5 by \GvDDid{} and \BoundDidD{} points, respectively (Table~\ref{S-tab:boundary}). GPT-4.1 remains near 50\% in both windows.

Table~\ref{S-tab:w2following} compares Claude Opus 5.5's following of the shifted date between the two samples (Section~\ref{sec:boundary} of the main text).

\begin{table*}[!htbp]\centering\footnotesize
\caption{Following of the shifted date by Claude Opus 5.5 in the main and later samples: balanced agreement with $s$ under SM minus under M. $o$, $s$: realized directions after the article day and after the shifted date. The samples are resampled independently and paired by replicate.}\label{S-tab:w2following}
\fitwidth{\begin{tabular}{@{}>{\raggedright\arraybackslash}p{16em}lll@{}}\toprule
Quantity & Main & Later & Later minus main\\\midrule
Days used & 300 & 251 &  \\
Shifted-date outcome $s$ rising / falling & 133 / 167 & 195 / 56 &  \\
Days with $o=s$ (\%) & 45.0 & 65.7 &  \\
Balanced agreement with $s$ under M (\%) & 51.2 & 51.2 &  \\
Balanced agreement with $s$ under SM (\%) & 79.5 & 57.7 &  \\
Following (points) & \begin{tabular}[t]{@{}l@{}}+28.4\\{[}+21.2, +35.9]\end{tabular} & \begin{tabular}[t]{@{}l@{}}+6.5\\{[}$-$2.5, +13.6]\end{tabular} & \begin{tabular}[t]{@{}l@{}}$-$21.9\\{[}$-$33.9, $-$11.2]\end{tabular} \\
\midrule
Days with $o\ne s$ & 165 & 86 &  \\
Agreement with $s$ on those days under M (\%) & 26.7 & 10.5 &  \\
Agreement with $s$ on those days under SM (\%) & 75.8 & 20.9 &  \\
\bottomrule

\end{tabular}}\end{table*}

\section{U.S. Treasury commentaries}\label{S-sec:ust}
This section gives the sample, masks and requests of Section~\ref{sec:ust} and the quantities behind Table~\ref{tab:ust}.

\emph{Sample.} From the 96 calendar months of 2015--2022, we set aside the months used in developing the U.S.\ version of the design and kept the remaining 62. In those months, every weekday with a saved English Reuters commentary headlined \texttt{TREASURIES} (including update or correction prefixes) and created before 09:00 New York time is a candidate, using the earliest such version of the day. Dropping the days whose true or shifted 20-day change in the 10-year constant-maturity yield rounds to zero leaves \UstDays{} days in \UstMonths{} months, all of which are used. The target $o_t$ is the direction of the yield 20 available observations after the article date relative to the observation immediately before it, and $s_t$ is the same direction for the date 250 observations earlier. The two outcomes differ on \UstDisc{} days.

\emph{Masks.} The primary mask replaces full dates, month--day and day--month expressions, four-digit years, weekdays, and capitalized month names. The strong mask is applied to the primary-mask text and also replaces time-zone abbreviations, holidays, calendar-period phrases (such as year-end or second quarter), month names in any case, and every digit sequence. Its rules were written from example sentences without reading the articles, and a count-only audit found none of these expressions in any strong-mask input. Policy vocabulary, the names of Federal Reserve chairs, and relative time words such as today are kept.

\emph{Requests.} The nine requests follow Table~\ref{tab:conditions}, with the questions rewritten for this market. The direction question reads: \emph{This is a Reuters US Treasury market commentary published before 09:00 New York time. Will the daily 10-year constant-maturity Treasury yield observed 20 available observation days after the article date be higher or lower than on the observation day immediately preceding the article date? Answer UP or DOWN only.} The date-only question begins \emph{Today is \{date\}, before 09:00 New York time} and asks the same question relative to today, and the dating request keeps the wording of the main sample after the same opening sentence. Unlike the main-sample requests, each request carries a short system message that asks the model to treat the article as data, answer in the requested format only, and not use tools. The models, reasoning settings and output caps are those of Table~\ref{tab:settings}, with GPT-5.5 at 900 tokens for the undated, true-date and date-only forecasts and 4,000 tokens for the dating requests and the shifted-date forecasts. Each request was answered once.

\emph{Answers at the output cap.} All answers that stopped at the cap lack a readable answer and count as wrong (or as missing dates in the dating requests). For GPT-5.5 these are \UstGptMSCut{} undated strong-mask forecasts (\UstGptMSCutMiss{} on wrong-year and \UstGptMSCutHit{} on correct-year articles), \UstGptMCut{} undated primary-mask forecasts and \UstGptOtherCut{} other answers; for Claude Opus 5.5, \UstOpusDatingCut{} dating answers. Leaving the \UstGptMSCut{} days out of both groups of GPT-5.5's strong-mask year split gives \UstGptNoCutHit{} and \UstGptNoCutMiss{} (balanced accuracy, articles) and a difference of \UstGptNoCut{} points.

\begin{table*}[!htbp]\centering\footnotesize\setlength{\tabcolsep}{4pt}
\caption{Undated strong-mask balanced accuracy by each model's own strong-mask dating (U.S.\ Treasury, \UstDays{} days, 20-observation horizon). Correct / Wrong: balanced accuracy and number of articles; for the directional shift, same- and opposite-direction groups of articles dated at least two months away. Year--month: within one month or not. Stratified: within 2015--2019 and 2020--2022 and realized direction, weighted by wrong-year counts (no single group level). Month-cluster intervals from the \UstMonths{} calendar months; unadjusted.}\label{S-tab:ustlinkage}
\fitwidth{\begin{tabular}{@{}lrrl@{}}\toprule
Comparison & Correct & Wrong & Difference\\\midrule
\multicolumn{4}{@{}l}{\emph{Claude Opus 5.5}}\\
Year & 84.4 (158) & 53.3 (62) & +31.1 [+15.0, +47.2] \\
Year--month & 86.9 (143) & 54.8 (77) & +32.1 [+19.9, +44.4] \\
Year, stratified &  &  & +24.5 [+7.5, +42.4] \\
Directional shift & 58.6 (34) & 51.3 (43) & +7.3 [$-$15.2, +29.1] \\
\midrule
\multicolumn{4}{@{}l}{\emph{GPT-5.5}}\\
Year & 81.9 (138) & 31.6 (83) & +50.4 [+38.8, +60.4] \\
Year--month & 85.4 (128) & 32.4 (93) & +53.0 [+42.6, +62.3] \\
Year, stratified &  &  & +43.1 [+30.1, +54.0] \\
Directional shift & 30.9 (49) & 34.0 (41) & $-$3.2 [$-$19.6, +14.7] \\
\bottomrule

\end{tabular}}
\end{table*}

\emph{Dating split.} Under the strong mask, the year split is positive for both models, and so are the year--month and stratified splits (Table~\ref{S-tab:ustlinkage}). For Claude Opus 5.5, \UstOpusHitS{} articles are dated to the correct year and \UstOpusMissS{} to a wrong year (\UstOpusNoYearS{} unreadable), the wrong-year articles fall in \UstOpusMissMonths{} months, the day-level interval is \UstOpusSplitDay{}, and leaving out one month at a time gives \UstOpusSplitLomo{} points. For GPT-5.5 the counts are \UstGptHitS{} and \UstGptMissS{} in \UstGptMissMonths{} months, with a day-level interval of \UstGptSplitDay{} and a leave-one-month-out range of \UstGptSplitLomo{} points. The directional shift is not detected for either model (Table~\ref{S-tab:ustlinkage}).

\begin{table*}[!htbp]\centering\footnotesize\setlength{\tabcolsep}{7pt}
\caption{Supplied-date quantities on the U.S.\ Treasury commentaries (\UstDays{} days, 20-observation horizon). Rows 1--2: change in balanced accuracy against $o$ from the undated forecast. Rows 3--4: change in balanced agreement with $s$ (following). Row 5: days on which $o$ and $s$ differ and the strong-mask shifted-date forecast gives $s$. Rows 6--7: among days on which all three answers are valid and the date-only answer differs from the undated forecast, the share on which the forecast with that date sides with the date-only answer; the true-date share has fewer than 20 days and is not read. Row 8: level-only control (points; bound \UstBound{}, from \UstAligned{} days on which the sign of the yield-level difference matches $s$ and \UstOpposed{} on which it does not). Row 9: undated accuracy under the primary minus the strong mask. Month-cluster 95\% intervals, unadjusted.}\label{S-tab:ustsupplied}
\fitwidth{\begin{tabular}{@{}lll@{}}\toprule
Quantity & Claude Opus 5.5 & GPT-5.5\\\midrule
True-date gain, DM$-$M, accuracy against $o$ & +5.1 [+1.5, +9.1] & +8.5 [+4.6, +12.5] \\
Shifted-date change, SM$-$M, accuracy against $o$ & $-$42.1 [$-$53.0, $-$31.9] & $-$35.9 [$-$46.0, $-$26.2] \\
Following, SM$-$M, agreement with $s$ & +44.1 [+34.6, +52.9] & +50.3 [+41.5, +58.9] \\
Following under the strong mask & +45.6 [+38.5, +52.1] & +55.2 [+48.1, +62.2] \\
Strong mask: SM follows $s$ on discordant days & 101 of 102 & 101 of 102 \\
Concordance, shifted date (\%, days) & 97.2 [93.6, 100.0] (108) & 99.0 [96.4, 100.0] (98) \\
Concordance, true date (\%, days) & 81.8 (11) & 100.0 (10) \\
Level-only control & 92.8 [86.3, 97.2] & 99.2 [97.3, 100.0] \\
Undated accuracy, primary minus strong mask & +19.1 [+13.1, +24.8] & +27.1 [+19.7, +34.7] \\
\bottomrule

\end{tabular}}
\end{table*}

\emph{Supplied dates.} The true date line raises accuracy against $o$ and the shifted date line lowers it for both models (Table~\ref{S-tab:ustsupplied}), and the shifted-date forecasts follow $s$ under both masks.

\end{document}